\documentclass[11pt,a4paper,oneside,bibliography=totoc]{scrartcl}
\usepackage[T1]{fontenc}
\usepackage[utf8]{inputenc}
\usepackage{libertinus}
\usepackage{amsmath,amsthm,mathtools}
\usepackage[libertinus,slantedGreek,varbb]{newtxmath}
\usepackage{microtype}
\usepackage[a4paper,margin=2.65cm]{geometry}
\usepackage{enumitem}
\usepackage{placeins}
\usepackage{tikz}
\definecolor{latticegreen}{HTML}{00784F}
\definecolor{latticeorange}{HTML}{D55E00}
\tikzset{lattice diagram/.style={font=\small,line cap=round,line join=round,line width=.55pt}}
\usepackage{hyperref}
\hypersetup{hidelinks,bookmarksnumbered=true,bookmarksdepth=2,
 pdftitle={Edge spins and the low-energy spectrum of open quantum spin chains},
 pdfauthor={Stefan Teufel}}
\setkomafont{author}{\sffamily}
\setkomafont{date}{\sffamily}
\DeclareTOCStyleEntry[beforeskip=.1em,linefill=\TOCLineLeaderFill]{tocline}{section}
\RedeclareSectionCommand[beforeskip=2ex plus 1ex minus .5ex]{paragraph}
\setlist{topsep=4pt,itemsep=3pt,parsep=1pt}
\setlist[enumerate]{label=\textup{\arabic*.},leftmargin=*,beginpenalty=10000}
\newtheorem{theorem}{Theorem}[section]
\newtheorem{proposition}[theorem]{Proposition}
\newtheorem{lemma}[theorem]{Lemma}
\newtheorem{corollary}[theorem]{Corollary}
\newcommand{\A}{\mathcal A}
\newcommand{\C}{\mathbb C}
\newcommand{\R}{\mathbb R}
\newcommand{\Z}{\mathbb Z}
\newcommand{\N}{\mathbb N}
\newcommand{\1}{\mathbf 1}
\newcommand{\I}{\mathrm{i}}
\newcommand{\E}{\mathrm{e}}
\newcommand{\dd}{\mathrm d}
\newcommand{\dist}{\operatorname{dist}}
\newcommand{\diam}{\operatorname{diam}}
\newcommand{\spec}{\operatorname{spec}}
\newcommand{\Tr}{\operatorname{Tr}}
\newcommand{\ran}{\operatorname{ran}}
\newcommand{\End}{\operatorname{End}}
\newcommand{\SU}{\mathrm{SU}}
\newcommand{\tot}{\mathrm{tot}}
\newcommand{\ent}{\mathrm{ent}}
\title{\fontsize{17}{20}\selectfont Edge spins and the low-energy spectrum\\of open quantum spin chains}
\author{Stefan Teufel\thanks{Fachbereich Mathematik, Universit\"at T\"ubingen, Auf der Morgenstelle 10, 72076 T\"ubingen, Germany.}}
\date{December 29, 2026}
\begin{document}
\maketitle
\setlength{\abovedisplayskip}{8pt plus 2pt minus 1pt}
\setlength{\belowdisplayskip}{8pt plus 2pt minus 1pt}

\begin{abstract}
We use quantitative local determination to describe the low-energy states of open quantum spin chains and to prove several long-standing predictions for antiferromagnetic Heisenberg chains.
Consider a finite-range interaction of period \(m\) on \(\Z\) with a unique \(m\)-periodic ground state whose GNS Hamiltonian has a gap \(\gamma>0\) above a simple eigenvalue at zero.
In a previous paper we proved that below any fixed excitation energy \(E<\gamma\), open-chain states agree locally with the bulk ground state far from the ends.

Here we use this local agreement to show that, as the chain grows, its low-energy degrees of freedom decouple into those of two independent half-infinite chains.
With both endpoints fixed modulo \(m\), the limiting excitation energies below \(\gamma\) are precisely the sums of one excitation energy from each half-chain, counted with multiplicity.
The corresponding open-chain levels converge exponentially in the chain length.
The number of levels approaching the ground energy equals the product of the dimensions of the two half-chain ground spaces.

Our main application is the spin-one Heisenberg antiferromagnet, for which we prove that each end carries a single spin \(\tfrac12\).
The four lowest states form a singlet and a triplet with exponentially small splitting and a uniform gap above them.
For any observable near one end we can reproduce its matrix elements between these four states by acting on that edge spin alone, up to an error exponentially small in the distance to the opposite end.
For integer \(S\ge1\), the same bulk hypotheses imply a single spin \(S/2\) at each end of the spin-\(S\) Heisenberg antiferromagnet.
For spin one, the splitting and gap bounds persist under weak, exponentially decaying perturbations preserving time reversal or rotations by \(\pi\) about two orthogonal axes.
Along any continuous path of periodic finite-range interactions preserving both rotations and joining the Heisenberg chain to independent dimers, the bulk gap closes or the infinite chain has more than one ground state.
\end{abstract}

\setcounter{tocdepth}{1}
\tableofcontents
\clearpage

\section{Introduction}

Consider a periodic finite-range quantum spin chain with a unique gapped ground state on the infinite line.
Fix an excitation energy \(E\) below the bulk gap.
By \emph{quantitative local determination}, every state in the spectral subspace of a long open chain for excitation energies in \([0,E]\) agrees locally with the bulk ground state up to an error exponentially small in the distance from the ends \cite[Corollary~2.3]{LocalDetermination}.\footnote{%
We introduced quantitative local determination of low-energy states for weak perturbations of gapped free fermions in~\cite{LPPLwindow}.
For related results on fermionic equilibrium states based on a quantum Dobrushin comparison theorem, see~\cite{BST26}.}
This suggests that the low-energy degrees of freedom are localized at the two ends.
We prove that the two half-infinite chains obtained by sending either end to infinity determine both the limiting excitation energies below the bulk gap, including multiplicities, and the matrix elements of observables near the ends.

Our main application is the open spin-one Heisenberg antiferromagnet.
Haldane predicted a bulk gap for antiferromagnetic Heisenberg chains of integer spin \cite{Haldane81,Haldane83}.
But the gap alone does not determine how many levels approach the ground energy when the chain has free ends.
In the spin-one model of Affleck, Kennedy, Lieb, and Tasaki \cite{AKLT}, the valence bonds leave an unpaired spin~\(\tfrac12\) at each end.
Experiments on doped chains \cite{Hagiwara} and numerical studies \cite{Kennedy90,WhiteHuse} support the same picture for the Heisenberg antiferromagnet.
The two edge spins are expected to form a singlet and a triplet with an exponentially small energy splitting and a uniform gap separating these four states from the rest of the spectrum \cite{SorensenAffleck94,PBTO12}.

To our knowledge, we give the first proof that this singlet and triplet exhaust the levels approaching the ground energy of the open spin-one Heisenberg chain.
We also identify the ground states of each half-infinite chain with the states of a single spin~\(\tfrac12\).
For any observable supported near one end we find an operator on the corresponding edge spin with the same matrix elements between the four lowest states, up to an error exponentially small in the distance to the opposite end.

Consider the Hamiltonian of the open spin-one Heisenberg antiferromagnet on \(L\) sites,
\begin{equation}
 H_L=\sum_{j=1}^{L-1}\mathbf S_j\cdot\mathbf S_{j+1}
 \quad\text{on}\quad (\C^3)^{\otimes L},
 \qquad \mathbf S_j=(S_j^x,S_j^y,S_j^z),
 \label{eq:Heisenberg}
\end{equation}
where \(\mathbf S_j\) is the spin-one operator at site \(j\).
Let \(E_0(L)\le E_1(L)\le\cdots\) denote the eigenvalues of \(H_L\), counted with multiplicity.
For \eqref{eq:Heisenberg}, our general analysis yields the following theorem.
\begin{theorem}
\label{thm:four}
There exist \(c,C,d>0\) and \(L_0\in\N\) such that for every \(L\ge L_0\) the four lowest states of \eqref{eq:Heisenberg} form a singlet and a triplet, and
\begin{equation}
 E_3(L)-E_0(L)\le C\E^{-cL},
 \qquad E_4(L)-E_3(L)\ge d.
 \label{eq:four}
\end{equation}
The singlet has lower energy for even \(L\) and the triplet for odd \(L\).
The ground states of either half-infinite chain are in one-to-one correspondence with the density matrices of a spin \(\tfrac12\).
Under this correspondence, rotating all spins of the half-chain amounts to rotating the spin \(\tfrac12\) by the same angle about the same axis.
\end{theorem}

The proof relies on the recent solution of the spin-one Haldane gap problem.
Building on the methods and numerical estimates of OpenAI \cite{Haldane}, Tasaki \cite[Theorem~2.1 and Eq.~(2.12)]{Tasaki} proved that the infinite chain has a unique translation-invariant ground state and a bulk spectral gap.
Local determination excludes any other ground state on the line \cite[Corollary~2.4]{LocalDetermination}.

On long open chains, local determination implies a uniform gap above a fixed number \(k_0\) of levels exponentially close to the ground energy \cite[Corollary~2.7]{LocalDetermination}.
By the Marshall--Lieb--Mattis theorem \cite{Marshall,LiebMattis62}, the ground multiplet is a singlet for even \(L\) and a triplet for odd \(L\).
The lowest singlet and triplet energies differ by at most \(C\E^{-cL}\) \cite[part~3 of Corollary~2.4]{LocalDetermination}.
Both multiplets therefore lie among the lowest \(k_0\) levels, so \(k_0\ge4\).
To rule out a fifth level approaching the ground energy, we determine the ground states of the two half-infinite chains.
Here we build on Tasaki's insight that the Marshall--Lieb--Mattis argument on odd open chains reveals the topology of the infinite chain \cite{Tasaki24}.

We can also describe how the four lowest states realize two spatially separated spins.
Let \(\mathbf J_\ell,\mathbf J_r\) be the spin-\(\tfrac12\) operators on the two factors of \(\C^2\otimes\C^2\).
For large \(L\) we construct a unitary \(V_L\) from \(\C^2\otimes\C^2\) onto the span of the four lowest states such that \(V_L^*(\sum_{j=1}^L\mathbf S_j)V_L=\mathbf J_\ell+\mathbf J_r\) (Theorem~\ref{thm:S}).
Writing \(\delta_L=E_3(L)-E_0(L)\), we have \(V_L^*H_LV_L=(-1)^L\delta_L\,\mathbf J_\ell\cdot\mathbf J_r\) up to an additive scalar.
The same unitary locates the two spins at opposite ends.
For \(1\le w\le L/2\) we have
\[
 V_L^*\Bigl(\sum_{j=1}^w\mathbf S_j\Bigr)V_L=\mathbf J_\ell+O(\E^{-cw}),
 \qquad
 V_L^*\Bigl(\sum_{j=1}^w\mathbf S_{L+1-j}\Bigr)V_L=\mathbf J_r+O(\E^{-cw})
\]
in operator norm.

\begin{figure}[!htbp]
\centering
\begin{tikzpicture}[lattice diagram,x=1cm,y=1cm]
 \node at (1.97,1.53) {\(H_L-h S_1^z\)};
 \foreach \y/\p in {0.6/odd,-.86/even}{
  \draw[black!60] (0,\y)--(4.86,\y);
  \fill[latticegreen] (0,\y) circle[radius=2.6pt];
  \fill[latticeorange] (4.86,\y) circle[radius=2.6pt];
  \draw[->,latticegreen,line width=1.1pt] (0,\y+.12)--(0,\y+.73) node[left=1pt,black]{\(h\)};
  \node[below=4pt] at (1.82,\y){\p\ \(L\)};
 }
 \foreach \j in {1,...,8}{\fill[black!60] (.54*\j,-.86) circle[radius=2pt];}
 \foreach \j in {1,...,9}{\fill[black!60] (.486*\j,.6) circle[radius=2pt];}
 \draw[->,latticeorange,line width=1.1pt] (4.86,.72)--(4.86,1.33);
 \draw[->,latticeorange,line width=1.1pt] (4.86,-.98)--(4.86,-1.59);
 \node[left=3pt] at (4.86,1.02) {\(\langle S_L^z\rangle_h>0\)};
 \node[left=3pt] at (4.86,-1.34) {\(\langle S_L^z\rangle_h<0\)};
 \begin{scope}[shift={(7.28,0)},x=1.54cm,y=1.17cm]
  \foreach \y/\q in {1/1,0/0,-1/{-1}}{
   \draw[black!20] (0,\y)--(4,\y);
   \draw[black!65] (-.05,\y)--(0,\y) node[left=3pt,black]{\(\q\)};}
  \draw[black!65] (0,1.05)--(0,-1)--(4,-1);
  \foreach \a/\q in {0/{10^{-2}},1/{10^{-1}},2/{1},3/{10},4/{10^2}}{
   \draw[black!65] (\a,-1)--(\a,-1.06) node[below=1pt,black]{\(\q\)};}
  \draw[black!40,densely dashed] (2,-1)--(2,1);
  \draw[latticeorange,line width=1.05pt] plot[domain=0:4,samples=109] (\x,{-1/sqrt(1+10^(4-2*\x))});
  \draw[latticeorange,line width=1.05pt] (0,1)--(4,1);
  \node[above] at (.6,1.04) {\(2\langle S_L^z\rangle_h/c_1\)};
  \node[below] at (.72,1) {odd \(L\)};
  \node[below] at (.72,-.16) {even \(L\)};
  \node[above] at (3.15,-.83) {\(\displaystyle-\frac{x}{\sqrt{1+x^2}}\)};
  \node[below] at (2,-1.51) {\(x=c_1h/\delta_L\)};
 \end{scope}
\end{tikzpicture}
\caption{Magnetization \(\langle S_L^z\rangle_h\) at the rightmost site in the ground state of \(H_L-h S_1^z\).
The green arrow shows the field \(h>0\) acting only on the leftmost spin.
The orange arrow indicates the sign of the magnetization at the opposite end (Corollary~\ref{cor:moment}).
The zero-field splitting is \(\delta_L=E_3(L)-E_0(L)\), and \(c_1>0\) satisfies \(V_L^*S_1^zV_L=c_1J_\ell^z+O(\E^{-cL})\).
From twice the magnetization at site one in Figure~\ref{fig:profile} we estimate \(c_1\approx1.06\).
The curves approximate \(2\langle S_L^z\rangle_h/c_1\) up to \(O(\E^{-cL})\), uniformly for \(h>0\) (Theorem~\ref{thm:remote}).}
\label{fig:opposite}
\end{figure}
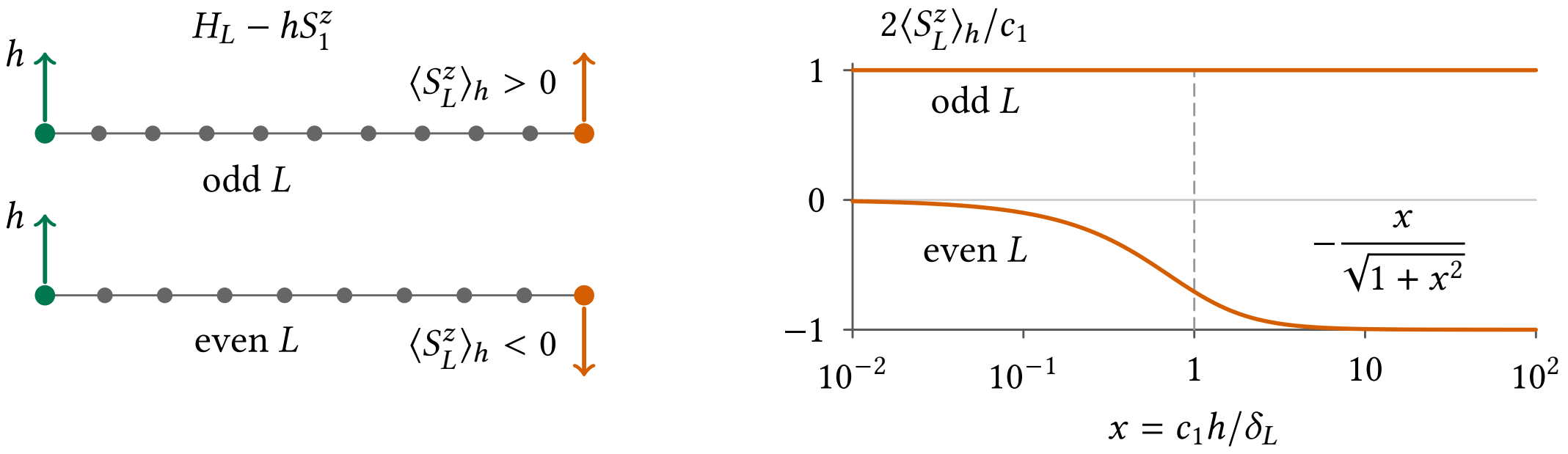

On even chains, a weak magnetic field \(h>0\) acting only on the first spin mixes the singlet with the triplet state of zero magnetization.
A field comparable to the exponentially small splitting \(\delta_L\) already induces a negative magnetization of order one at the last site.
At fixed even \(L\), this magnetization vanishes as \(h\searrow0\).
For every fixed \(h>0\), however, it converges to \(-c_1/2\) as \(L\to\infty\) through even lengths (Figure~\ref{fig:opposite}).

\paragraph{From the open chain to two half-chains.}
Consider any finite-range interaction of period \(m\) on \(\Z\) under two bulk hypotheses.
We assume that there is a unique \(m\)-periodic ground state and that its GNS Hamiltonian has a gap \(\gamma>0\) above a simple eigenvalue at zero.
We write \(H_L\) for the corresponding open-chain Hamiltonian and let \(L\to\infty\) with both endpoints fixed modulo \(m\).
At each end we form a half-chain by sending the opposite end to infinity.

The formal sum of interaction terms on a half-infinite chain need not converge in norm.
We therefore measure excitation energies on each half-chain \(i=\ell,r\) in the GNS representation of a pure ground state \(\eta_i\).
Local observables applied to the cyclic ground vector \(\Omega_i\) span a dense subspace, and the GNS Hamiltonian \(K_i\ge0\) generates the half-chain dynamics with \(K_i\Omega_i=0\).
By Theorem~\ref{thm:product}, the limiting excitation energies of the open chain below \(\gamma\) are precisely the eigenvalues of \(K_\partial=K_\ell\otimes\1+\1\otimes K_r\) in \([0,\gamma)\), counted with multiplicity, and each level converges exponentially in \(L\).
At energy zero we obtain
\[
 k_0=\dim\mathcal G_\ell\cdot\dim\mathcal G_r,\qquad
 \mathcal G_i=\ker K_i\quad(i=\ell,r),
\]
and the density matrices on \(\mathcal G_i\) parametrize all ground states of the corresponding half-chain (Corollary~\ref{cor:k}).
For a class of frustration-free chains, Ogata \cite[Definition~1.2 and Theorem~1.18]{Ogata16} proved a similar product formula for the exact ground space dimension.
In our setting the lowest \(k_0\) levels may split at every finite length.

To compare matrix elements of observables near the ends, fix \(0<E<\gamma\) outside \(\spec K_\partial\).
For sufficiently large \(L\) we construct a unitary \(V_L\) from the spectral subspace of \(K_\partial\) in \([0,E]\) onto that of \(H_L-E_0(L)\1\) in the same interval.
Given a local observable \(A\) on the two half-chains, let \(A_L\) denote the corresponding observable acting on the same sites counted from the ends of the finite chain.
Whenever \(A_L\) acts on the first \(w_\ell\) and last \(w_r\) sites with \(w_\ell+w_r\le L\), the unitary \(V_L\) matches the matrices of \(A\) and \(A_L\) on the two spectral subspaces up to \(C\E^{-c(L-w_\ell-w_r)}\|A\|\).
For small enough \(E\), \(V_L\) maps \(\mathcal G_\ell\otimes\mathcal G_r\) onto the span of the lowest \(k_0\) states, so the matrix of a product of observables at opposite ends approaches the tensor product of their matrices on the two ground spaces.

To prove convergence of both the excitation energies and the matrix elements, we compare open chains of lengths \(L\) and \(L+m\).
We first close both chains into rings, completing the last period if necessary.
Starting from the ground vector of the shorter ring, we insert \(m\) spins in a fixed pure state and apply a unitary supported around the insertion.
This gives the ground vector of the longer ring up to an exponentially small error \cite[Section~7.2]{LocalDetermination}.
Let \(\kappa\) be the change in ring ground energy and \(\iota_L\) the isometry obtained by performing the same operation in the middle of the open chain.
We prove that
\[
 \big\|\big(H_{L+m}\iota_L-\iota_L H_L-\kappa\iota_L\big)\psi\big\|\le C\E^{-cL}
\]
for every unit vector \(\psi\) in the spectral subspace of \(H_L-E_0(L)\1\) for \([0,E]\).
By periodicity, the interaction terms away from the insertion cancel, so the squared norm on the left is the expectation in \(\psi\) of an observable supported in the middle of the chain, at distance of order \(L\) from both ends.
Closing the chain into a ring leaves this observable unchanged, and its expectation in the shorter ring's ground state is exponentially small by construction.
Quantitative local determination \cite[Corollary~2.3]{LocalDetermination} gives the same bound in \(\psi\), since both expectations are exponentially close to the bulk ground state expectation.

For the reverse comparison we apply the inverse unitary to low-energy vectors of the longer chain.
We extend the shorter-chain Hamiltonian to the inserted spins by assigning energy zero to their initial state and an energy above \(\gamma\) to its orthogonal complement.
The min--max principle then gives exponential convergence of the excitation energies below \(\gamma\).
For a cutoff outside the limiting spectrum we perturb \(\iota_L\) to a unitary between the low-energy subspaces at lengths \(L\) and \(L+m\).
Composing these unitaries places the observables near the ends on a common Hilbert space and establishes convergence of their matrices.

To identify the limiting states, we use Uhlmann's theorem and the Fuchs--van de Graaf inequalities \cite[Theorems~3.22 and~3.33]{Watrous}.
If the reduced states of two unit vectors on an interval differ in trace norm by at most \(\varepsilon\), a unitary on the complement maps one vector to within \(\sqrt{\varepsilon}\) of the other.
For any two low-energy unit vectors, local determination gives \(\varepsilon=2C\E^{-cw}\) on the middle \(L-2w\) sites.
We can thus map one vector to the other up to an error exponentially small in \(w\) by acting jointly on the first and last \(w\) sites.
In Section~\ref{sec:proof} we use these unitaries to represent all limiting low-energy vectors in the GNS space of a single ground state of the two half-chains.
Using local determination far from the ends, we then identify this representation with the tensor product of the two half-chain representations.

\paragraph{Edge spins in the Haldane phase.}
For integer \(S\ge1\), Ng \cite{Ng94} predicted that each end of the spin-\(S\) Heisenberg antiferromagnet carries a spin \(S/2\), in agreement with numerical results for \(S=1,2\) by Qin, Ng, and Su \cite{QinNgSu}. 
In Theorem~\ref{thm:S} we prove this prediction and obtain \(k_0=(S+1)^2\), assuming that the infinite chain has a unique translation-invariant ground state with a positive bulk gap. 
As discussed above, Tasaki \cite{Tasaki} established both bulk hypotheses for \(S=1\).
Yuan, Li, Jiang, and Ye \cite[Theorem~8.1]{YLJY26} proved them for \(S=2\) using certified numerical bounds on finite rings.
Our theorem then implies that the nine lowest states of the open spin-two chain form a singlet, a triplet, and a quintuplet.

For spin one, Aizenman and Nachtergaele \cite[Introduction]{AN94} connected fractional edge spins to the absence of dimerization, and Kennedy and Tasaki \cite{KT92} linked the Haldane phase to hidden \(\Z_2\times\Z_2\) symmetry breaking.
The topology of the bulk ground state already restricts the possible values of~\(k_0\).
The \(\pi\) rotations about the \(x\)- and \(z\)-axes commute on each spin-one site.
In the bulk ground state representation on \(\Z\), each rotation factors into unitaries acting on the left and right halves.
On either half-chain the unitaries implementing the two rotations commute or anticommute, and the corresponding sign defines the Ogata index \cite{Ogata21}.
Tasaki \cite{TasakiIndices} proved that this index equals \(-1\) for the spin-one Heisenberg chain.
In Section~\ref{sec:index} we use local determination to identify the two factors of the bulk representation with the ground state representations of the half-chains with free ends.
On each half-chain the two unitaries commute with \(K_i\) and hence restrict to anticommuting unitaries on \(\mathcal G_i\).
Thus both ground spaces have even dimension, and since reflection interchanges them, \(k_0\) is the square of an even integer, either \(4\) or at least \(16\).

\paragraph{Why the edge spin is \(S/2\).}
Whereas Tasaki \cite{Tasaki24} used the total magnetization of an odd chain with equal boundary fields to evaluate his twist index, we use the total spin of an odd chain with free ends to determine the edge spin directly.
Our proof adapts an AI-generated argument for \(k_0=4\) in the spin-one Heisenberg chain communicated to the author by Hal Tasaki.

Because the interaction has period one, even and odd lengths yield the same half-chains.
Let \(\mathbf X_{i,j}\) be the triple of matrices on \(\mathcal G_i\) representing the spin at the \(j\)th site counted from end \(i\).
Since each spin component has zero expectation in the rotation-invariant bulk ground state, local determination bounds \(\|\mathbf X_{i,j}\|\) by \(C\E^{-cj}\), and we show that the convergent series
\[
 \mathbf J_i=\sum_{j\ge1}\mathbf X_{i,j}
\]
generates spin rotations on \(\mathcal G_i\).

The main step is to show that each \(\mathcal G_i\) is irreducible under these rotations.
Local observables realize every matrix on \(\mathcal G_i\) by irreducibility of the GNS representation of \(\eta_i\).
A \(2\pi\) rotation fixes every observable, so \(\E^{-2\pi\I J_i^z}\) commutes with all these matrices and is therefore a scalar.
Since its value on a spin-\(s\) multiplet is \((-1)^{2s}\), the spins at a given end are either all integer or all half-odd-integer.
Any two multiplets at that end would therefore share a magnetization (\(0\) or \(\tfrac12\), respectively).
Pairing them with a fixed magnetization at the other end would produce a joint eigenspace of \(J_\ell^z,J_r^z\) of dimension at least two.

We rule this out in the Marshall basis \cite{Marshall}, where all off-diagonal entries of \(H_L\) are nonpositive.
Suppose such a joint eigenspace exists.
On odd chains we can then construct two orthogonal unit vectors \(u_L,v_L\) with nonnegative entries in this basis and mean excitation energies tending to zero.
For any fixed \(t>0\), the two vectors are therefore almost unchanged by the imaginary-time evolution \(\E^{-t(H_L-E_0(L)\1)}\) as \(L\to\infty\).
Yet this evolution has strictly positive matrix elements between configurations connected by spin exchanges.
Within each end interval, exchanges connect all configurations of a given magnetization.
In Lemma~\ref{lem:transition} we use this positivity and the orthogonality of \(u_L,v_L\) to show that \(\langle u_L,A_Lv_L\rangle\to0\) for every fixed end observable \(A\) preserving the magnetization of each end interval.

In our construction the normalized difference \(\varphi_L=(u_L-v_L)/\sqrt2\) lies in the span of the lowest \(k_0\) states.
We choose it so that \(V_L^*\varphi_L\) converges along a subsequence to a unit vector in the assumed joint eigenspace.
We can realize the projection onto this limit vector by a local observable \(A\) at the ends.
Averaging \(A\) over independent rotations about the \(z\)-axis at the two ends leaves the projection unchanged and makes \(A\) commute with both magnetizations.
Since the mean excitation energies of \(u_L\) and \(v_L\) tend to zero and the gap above the lowest \(k_0\) states is uniform, both vectors approach the span of these states in norm.
The convergence of the matrix elements of \(A_L\) on this subspace now gives \(\langle u_L,A_Lv_L\rangle=\langle u_L,\varphi_L\rangle\langle\varphi_L,v_L\rangle+o(1)\to-\tfrac12\) along the subsequence, a contradiction (Lemma~\ref{lem:weights}).

Each end thus carries a single spin, of common size \(s\) by reflection.
For odd \(L\), the ground multiplet has total spin \(S\) by the Marshall--Lieb--Mattis theorem \cite{Marshall,LiebMattis62}.
As for spin one, we choose \(V_L\) to intertwine spin rotations.
Since the tensor product of two spins \(s\) contains each total spin at most once, \(V_L^*\) maps the highest weight ground vector to a fixed vector \(\xi\) up to phase.
Rotation covariance forces \(\mathbf X_{i,j}=c_j\mathbf J_i\) with \(\sum_{j\ge1}c_j=1\).
Pick \(j\) with \(c_j\ne0\).
For odd \(L\), sites \(j\) and \(L+1-j\) belong to the same sublattice, so the Marshall signs make the transverse correlation \(\langle S_j^- S_{L+1-j}^+\rangle\) nonnegative in the highest weight ground state.
Using the product formula for end observables together with \((J_\ell^++J_r^+)\xi=0\), we find
\[
 0\le \lim_{\substack{L\to\infty\\L\ \mathrm{odd}}}
 \langle S_j^- S_{L+1-j}^+\rangle
 =c_j^2\langle J_\ell^+\xi,J_r^+\xi\rangle
 =-c_j^2\|J_\ell^+\xi\|^2,
\]
where \(S_j^\pm=S_j^x\pm\I S_j^y\) and similarly for the edge spins.
Hence \(J_\ell^+\xi=J_r^+\xi=0\), which forces \(2s=S\).

For spin one, this gives \(k_0=4\).
By Proposition~\ref{prop:next}, the excitation energy \(E_4(L)-E_0(L)\) of the fifth state converges to the gap of a single half-chain.
Whether this gap equals the bulk gap \(\gamma\) remains open.
If it is smaller, the first excited level of either half-chain has even multiplicity (Corollary~\ref{cor:fourfold}).
In this case, at least eight open-chain excitation energies, counted with multiplicity, converge to the half-chain gap.
Indeed, either end can carry the excitation while the other remains in its two-dimensional ground space.

\paragraph{Boundary terms and weak perturbations.}
We may add an arbitrary self-adjoint observable \(B\) at the two ends to both \(H_L\) and \(K_\partial\).
Theorem~\ref{thm:boundary} compares their excitation energies below any cutoff \(E_+<\gamma\) with an error exponentially small in the distance between the end intervals.
The bound is uniform in \(\|B\|\), even when \(B\) couples the ends directly.
For spin one, a fixed nonzero field at one endpoint leaves two levels exponentially close to the ground energy, and the half-chain magnetization along the field sums to \(\tfrac12\) for every \(h>0\) (Theorem~\ref{thm:fields}(1) and Corollary~\ref{cor:moment}).
Fixed nonzero fields at both ends, regardless of their relative directions, produce a unique ground state with a uniform gap for large \(L\) (Theorem~\ref{thm:fields}).
Coupling an extra spin~\(\tfrac12\) to each end with arbitrary fixed antiferromagnetic exchange couplings has the same effect (Corollary~\ref{cor:screen}).

Weak, exponentially decaying perturbations throughout the chain preserve the gap above the lowest \(k_0\) levels \cite[Corollary~2.7]{LocalDetermination}.
Let \(P\) denote the spectral projection onto these \(k_0\) states of the perturbed chain.
We first use spectral flow to identify \(\ran P\) with \(\mathcal G_\ell\otimes\mathcal G_r\).
In these coordinates we can approximate any matrix on either factor by an observable near the corresponding end, but the error bound still contains a term proportional to the perturbation strength.
Using Gaussian energy filtering, we show that for observables \(A,B\) near opposite ends the commutator \([PAP,PBP]\) is exponentially small in \(L\) even at fixed perturbation strength.
This estimate lets us adjust the identification so that the Hamiltonian on the lowest \(k_0\) states is a sum of two end Hamiltonians up to \(O(\E^{-cL})\) (Theorem~\ref{thm:protect}).
For a compact on-site symmetry group, the splitting remains exponentially small for all weak invariant perturbations if and only if both edge representations are irreducible (Corollary~\ref{cor:stable}).
We prove that both bounds in \eqref{eq:four} persist under weak perturbations of the spin-one chain preserving either time reversal or the two \(\pi\) rotations (Corollaries~\ref{cor:stable} and~\ref{cor:TR}).
Even if interior terms break the symmetry, the four energies still agree up to \(C\E^{-cw}\) whenever all terms meeting the first or last \(w\) sites are symmetric (see Proposition~\ref{prop:interior-splitting} and the discussion following it).

\paragraph{The Ogata index and a phase transition.}
For any chain satisfying our bulk hypotheses with an on-site \(\mathbb Z_2\times\mathbb Z_2\) symmetry, the Ogata index is determined by the minimum number of levels approaching the ground energy that can be achieved by symmetry-preserving boundary terms acting separately at the two ends. 
This minimum is four for index \(-1\) and one for index \(+1\), and can be attained with arbitrarily weak boundary terms (Proposition~\ref{prop:minimum}).

We apply this characterization to the spin-one Heisenberg chain with the symmetry generated by the two \(\pi\) rotations.
 Weakening every second bond sufficiently or adding a large positive multiple of \(\sum_j(S_j^z)^2\) reduces this minimum from four to one.
We prove directly from the low-energy spectra of open chains that the Ogata index is locally constant as long as the bulk ground state remains unique and gapped (Lemma~\ref{lem:index-stability}).
Thus, along any continuous path of periodic finite-range interactions joining the Heisenberg point to either regime and preserving both rotations, the bulk gap must close or the infinite chain must have more than one ground state (Corollary~\ref{cor:transition}).

\paragraph{Recovering the edge spins.}
For any state supported on the lowest \(k_0\) levels, separate quantum channels acting on the first and last \(w\) sites (\(3w\le L\)) recover the corresponding density matrix on \(\mathcal G_\ell\otimes\mathcal G_r\) up to an error \(O(\E^{-cw})\) in trace norm.
Up to the same error, the mutual information between the two end intervals equals that between the two factors of \(\mathcal G_\ell\otimes\mathcal G_r\) in the corresponding state (Proposition~\ref{prop:recover}).
In the spin-one Heisenberg chain the edge spins are maximally entangled in the singlet and unentangled in the \(S_{\tot}^z=1\) triplet state.
The mutual information between the ends is therefore \(2\ln2+O(\E^{-cw})\) and \(O(\E^{-cw})\), respectively (Corollary~\ref{cor:MI}).
Under weak perturbations preserving time reversal or the two \(\pi\) rotations, every pure invariant state in the four-dimensional low-energy subspace has maximally entangled edge spins and mutual information \(2\ln2+O(\E^{-cw})\) between the ends (Corollary~\ref{cor:weakMI}).

\section{The spectrum at and below the bulk gap}
\label{sec:theorem}

We begin by describing the excitation energies and low-energy states of a long open chain in terms of its two half-chains, assuming no symmetry beyond periodicity of the bulk interaction.

\subsection{The open chain and its two half-chains}
\label{sec:setup}

To each site \(x\in\Z\) we attach a finite-dimensional Hilbert space \(\mathcal H_x\).
For a finite subset \(X\subset\Z\) we set \(\mathcal H_X=\bigotimes_{x\in X}\mathcal H_x\) and \(\A_X=\mathcal B(\mathcal H_X)\).
Extending local observables by the identity, we write \(\A_U\) for the norm closure of \(\bigcup_{X\subseteq U}\A_X\) over finite \(X\subseteq U\).
An interaction \(\Phi_0\) assigns a self-adjoint operator \(\Phi_0(Z)\in\A_Z\) to each nonempty finite \(Z\subset\Z\).
We assume that \(\Phi_0\) has finite range at most \(R\) for some integer \(R\ge1\) (so \(\Phi_0(Z)=0\) whenever \(\diam Z>R\)) and that both the on-site spaces and \(\Phi_0\) are periodic with period \(m\ge1\), meaning that translating \(\Phi_0(Z)\) by \(m\) yields \(\Phi_0(Z+m)\).
We also assume \(\dim\mathcal H_{[1,m]}\ge2\).
We measure lengths and widths in sites and take all distances in \(\Z\), with \(\dist(X,\varnothing)=\infty\).
We omit the empty set from interaction sums.
Throughout the paper, \(C,c>0\) denote constants independent of the chain length whose values may change from line to line.

For \(U\subseteq\Z\), we restrict the interaction to terms supported in \(U\).
The associated derivation acts on local observables by \(\delta_U(A)=\sum_{Z\subseteq U}[\Phi_0(Z),A]\) and \(\I\overline{\delta_U}\) generates the Heisenberg dynamics \(\tau^U\).
A state \(\eta\) on \(\A_U\) is a ground state if
\begin{equation}
 \operatorname{Re}\eta(A^*\delta_U(A))\ge0
 \qquad\text{for every local } A\in\A_U.
 \label{eq:ground}
\end{equation}
In the GNS representation \((\pi_\eta,\mathcal H_\eta,\Omega_\eta)\) of \(\eta\), the canonical (or GNS) Hamiltonian \(K_\eta\ge0\) satisfies \(K_\eta\Omega_\eta=0\) and
\[
 \E^{\I tK_\eta}\pi_\eta(A)\Omega_\eta=\pi_\eta(\tau_t^U(A))\Omega_\eta,
\]
so that \(K_\eta\pi_\eta(A)\Omega_\eta=\pi_\eta(\delta_U(A))\Omega_\eta\) for local \(A\).
The vectors \(\pi_\eta(A)\Omega_\eta\) with \(A\) local form a core for \(K_\eta\).
For this standard characterization of ground states by positivity of the GNS Hamiltonian, see \cite[Section~2.1]{LocalDetermination}.

\paragraph{Bulk hypotheses.}
We assume that \(\Phi_0\) on \(\Z\) has a unique ground state \(\omega_0\) among states invariant under translation by \(m\), and that its GNS Hamiltonian satisfies
\begin{equation}
 \ker K_{\omega_0}=\C\Omega_{\omega_0},\qquad
 \gamma\coloneqq\inf(\spec K_{\omega_0}\setminus\{0\})>0 .
 \label{eq:bulk}
\end{equation}
By \cite[Theorem~2.2]{LocalDetermination}, \(\omega_0\) is then the unique ground state even without translation invariance.

\begin{figure}[htbp]
\centering
\begin{tikzpicture}[lattice diagram,x=.59cm,y=.72cm]
 \fill[latticegreen!11,rounded corners=3pt] (-.52,1.64) rectangle (4.52,2.38);
 \fill[latticeorange!12,rounded corners=3pt] (12.48,1.64) rectangle (19.52,2.38);
 \draw[black!60] (0,2)--(19,2);
 \foreach \j in {0,...,19}{\fill[black!60] (\j,2) circle[radius=2pt];}
 \foreach \j in {0,...,4}{\fill[latticegreen] (\j,2) circle[radius=2.3pt];}
 \foreach \j in {0,...,6}{\fill[latticeorange] (19-\j,2) circle[radius=2.3pt];}
 \node[left=3pt] at (0,2) {\(\Lambda_L\)};
 \node[below=4pt] at (0,2) {\(a\)};
 \node[below=4pt] at (19,2) {\(b+nm\)};
 \draw[|-|] (-.5,2.72)--node[fill=white,inner sep=2pt]{\(w_\ell\)}(4.5,2.72);
 \draw (4.5,2.72)--node[fill=white,inner sep=2pt]{\(M\)}(12.5,2.72);
 \draw[|-|] (12.5,2.72)--node[fill=white,inner sep=2pt]{\(w_r\)}(19.5,2.72);
 \foreach \x in {2,16}{\draw[->,black!55] (\x,1.58)--(\x,.43);}
 \draw[black!60] (0,0)--(7,0) (12,0)--(19,0);
 \draw[black!60,densely dotted] (7,0)--(8.5,0) (10.5,0)--(12,0);
 \foreach \j in {0,...,7}{
  \fill[black!60] (\j,0) circle[radius=2pt];
  \fill[black!60] (19-\j,0) circle[radius=2pt];}
 \foreach \j in {0,...,4}{\fill[latticegreen] (\j,0) circle[radius=2.3pt];}
 \foreach \j in {0,...,6}{\fill[latticeorange] (19-\j,0) circle[radius=2.3pt];}
 \node[left=3pt] at (0,0) {\(\Gamma_\ell\)};
 \node[right=3pt] at (19,0) {\(\Gamma_r\)};
 \node[below=2pt] at (0,0) {\(a\)};
 \node[below=2pt] at (19,0) {\(b\)};
 \node at (9.5,0) {\(\otimes\)};
 \node at (3.4,-.54) {\(K_\ell\)};
 \node at (15.6,-.54) {\(K_r\)};
\end{tikzpicture}
\caption{An observable on the two colored intervals, separated by \(M=L-w_\ell-w_r\) sites, can act jointly on both ends.
As \(L\) increases by multiples of the period, the endpoints of the half-chains with GNS Hamiltonians \(K_\ell,K_r\) stay fixed.
To identify the right interval in \(\Lambda_L\) with the one in \(\Gamma_r\) we translate it by \(-nm\).}
\label{fig:halves}
\end{figure}
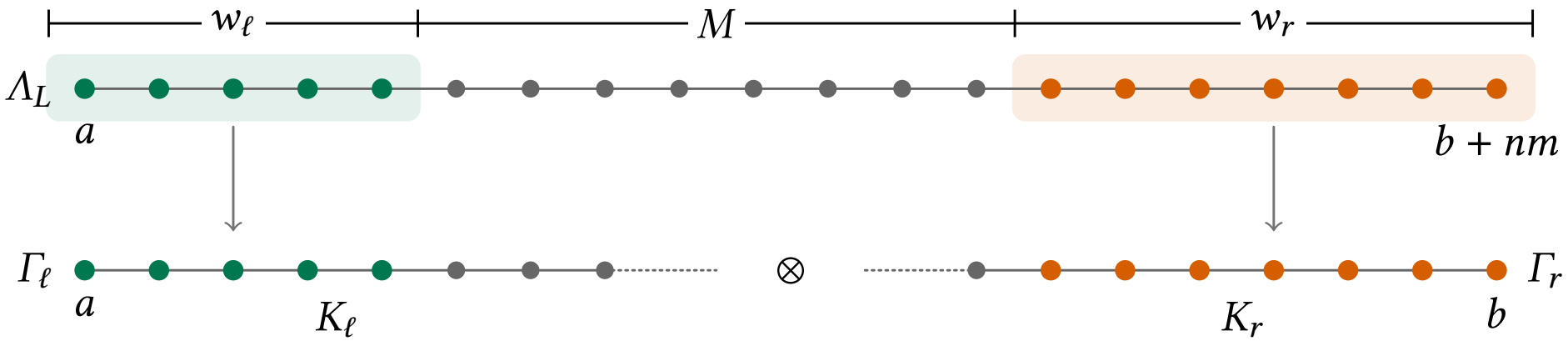

\paragraph{Fixing the ends.}
Because cutting a periodic chain at different bonds can alter the boundary spectrum, we fix both endpoints modulo \(m\) by choosing representatives \(a,b\in\Z\) with \(b<a\).
For large \(n\) we set
\[
 \Lambda_L=[a,b+nm],\quad L=b+nm-a+1,\qquad
 \Gamma_\ell=[a,\infty),\quad \Gamma_r=(-\infty,b],
\]
and let \(L\to\infty\) along this sequence of lengths.
The subscripts \(\ell\) and \(r\) refer to the left and right endpoints of \(\Lambda_L\), respectively, while the condition \(b<a\) keeps the two half-chains disjoint in \(\Z\).
Translating observables on \(\Gamma_r\) by \(nm\) embeds any local observable \(A\) in
\[
 \A_\partial\coloneqq\A_{\Gamma_\ell}\otimes\A_{\Gamma_r}
\]
as an observable \(A_L\) on \(\Lambda_L\) whenever the two supports fit without overlap.
In particular, for integers \(w_\ell,w_r\ge0\) with \(w_\ell+w_r\le L\), this identifies
\[
 \A_\partial(w_\ell,w_r)\coloneqq\A_{[a,a+w_\ell-1]}\otimes\A_{[b-w_r+1,b]}
\]
with the algebra of the first \(w_\ell\) and last \(w_r\) sites of \(\Lambda_L\) (with \(\A_\varnothing=\C\1\)), leaving \(M\coloneqq L-w_\ell-w_r\) sites between the two end intervals (Figure~\ref{fig:halves}).

Let \(E_j(L)\), \(0\le j<\dim\mathcal H_{\Lambda_L}\), be the eigenvalues of \(H_L=\sum_{Z\subseteq\Lambda_L}\Phi_0(Z)\) in nondecreasing order, counted with multiplicity, and set
\[
 G_L=H_L-E_0(L)\1,\qquad P_L(E)=\1_{[0,E]}(G_L).
\]
On each half-chain \(\Gamma_i\) (\(i=\ell,r\)), choose a pure ground state \(\eta_i\) with GNS representation \((\pi_i,\mathcal H_i,\Omega_i)\) and Hamiltonian \(K_i\).
Such states exist because weak-\(*\) limit points of finite-chain ground states are half-chain ground states, and the ground states form a weak-\(*\) compact face \cite[Theorem~5.3.37]{BR2}.
On \(\mathcal H_\partial=\mathcal H_\ell\otimes\mathcal H_r\) we define
\begin{equation}
 \pi_\partial=\pi_\ell\otimes\pi_r,\qquad
 K_\partial=K_\ell\otimes\1+\1\otimes K_r,\qquad
 Q(E)=\1_{[0,E]}(K_\partial).
 \label{eq:ends}
\end{equation}

\subsection{Excitation energies and matrix elements}

For any fixed \(0<E_+<\gamma\) and \(j\ge0\), the truncated excitation energies \(\min\{E_j(L)-E_0(L),E_+\}\) converge exponentially as \(L\) grows \cite[Corollary~2.7]{LocalDetermination}.
The following theorem identifies all limits strictly below \(E_+\) and matches the corresponding spectral subspaces with those of the two half-chains, independently of the choice of pure ground states in \eqref{eq:ends}.

\begin{theorem}[Spectrum below the bulk gap]
\label{thm:product}
Let \(\Phi_0\) satisfy the bulk hypotheses of Section~\ref{sec:setup} and fix both endpoints \(a,b\) modulo \(m\).
\begin{enumerate}
\item \textup{\textbf{Half-chain spectra.}}
On each half-chain all pure ground state representations are unitarily equivalent, and the intertwining unitaries also identify their GNS Hamiltonians.
For every \(0\le E<\gamma\), the spectral subspaces of \(K_\ell\), \(K_r\) and \(K_\partial\) in \([0,E]\) are finite dimensional.

\item \textup{\textbf{Open-chain energies.}}
Fix \(0<E_+<\gamma\).
For \(i=\ell,r\), list the eigenvalues \(\epsilon^i_p\) of \(K_i\) below \(\gamma\) in nondecreasing order with multiplicity, starting at \(p=0\), and let \(e_0\le\cdots\le e_{N-1}\) be the sums
\begin{equation}
 \epsilon^\ell_p+\epsilon^r_q<E_+,
 \label{eq:sums}
\end{equation}
counting each pair \((p,q)\) once.
Then there are \(C,c>0\) such that for all sufficiently large \(L\),
\begin{equation}
 \begin{aligned}
 \max_{0\le j<N}\big|E_j(L)-E_0(L)-e_j\big|&\le C\E^{-cL},\\
 E_N(L)-E_0(L)&\ge E_+-C\E^{-cL}.
 \end{aligned}
 \label{eq:capped}
\end{equation}

\item \textup{\textbf{Identification of the states.}}
Fix \(0<E<\gamma\) outside \(\spec K_\partial\).
There are \(C,c>0\) such that for every sufficiently large \(L\) there exists a unitary \(V_L:\ran Q(E)\to\ran P_L(E)\) satisfying
\begin{align}
 \|V_L^*G_L V_L-K_\partial|_{\ran Q(E)}\|&\le C\E^{-cL},
 \label{eq:Venergy}\\
 \|V_L^*A_L V_L-Q(E)\pi_\partial(A)Q(E)\|&\le C\E^{-cM}\|A\|
 \label{eq:Vlocal}
\end{align}
for all \(w_\ell,w_r\ge0\) with \(M=L-w_\ell-w_r\ge0\) and all \(A\in\A_\partial(w_\ell,w_r)\).
\end{enumerate}
\end{theorem}

Note that part~2 allows \(E_+\) to coincide with a limiting excitation energy, whereas in part~3 we place \(E\) in a spectral gap so that \(\ran Q(E)\) and \(\ran P_L(E)\) have equal dimension for large \(L\).
The same unitary \(V_L\) works simultaneously for all end intervals and all observables in \eqref{eq:Vlocal}, including those acting jointly on both ends.

At zero excitation energy, Theorem~\ref{thm:product} relates the number of open-chain levels approaching the ground energy to the ground states of the two half-chains.

\begin{corollary}[Ground states of the half-chains and the lowest open-chain levels]
\label{cor:k}
Assume the hypotheses of Theorem~\ref{thm:product} with endpoints \(a,b\) fixed modulo \(m\), and put \(p_i=\1_{\{0\}}(K_i)\), \(\mathcal G_i=\ker K_i\) and \(n_i=\dim\mathcal G_i\) for \(i=\ell,r\).
\begin{enumerate}
\item For \(i=\ell,r\), the map
\begin{equation}
 D\longmapsto\bigl[A\longmapsto\Tr_{\mathcal G_i}(D\,p_i\pi_i(A)p_i)\bigr]
 \label{eq:allstates}
\end{equation}
is an affine bijection from the density matrices on \(\mathcal G_i\) onto all ground states on \(\Gamma_i\).
In particular, the ground state set has real affine dimension \(n_i^2-1\).
\item Let \(k_0\) be the number of indices \(j\) for which \(E_j(L)-E_0(L)\to0\).
Then
\begin{equation}
 k_0 =n_\ell n_r ,
 \label{eq:k}
\end{equation}
and there exist \(C,c,d>0\) such that for all sufficiently large \(L\),
\begin{equation}
 E_{k_0-1}(L)-E_0(L)\le C\E^{-cL},\qquad
 E_{k_0}(L)-E_{k_0-1}(L)\ge d.
 \label{eq:k-gap}
\end{equation}
\item If, for arbitrarily large \(L\), a unitary \(\mathcal R_L\) commuting with \(H_L\) exchanges the on-site algebras by reflection of \(\Lambda_L\), then \(n_\ell=n_r\).
\end{enumerate}
\end{corollary}

For \(0<E<\gamma\) sufficiently small we have \(Q(E)=p_\ell\otimes p_r\), so for any \(A_\ell\otimes A_r\in\A_\partial(w_\ell,w_r)\) of norm at most one, \eqref{eq:Vlocal} yields
\begin{equation}
 V_L^*(A_\ell\otimes A_r)_L V_L
 =p_\ell\pi_\ell(A_\ell)p_\ell\otimes p_r\pi_r(A_r)p_r+O(\E^{-cM}).
 \label{eq:endproduct}
\end{equation}
We use this formula to compute correlations between the ends.
Applying \eqref{eq:Vlocal} to each factor separately would insert a projection between them and miss contributions from intermediate states outside \(\ran P_L(E)\).

For reflection-symmetric chains, we can also use \eqref{eq:k} to infer the dimensions of the half-chain ground spaces from the open-chain spectrum.
In the spin-\(S\) AKLT chain, for example, the \((S+1)^2\)-dimensional open-chain ground space and its uniform gap yield \(n_\ell=n_r=S+1\) \cite{AKLT,FNW92,Nachtergaele96}.
In general the two factors need not be equal, as illustrated by the product vacua with boundary states of Bachmann and Nachtergaele \cite{BN14}.
For a simple example, take a spin-\(\tfrac12\) chain with a triplet projection on each bond \(\{2j-1,2j\}\) and no other terms.
Cutting a singlet leaves a free spin, so \(n_\ell=2\) for even \(a\) and \(n_r=2\) for odd \(b\).
In each case the opposite parity gives dimension one.

\subsection{Boundary operators of arbitrary strength}
\label{sec:boundary}

We extend Theorem~\ref{thm:product} to arbitrary boundary operators \(B\) with bounds uniform in \(B\), even when \(B\) couples the ends directly.
In Section~\ref{sec:fields} this uniformity lets us handle boundary magnetic fields that grow with \(L\) or shrink to the scale of the singlet--triplet splitting in \eqref{eq:four}.

For a self-adjoint \(B\in\A_\partial(w_\ell,w_r)\), set
\[
 H_L(B)=H_L+B_L,\qquad G_L(B)=H_L(B)-E_0(L,B)\1 ,
\]
where \(E_j(L,B)\) are the eigenvalues of \(H_L(B)\) in nondecreasing order with multiplicity.
A ground state of the two half-chains with boundary operator \(B\) is a state on \(\A_\partial\) satisfying \eqref{eq:ground} for the derivation
\[
 \delta_\partial=\delta_{\Gamma_\ell}\otimes\mathrm{id}
                 +\mathrm{id}\otimes\delta_{\Gamma_r}+[B,\cdot\,],
\]
where \(\delta_{\Gamma_i}\) includes only bulk terms contained in \(\Gamma_i\), so that only \(B\) can couple the two halves (on a single half-chain with boundary operator \(B_i\) we use \(\delta_{\Gamma_i}+[B_i,\cdot\,]\)).
On the two half-chains we define
\[
 K_\partial(B)=K_\partial+\pi_\partial(B)-\inf\spec(K_\partial+\pi_\partial(B))\1 ,
\]
and write \(P_L(B,E)\) and \(Q(B,E)\) for the spectral projections of \(G_L(B)\) and \(K_\partial(B)\) onto \([0,E]\).

\begin{theorem}[Arbitrary boundary operators]
\label{thm:boundary}
Let \(\Phi_0\) satisfy the bulk hypotheses of Section~\ref{sec:setup} and fix both endpoints \(a,b\) modulo \(m\).
For each \(0<E_+<\gamma\) there exist \(C,c>0\) and \(M_0\) such that the following hold for all \(w_\ell,w_r\ge0\) and every self-adjoint \(B\in\A_\partial(w_\ell,w_r)\).
Parts~2 and~3 hold for every chain length \(L\) satisfying \(M=L-w_\ell-w_r\ge M_0\).
\begin{enumerate}
 \item \textup{\textbf{Half-chain spectra.}}
 Every pure ground state representation of the two half-chains with boundary operator \(B\) is unitarily equivalent to \(\pi_\partial\), with GNS Hamiltonian \(K_\partial(B)\).
 Zero is an eigenvalue of \(K_\partial(B)\), and its spectral subspace in \([0,E]\) is finite dimensional for every \(0\le E<\gamma\).

 If \(B=B_\ell\otimes\1+\1\otimes B_r\) with self-adjoint \(B_\ell,B_r\), the same statements hold on each \(\Gamma_i\) with boundary operator \(B_i\), representation \(\pi_i\) and Hamiltonian
 \begin{equation}
  K_i(B_i)=K_i+\pi_i(B_i)-\min\spec(K_i+\pi_i(B_i))\1 ,
  \qquad i=\ell,r ,
  \label{eq:Kboundary}
 \end{equation}
 and \(K_\partial(B)=K_\ell(B_\ell)\otimes\1+\1\otimes K_r(B_r)\).

 \item \textup{\textbf{Open-chain energies.}}
 Let \(e_0(B)\le\cdots\le e_{N-1}(B)\) be the eigenvalues of \(K_\partial(B)\) below \(E_+\), counted with multiplicity.
 Then \(N<\dim\mathcal H_{\Lambda_L}\) and
 \begin{equation}
  \begin{aligned}
  \max_{0\le j<N}\big|E_j(L,B)-E_0(L,B)-e_j(B)\big|&\le C\E^{-cM},\\
  E_N(L,B)-E_0(L,B)&\ge E_+-C\E^{-cM}.
  \end{aligned}
  \label{eq:uniformB}
 \end{equation}
 For separate boundary operators the \(e_j(B)\) are the sums in \eqref{eq:sums} with \(K_i(B_i)\) in place of \(K_i\).

 \item \textup{\textbf{Identification of the states.}}
 Let \(0<E\le E_+\) satisfy \(\dist(E,\spec K_\partial(B))\ge\E^{-cM}\).
 There is a unitary \(V_L:\ran Q(B,E)\to\ran P_L(B,E)\) such that
 \begin{equation}
  \begin{aligned}
   \|V_L^*G_L(B)V_L-K_\partial(B)|_{\ran Q(B,E)}\|&\le C\E^{-cM},\\
   \|V_L^*A_LV_L-Q(B,E)\pi_\partial(A)Q(B,E)\|&\le C\E^{-cM}\|A\|
        \qquad(A\in\A_\partial(w_\ell,w_r)).
  \end{aligned}
  \label{eq:uniformmatrices}
 \end{equation}
 For fixed \(L,B,E\), a single unitary \(V_L\) works simultaneously for all \(w_\ell,w_r\) such that \(B\in\A_\partial(w_\ell,w_r)\), \(M\ge M_0\) and \(\dist(E,\spec K_\partial(B))\ge\E^{-cM}\).
\end{enumerate}
For fixed separate boundary operators \(B_\ell,B_r\), Corollary~\ref{cor:k} holds with \(H_L(B)\) and \(K_i(B_i)\) in place of \(H_L\) and \(K_i\).
\end{theorem}

When \(B\) depends on \(L\), we compare the open chain and the two half-chains at each length using the same \(B\).
The first \(N\) excitation energies agree up to \(C\E^{-cM}\) by \eqref{eq:uniformB}.
Under the separation condition in part~3, \eqref{eq:uniformmatrices} gives the same bound for matrix elements of boundary observables of norm at most one.
In Section~\ref{sec:remote} we use part~3 for boundary fields tending to zero with \(L\), with a cutoff \(E\) that also tends to zero.

Coupling the two ends also allows us to compare a ring containing a local impurity with the full infinite chain carrying the same impurity.
Take \(b=a-1\), choose a local self-adjoint observable \(V\) near the cut and set
\[
 B=V+\sum_{\substack{Z\cap\Gamma_\ell\ne\varnothing\\ Z\cap\Gamma_r\ne\varnothing}}\Phi_0(Z).
\]
The crossing terms close the finite chain into a ring and join the two half-chains into the line, so Lemma~\ref{lem:tails} gives
\[
 K_\partial(B)\simeq K_{\omega_0}+\pi_{\omega_0}(V)
 -\inf\spec\bigl(K_{\omega_0}+\pi_{\omega_0}(V)\bigr)\1.
\]
For every \(e_j(B)<\gamma\), the ring excitation energy \(E_j(L,B)-E_0(L,B)\) converges exponentially to \(e_j(B)\) by \eqref{eq:uniformB}.
By \eqref{eq:tails}, the corresponding eigenstates on the line agree locally with the bulk ground state up to an error exponentially small in the distance from the impurity.

\subsection{The threshold for bulk excitations}
\label{sec:threshold}

For free ends, Theorem~\ref{thm:product} identifies \(\lim_{L\to\infty}(E_{k_0}(L)-E_0(L))\) whenever at least one half-chain has an eigenvalue in \((0,\gamma)\).
Otherwise it only implies \(\liminf_{L\to\infty}(E_{k_0}(L)-E_0(L))\ge\gamma\).
The next proposition locates the bottom of the essential spectrum of the half-chain Hamiltonians and shows that the limit equals \(\gamma\) in the latter case.

\begin{proposition}[Threshold for bulk excitations]
\label{prop:next}
Assume the hypotheses of Theorem~\ref{thm:product}.
\begin{enumerate}
 \item Let \(K\) be either \(K_i(B_i)\) or \(K_\partial(B)\) for fixed self-adjoint boundary operators of finite support as in Theorem~\ref{thm:boundary}.
 Then
 \begin{equation}
  \min\spec_{\mathrm{ess}} K=\gamma,\qquad
  \lambda+\nu\in\spec_{\mathrm{ess}} K
  \quad\bigl(\lambda\in\spec K,\ \nu\in\spec K_{\omega_0}\setminus\{0\}\bigr).
  \label{eq:essential}
 \end{equation}
 \item Fix a self-adjoint \(B\in\A_\partial(w_\ell,w_r)\).
 For every bounded open interval \(I\),
 \begin{equation}
  \liminf_{L\to\infty}\operatorname{rank}\1_I(G_L(B))
  \ge \operatorname{rank}\1_I(K_\partial(B)).
  \label{eq:rank-lower}
 \end{equation}
 If \(K_\partial(B)\) has exactly \(N<\infty\) eigenvalues below \(\gamma\) (counted with multiplicity), then \(E_j(L,B)-E_0(L,B)\to\gamma\) for every fixed \(j\ge N\).
 \item For free ends, the half-chain gaps \(\Delta_i\coloneqq\inf(\spec K_i\setminus\{0\})\) (\(i=\ell,r\)) satisfy \(0<\Delta_i\le\gamma\) and
 \begin{equation}
  \lim_{L\to\infty}\bigl(E_{k_0}(L)-E_0(L)\bigr)
    =\min\{\Delta_\ell,\Delta_r\}.
  \label{eq:next}
 \end{equation}
\end{enumerate}
\end{proposition}

\section{Proof of the spectral formula}
\label{sec:proof}

We prove Theorems~\ref{thm:product} and~\ref{thm:boundary} together, taking \(B=0\) for free ends.
By comparing the low-energy subspaces at lengths \(L\) and \(L+m\), we obtain limiting matrices for \(G_L(B)\) and for observables \(A_L\) near the ends.
We then identify these limits with the matrices of \(K_\partial(B)\) and \(\pi_\partial(A)\) on the corresponding spectral subspace of the two half-chains.

\subsection{Comparing the low-energy subspaces at successive lengths}
\label{sec:insert}

Given an initial length \(L\), end widths \(w_\ell,w_r\ge0\), and a self-adjoint \(B\in\A_\partial(w_\ell,w_r)\), we hold \(B,w_\ell,w_r\) fixed and embed the chain into the sequence of lengths \(L,L+m,L+2m,\ldots\), keeping all constants independent of \(B,w_\ell,w_r\).

Fix \(0<E_+<\gamma\) and set
\[
 I_t=[a+w_\ell+t,b+nm-w_r-t]\qquad(t\in\Z,\ 0\le 2t\le M),
\]
so that \(I_0\) is the middle interval of length \(M=L-w_\ell-w_r\) between the end intervals, and \(I_t\) is obtained by removing \(t\) sites from each end of \(I_0\).
On the two half-chains we write \(\mathcal B_t\coloneqq\A_\partial(w_\ell+t,w_r+t)\) for the algebra of the enlarged end intervals (\(t\ge0\)).
Applying \cite[Corollary~2.3, Eqs.~(7)--(8)]{LocalDetermination} on \(I_0\) yields
\begin{equation}
 \|P_L(B,E_+)(A-\omega_0(A)\1)P_L(B,E_+)\|
 \le C\E^{-ct}\|A\|\qquad(A\in\A_{I_t}),
 \label{eq:middle}
\end{equation}
because at most two sites of \(I_t\) lie at each distance from \(I_0^c\), so \(\sum_{x\in I_t}\E^{-c\dist(x,I_0^c)}\le 2\sum_{d\ge t+1}\E^{-cd}\).

\emph{Inserting one period.}
Following the energy comparison of \cite[Section~7.2]{LocalDetermination} (which builds on \cite[Supplement, Proposition~IV.1]{LiZou}), we insert \(m\) sites in the middle of \(I_0\) and shift all sites to their right by \(m\).
Assigning energy zero to a unit vector \(\chi\) on the inserted sites and energy \(2\gamma\) to its orthogonal complement extends \(H_L(B)\) to the longer chain as
\[
 \widetilde H_L(B)=H_L(B)\otimes\1+
              2\gamma\,\1\otimes(\1-|\chi\rangle\langle\chi|).
\]
Since \(E_+<\gamma\), its low-energy spectral projection is simply
\[
 \1_{[0,E_+]}\bigl(\widetilde H_L(B)-E_0(L,B)\1\bigr)
 =P_L(B,E_+)\otimes|\chi\rangle\langle\chi|,
\]
so no spurious low-energy levels enter the min--max comparison.

We construct the insertion unitary on two auxiliary rings so that it is independent of \(B\).
For large \(M\), remove the two end intervals from each chain and close the remaining intervals of lengths \(M\) and \(M+m\) into rings.
To make both ring lengths multiples of \(m\), we first append the same number of sites (\(<m\)) on the right of each interval.
Let \(H_{\mathrm{per}},H'_{\mathrm{per}}\) be the ring Hamiltonians, \(e,e'\) their ground energies, and \(\Omega,\Omega'\) their normalized ground vectors.
Remove \(\lfloor M/3\rfloor\) sites from each end of the interior interval of length \(M+m\) and call the remaining interval \(J\).
By \cite[Section~7.2, Eq.~(66)]{LocalDetermination} there is a unitary \(W\in\A_J\) with
\[
 \|W(\Omega\otimes\chi)-\Omega'\|\le C\E^{-cM},
\]
with constants uniform over the finitely many cut positions modulo \(m\).

Put \(\kappa=e'-e\) and
\begin{equation}
 F=W^*H_{L+m}(B)W-\widetilde H_L(B)-\kappa\1.
 \label{eq:insertion-error}
\end{equation}
By periodicity, all bulk terms disjoint from \(J\) cancel in \eqref{eq:insertion-error}, and \(W^*B_{L+m}W=B_L\otimes\1\).
Hence \(F\) and \(WFW^*\) are supported in the \(R\)-neighborhood of \(J\) (at distance at least \(\lfloor M/3\rfloor-R\) from the end intervals) and have norm \(O(M)\).
Since the terms added to close the two rings likewise cancel, \(F\) coincides on these interior sites with the analogous operator built from \(H_{\mathrm{per}}\) and \(H'_{\mathrm{per}}\).
In particular,
\[
 F(\Omega\otimes\chi)=W^*(H'_{\mathrm{per}}-e'\1)
                      \bigl(W(\Omega\otimes\chi)-\Omega'\bigr),
\]
and because \(\|H'_{\mathrm{per}}-e'\1\|=O(M)\), we obtain \(\|F(\Omega\otimes\chi)\|\le CM\E^{-cM}\) and
\[
 \|FW^*\Omega'\|
 \le \|F(\Omega\otimes\chi)\|+\|F\|\,\|W^*\Omega'-\Omega\otimes\chi\|
 \le CM\E^{-cM}.
\]

We claim that for any unit vectors \(\psi\in\ran P_L(B,E_+)\) and \(\psi'\in\ran P_{L+m}(B,E_+)\),
\begin{equation}
 \|F(\psi\otimes\chi)\|+\|FW^*\psi'\|\le C\E^{-cM}.
 \label{eq:bothinsertions}
\end{equation}
Indeed, the two squared norms are the expectations of \((\1\otimes\langle\chi|)F^2(\1\otimes|\chi\rangle)\) in \(\psi\) and of \(WF^2W^*\) in \(\psi'\).
To apply \eqref{eq:middle} to the rings, we cut each ring just before the first interior site and treat the crossing terms as a boundary operator of width \(R\).
We can then compare the first expectation with that in \(\Omega\) and the second with that in \(\Omega'\).
Both observables have norm \(O(M^2)\) and lie at distance at least \(\lfloor M/3\rfloor-2R\) from the respective end regions, so both differences are exponentially small in \(M\).
Combining this with the ring bounds and taking square roots establishes \eqref{eq:bothinsertions} after decreasing \(c\).

Taking ground vectors in \eqref{eq:bothinsertions} and applying the variational principle in both directions gives \(|E_0(L+m,B)-E_0(L,B)-\kappa|\le C\E^{-cM}\).
For the isometry \(\iota_L\psi=W(\psi\otimes\chi)\), equation \eqref{eq:insertion-error} implies \((H_{L+m}(B)\iota_L-\iota_L H_L(B)-\kappa\iota_L)\psi=WF(\psi\otimes\chi)\).
After subtracting the ground energies we obtain from \eqref{eq:bothinsertions}
\begin{equation}
 \|(G_{L+m}(B)\iota_L-\iota_LG_L(B))P_L(B,E_+)\|\le C\E^{-cM}.
 \label{eq:insertG}
\end{equation}
Since \(W\) acts trivially on the two enlarged end intervals defining \(\mathcal B_{\lfloor M/3\rfloor}\), we also have
\begin{equation}
 A_{L+m}\iota_L=\iota_L A_L
   \qquad\bigl(A\in\mathcal B_{\lfloor M/3\rfloor}\bigr).
 \label{eq:insertA}
\end{equation}

\emph{Limiting excitation energies.}
Because the number of levels below \(E_+\) may vary with \(L\), we truncate at \(E_+\), setting \(f_{j,L}=\min\{E_j(L,B)-E_0(L,B),E_+\}\) for \(0\le j<\dim\mathcal H_{\Lambda_L}\) and \(f_{j,L}=E_+\) for larger \(j\).
This sequence is identical for \(H_L(B)\) and \(\widetilde H_L(B)\).
If \(f_{j,L}<E_+\), we apply \(W\) to the lowest \(j+1\) eigenvectors of \(\widetilde H_L(B)\) to obtain a trial space for \(H_{L+m}(B)\).
By \eqref{eq:bothinsertions} and the bound on the ground energy shift, the min--max principle gives \(f_{j,L+m}\le f_{j,L}+C\E^{-cM}\).
If \(f_{j,L+m}<E_+\), applying \(W^*\) to the lowest \(j+1\) eigenvectors of \(H_{L+m}(B)\) proves \(f_{j,L}\le f_{j,L+m}+C\E^{-cM}\).
Each inequality holds trivially when the truncated energy on its right equals \(E_+\).

Summing over successive lengths at fixed \(B,w_\ell,w_r\) produces limits \(f_j\) satisfying
\begin{equation}
 \sup_{j\ge0}|f_{j,L}-f_j|\le C\E^{-cM}.
 \label{eq:level-limit}
\end{equation}
Since each finite-chain sequence is eventually constant at \(E_+\), uniform convergence implies \(f_j\to E_+\) as \(j\to\infty\).
At any lower cutoff \(E<E_+\) the limits are \(\min\{f_j,E\}\), so varying \(E_+<\gamma\) defines a single list \(\Sigma_B\) of limiting excitation energies below \(\gamma\), counted with multiplicity and finite on every compact subinterval of \([0,\gamma)\).

\emph{Identifying the subspaces.}
To turn \(\iota_L\) into a unitary between subspaces of equal dimension, fix \(E\in(0,E_+)\) outside \(\Sigma_B\), put \(P_L=P_L(B,E)\), and set
\[
 2d=\min\{1,\dist(E,\Sigma_B),E_+-E\}.
\]
Choose \(c>0\) so that the errors in \eqref{eq:insertG} and \eqref{eq:level-limit} are at most \(C\E^{-3cM}\).
Whenever \(2d\ge\E^{-cM}\) and \(M\ge M_0\) (with \(M_0\) independent of \(B,w_\ell,w_r,E\)), the error in \eqref{eq:level-limit} is smaller than \(d\).
Since every \(f_j\) lies at distance at least \(2d\) from \(E\), it follows that
\begin{equation}
 \operatorname{rank}P_L=\#\{\epsilon\in\Sigma_B\,|\,\epsilon<E\},
 \qquad \spec G_L(B)\cap[E-d,E+d]=\varnothing .
 \label{eq:cutgap}
\end{equation}

\begin{lemma}
\label{lem:successor}
For \(M\ge M_0\) with \(2d\ge\E^{-cM}\), there is a unitary \(U_L:\ran P_L\to\ran P_{L+m}\) such that
\begin{equation}
 \|U_L-\iota_L|_{\ran P_L}\|+
 \|U_L^*G_{L+m}(B)U_L-G_L(B)|_{\ran P_L}\|\le C\E^{-cM}.
 \label{eq:closeU}
\end{equation}
\end{lemma}

\begin{proof}
Restrict \(\iota_L\) to \(\ran P_L\) and write \(P'=P_{L+m}\), \(H=G_L(B)|_{\ran P_L}\), and \(H'=G_{L+m}(B)\).
Equation~\eqref{eq:insertG} bounds the norm of \(R_L=H'\iota_L-\iota_L H\) by \(C\E^{-3cM}\).
Integrating the derivative of \(\E^{-tH'}(\1-P')\iota_L\E^{tH}\) and using \(H\le(E-d)\1\) alongside \(H'\ge E+d\) on \(\ran(\1-P')\) gives
\[
 (\1-P')\iota_L=\int_0^\infty \E^{-tH'}(\1-P')R_L\E^{tH}\,\dd t,\qquad
 \|(\1-P')\iota_L\|\le\frac{\|R_L\|}{2d}\le C\E^{-2cM}.
\]
Hence \(\iota_L^*P'\iota_L=\1+O(\E^{-4cM})\), which is invertible after increasing \(M_0\) if necessary.
Since \(\operatorname{rank}P_L=\operatorname{rank}P'\) by \eqref{eq:cutgap}, \(U_L=P'\iota_L(\iota_L^*P'\iota_L)^{-1/2}\) is unitary onto \(\ran P'\) and satisfies \(\|U_L-\iota_L\|\le C\E^{-2cM}\) (with \(\|U_L-P'\iota_L\|\le C\E^{-4cM}\)).
From \(H'P'\iota_L-P'\iota_L H=P'R_L\) and \(\|H'P'\|\le E\), we deduce
\[
 \|H'U_L-U_LH\|\le\|R_L\|+2E\|U_L-P'\iota_L\|\le C\E^{-3cM},
\]
which proves \eqref{eq:closeU} with constants independent of the rank and of \(\|B\|\).
\end{proof}

Once \(2d\ge\E^{-cM}\) holds, it persists at every subsequent length.
At the first such \(M\ge M_0\), choose a Hilbert space \(\mathcal D\) of dimension \(\operatorname{rank}P_L\) and a unitary \(v_L:\mathcal D\to\ran P_L\).
For successive lengths define \(v_{L+m}=U_L v_L\) with \(U_L\) from Lemma~\ref{lem:successor}.
For \(D_L=v_L^*G_L(B)v_L\) and \(T_L(A)=v_L^*A_Lv_L\), equations~\eqref{eq:insertA} and~\eqref{eq:closeU} give
\[
 \|D_{L+m}-D_L\|\le C\E^{-cM},
 \qquad
 \|T_{L+m}(A)-T_L(A)\|\le C\E^{-cM}\|A\|
 \quad\bigl(A\in\mathcal B_{\lfloor M/3\rfloor}\bigr).
\]
Since \(\mathcal B_{\lfloor M/3\rfloor}\subseteq\mathcal B_{\lfloor(M+km)/3\rfloor}\) for all \(k\ge0\), summing over \(L,L+m,L+2m,\ldots\) for a fixed \(A\) produces a positive matrix \(D\) on \(\mathcal D\) and a linear map \(T\) on local observables in \(\A_\partial\) such that
\begin{equation}
 \|D_L-D\|\le C\E^{-cM},
 \qquad
 \|T_L(A)-T(A)\|\le C\E^{-cM}\|A\|
 \quad\bigl(A\in\mathcal B_{\lfloor M/3\rfloor}\bigr).
 \label{eq:limits}
\end{equation}
The eigenvalues of \(D\) are precisely the entries of \(\Sigma_B\) below \(E\), counted with multiplicity.
As a limit of the unital completely positive maps \(A\mapsto v_L^*A_Lv_L\) on each pair of end intervals, \(T\) extends to a unital completely positive map \(T:\A_\partial\to\mathcal B(\mathcal D)\).

\subsection{Identifying the limiting spectral subspace}
\label{sec:limiting-subspace}

We now identify \(\mathcal D\) with the spectral subspace of \(K_\partial(B)\) in \([0,E]\) and show that \(D\) and \(T(A)\) give the matrices of the Hamiltonian and observables on this subspace.
To realize all limiting low-energy vectors in the GNS representation of a single ground state, we use the following consequence of local determination.
By \eqref{eq:middle}, any two low-energy unit vectors have nearly identical reduced states in the middle of the chain, so a unitary acting near the ends can approximately map one vector to the other.

\begin{lemma}
\label{lem:connect}
For any unit vectors \(\psi,\varphi\in\ran P_L(B,E_+)\) and any integer \(t\ge0\) with \(2t\le M\),
\begin{equation}
 \max_{W\in\mathcal B_t\ \mathrm{unitary}}
 |\langle\psi,W_L\varphi\rangle|\ge 1-C\E^{-ct}.
 \label{eq:finiteconnect}
\end{equation}
The limiting map \(T\) satisfies, for all unit vectors \(u,v\in\mathcal D\) and integers \(t\ge0\),
\begin{equation}
 \max_{W\in\mathcal B_t\ \mathrm{unitary}}
 |\langle u,T(W)v\rangle|\ge 1-C\E^{-ct}.
 \label{eq:limitconnect}
\end{equation}
\end{lemma}

\begin{proof}
By \eqref{eq:middle} and trace norm duality, the reduced states of \(\psi\) and \(\varphi\) on \(I_t\) differ in trace norm by at most \(2C\E^{-ct}\).
Since \(\psi\) and \(\varphi\) purify these states with the enlarged end intervals as the purifying system, Uhlmann's theorem and the Fuchs--van de Graaf inequalities \cite[Theorems~3.22 and~3.33]{Watrous} yield \eqref{eq:finiteconnect}.
For fixed \(t\), take \(\psi=v_Lu\) and \(\varphi=v_Lv\) in \eqref{eq:finiteconnect}.
The convergence in \eqref{eq:limits} is uniform over unitaries \(W\in\mathcal B_t\), so we obtain \eqref{eq:limitconnect} as \(L\to\infty\).
\end{proof}

By \eqref{eq:limits}, \(\min\spec D=\lim_{L\to\infty}\min\spec D_L=0\).
Choose a unit vector \(e\in\ker D\) and set \(\psi_L=v_Le\).
Then
\begin{equation}
 \|G_L(B)\psi_L\|=\|D_Le\|\le C\E^{-cM},\qquad
 \rho(A)\coloneqq\langle e,T(A)e\rangle
 =\lim_{L\to\infty}\langle\psi_L,A_L\psi_L\rangle
 \label{eq:limiting-state}
\end{equation}
for every local \(A\in\A_\partial\), defining a state \(\rho\) on \(\A_\partial\).
For any fixed local \(A\) and sufficiently large \(L\), finite range gives \([G_L(B),A_L]=(\delta_\partial(A))_L\) with the derivation \(\delta_\partial\) of Section~\ref{sec:boundary}.
Since \(\langle\psi_L,A_L^*A_L G_L(B)\psi_L\rangle\to0\) by \eqref{eq:limiting-state} and \(G_L(B)\ge0\), we have
\[
 \rho(A^*\delta_\partial(A))
  =\lim_{L\to\infty}\langle\psi_L,A_L^*[G_L(B),A_L]\psi_L\rangle
  =\lim_{L\to\infty}\langle A_L\psi_L,G_L(B)A_L\psi_L\rangle\ge0,
\]
so \(\rho\) is a ground state of the two half-chains with boundary operator \(B\).

By Stinespring's theorem \cite{Stinespring}, the unital completely positive map \(T\) can be dilated as
\[
 T(A)=Y^*\pi(A)Y,\qquad
 \mathcal H=\overline{\operatorname{span}}\{\pi(A)Yu\mid A\in\A_\partial,\ u\in\mathcal D\}
\]
for a representation \((\pi,\mathcal H)\) of \(\A_\partial\) and an isometry \(Y:\mathcal D\to\mathcal H\).
Set \(\Omega=Ye\), so that \(\rho(A)=\langle\Omega,\pi(A)\Omega\rangle\).

\begin{lemma}
\label{lem:identify}
The vector \(\Omega\) is cyclic for \(\pi\).
If \(K\) is the canonical Hamiltonian of \(\rho\) in this representation, then
\begin{equation}
 \ran Y=\ran\1_{[0,E]}(K),\qquad KY=YD,\qquad Y^*\pi(A)Y=T(A)\quad(A\in\A_\partial),
 \label{eq:identify}
\end{equation}
and \(K\) has no spectrum in \((E-d,E+d)\).
\end{lemma}

\begin{proof}
Given any unit vector \(u\in\mathcal D\) and \(t\ge0\), choose a maximizing unitary \(W\) in \eqref{eq:limitconnect} with \(v=e\) and adjust its phase so that
\[
 \|\pi(W)Ye-Yu\|^2=2-2|\langle u,T(W)e\rangle|\le 2C\E^{-ct}.
\]
Letting \(t\to\infty\) shows that the cyclic subspace of \(\Omega\) contains \(Y\mathcal D\).
It thus contains the span of all \(\pi(A)Yu\), which is dense in \(\mathcal H\) by construction.

For any fixed local \(A\) and large \(L\), \(G_L(B)v_L=v_LD_L\) implies \(T_L(\delta_\partial(A))=v_L^*[G_L(B),A_L]v_L=[D_L,T_L(A)]\), and hence \(T(\delta_\partial(A))=[D,T(A)]\).
Since \(Ye=\Omega\) and \(De=0\),
\[
 Y^*K\pi(A)\Omega=Y^*\pi(\delta_\partial(A))Ye
 =T(\delta_\partial(A))e=DY^*\pi(A)\Omega .
\]
Because local vectors form a core for \(K\), we obtain \(Y^*K=DY^*\) on \(\operatorname{dom}K\), and taking adjoints gives \(KY=YD\).

Finally, since \(v_Lv_L^*=P_L\), \eqref{eq:cutgap} implies \(G_L(B)\ge(E+d)(\1-v_Lv_L^*)\).
For local \(A\), we have \(v_L^*A_L\psi_L=T_L(A)e\to T(A)e=Y^*\pi(A)\Omega\) by \eqref{eq:limits}, so for \(x=\pi(A)\Omega\) the identity for \(\rho(A^*\delta_\partial(A))\) above and \eqref{eq:limiting-state} give
\[
 \langle x,Kx\rangle
 =\lim_{L\to\infty}\langle A_L\psi_L,G_L(B) A_L\psi_L\rangle
 \ge (E+d)\bigl(\|x\|^2-\|Y^*x\|^2\bigr).
\]
By the core property, \(K\ge E+d\) on \((\ran Y)^\perp\), whereas on \(\ran Y\) we have \(\spec(K|_{\ran Y})=\spec D\subseteq[0,E-d]\).
Hence \(\1_{[0,E]}(K)=YY^*\) and \(\spec K\cap(E-d,E+d)=\varnothing\).
\end{proof}

\subsection{Equivalence of the ground state representations}

To relate the GNS representation of \(\rho\) to \(\pi_\partial\) in \eqref{eq:ends}, we first show that \(\rho\) is pure.
If a nontrivial projection \(F\) commuted with \(\pi(\A_\partial)\), then \(F\Omega\) and \((\1-F)\Omega\) would both be nonzero by cyclicity, and their normalized states would form a convex decomposition of \(\rho\) into ground states (as ground states form a face).
Since ground states are stationary under the dynamics \(\tau^\partial\) with boundary operator \(B\),
\[
 \langle F\Omega,\E^{\I tK}\pi(A)\Omega\rangle
 =\langle F\Omega,\pi(\tau_t^\partial(A))F\Omega\rangle
 =\langle F\Omega,\pi(A)\Omega\rangle,
\]
so by cyclicity both \(F\Omega\) and \((\1-F)\Omega\) lie in \(\ker K\subseteq\ran Y\) (Lemma~\ref{lem:identify}).
Writing the normalized vectors as \(Yu\) and \(Yv\), commutativity of \(F\) with \(\pi(\A_\partial)\) forces
\[
 \langle u,T(A)v\rangle=\langle Yu,\pi(A)Yv\rangle=0
 \qquad(A\in\A_\partial),
\]
contradicting \eqref{eq:limitconnect} for large \(t\).
Thus \(\pi\) is irreducible and \(\rho\) is pure.

Local determination far from the ends now identifies \(\pi\) with \(\pi_\partial\).

\begin{lemma}
\label{lem:tails}
Let \(\Gamma\in\{\Gamma_\ell,\Gamma_r,\Gamma_\ell\cup\Gamma_r\}\), with \(\Phi_0\) restricted to each half-chain in \(\Gamma\) separately, and put
\[
 U_n\coloneqq\Gamma\cap\bigl([a+n,\infty)\cup(-\infty,b-n]\bigr)\qquad(n\ge0).
\]
Fix an integer \(w\ge0\) and an arbitrary self-adjoint boundary operator \(B\in\A_{\Gamma\setminus U_w}\).
For any ground state \(\eta\) of this system and \(0\le E<\gamma\), put \(P_\eta=\1_{[0,E]}(K_\eta)\).
Then
\begin{equation}
 \|P_\eta(\pi_\eta(A)-\omega_0(A)\1)P_\eta\|
 \le C\E^{-c(n-w)}\|A\|\qquad(A\in\A_{U_n},\ n\ge w),
 \label{eq:tails}
\end{equation}
with \(C,c\) depending only on \(\Phi_0\) and \(E\).
For fixed \(\Gamma\), all pure ground state representations are unitarily equivalent, even for different boundary operators, and each has a nonzero intertwiner with the GNS representation of \(\omega_0|_{\A_\Gamma}\).
\end{lemma}

\begin{proof}
Extend the interaction by zero to \(\Z\) and tensor the GNS representation with a representation of the remaining spins carrying zero Hamiltonian.
Since the range is \(R\), every interaction term meeting \(U_{w+R}\) agrees with the bulk interaction, so \cite[Theorem~2.2, Eq.~(5)]{LocalDetermination} applies on \(U_{w+R}\) (even when it is disconnected).
For \(n>w+R\) we sum the exponential errors along the one or two tails, starting at distance \(n-w-R+1\).
This gives \eqref{eq:tails} on local observables and hence on all of \(\A_{U_n}\) by norm continuity.
Increasing \(C\) covers \(w\le n\le w+R\).

Let \(\eta_1,\eta_2\) be ground states for two possibly different boundary operators in \(\A_{\Gamma\setminus U_w}\).
By \eqref{eq:tails} at \(E=0\), each agrees with \(\omega_0\) on the tails up to an exponentially small error.
We may also take \(\eta_2=\omega_0|_{\A_\Gamma}\), in which case the second error vanishes.
In either case,
\[
 \bigl\|(\eta_1-\eta_2)|_{\A_{U_n}}\bigr\|\le 2C\E^{-c(n-w)}\qquad(n\ge w).
\]
Without a nonzero intertwiner, the two states would be at distance two on every tail.
Indeed, the commutant of \(\pi_{\eta_1}\oplus\pi_{\eta_2}\) would then be block diagonal, placing \(\1\oplus(-\1)\) in the bicommutant.
For each \(n\), \(\A_{\Gamma\setminus U_n}\) is a full matrix algebra, so the direct sum representation factors as \(\mathrm{id}\otimes\pi_n\) on \(\A_{\Gamma\setminus U_n}\otimes\A_{U_n}\), and the elements of the bicommutant commuting with \(\A_{\Gamma\setminus U_n}\) are precisely \(\1\otimes\pi_n(\A_{U_n})''\).
In particular, Kaplansky's density theorem allows us to approximate \(\1\oplus(-\1)\) strongly by contractions in \(\A_{U_n}\), whose expectations in the two cyclic vectors approach \(1\) and \(-1\), contradicting the bound above for large \(n\).
Hence a nonzero intertwiner exists.
When both states are pure, irreducibility makes it unitary up to normalization.
\end{proof}

\begin{proof}[Conclusion of the proofs of Theorems~\ref{thm:product} and~\ref{thm:boundary}]
We now transfer \eqref{eq:identify} from the GNS representation of \(\rho\) to \(\pi_\partial\) in \eqref{eq:ends}.

\emph{Ground state representations.}
By Lemma~\ref{lem:tails}, every pure ground state of the two half-chains with boundary operator \(B\) has GNS representation unitarily equivalent to that of \(\eta_\ell\otimes\eta_r\) for free ends.
Let \(U:\mathcal H_\partial\to\mathcal H\) be a unitary intertwining \(\pi_\partial\) and \(\pi\).
Both \(U^*KU\) and \(K_\partial+\pi_\partial(B)\) implement the dynamics with boundary operator \(B\).
By irreducibility of \(\pi_\partial\), their unitary groups differ only by a scalar phase at each time, so the generators differ by a scalar multiple of \(\1\).
Matching the bottoms of their spectra forces \(U^*KU=K_\partial(B)\), showing in particular that zero is an eigenvalue of \(K_\partial(B)\).
For a single half-chain, apply Lemma~\ref{lem:tails} to a pure ground state with boundary operator \(B_i\) and one with a free end.
The same reasoning shows that \(K_i+\pi_i(B_i)\) attains its spectral minimum.
Subtracting this minimum identifies \eqref{eq:Kboundary} with the canonical Hamiltonian up to unitary equivalence.

\emph{Excitation energies.}
By Lemma~\ref{lem:identify}, the spectrum of \(K_\partial(B)\) below \(E\) coincides with the eigenvalues of \(D\).
Varying \(E_+<\gamma\) and choosing \(E\in(0,E_+)\setminus\Sigma_B\) arbitrarily close to \(\gamma\) shows that \(\Sigma_B\) is precisely the spectrum of \(K_\partial(B)\) below \(\gamma\), counted with multiplicity.

Let \(N\) be the number of eigenvalues of \(K_\partial(B)\) strictly below \(E_+\).
Since these eigenvalues may approach \(E_+\) as \(B\) varies, we apply \eqref{eq:level-limit} at the larger cutoff \((E_++\gamma)/2\) and choose \(M_0\) so that for \(M\ge M_0\) the error is smaller than \((\gamma-E_+)/2\), uniformly in \(B,w_\ell,w_r\).
For \(j<N\) we have \(e_j(B)<E_+\), so the finite-chain entries stay strictly below \((E_++\gamma)/2\) and coincide with \(E_j(L,B)-E_0(L,B)\), proving the first inequality in \eqref{eq:uniformB}.
Repeating the argument at length \(L-m\) after increasing \(M_0\) by \(m\), we find \(N\le\dim\mathcal H_{\Lambda_{L-m}}<\dim\mathcal H_{\Lambda_L}\).
The second inequality in \eqref{eq:uniformB} follows from \eqref{eq:level-limit} since the limiting entry with index \(N\) is at least \(E_+\).

For separate boundary operators \(B_\ell,B_r\), \(K_\partial(B)=K_\ell(B_\ell)\otimes\1+\1\otimes K_r(B_r)\).
Tensoring with a ground vector of the opposite half shows that each \(K_i(B_i)\) has finite-dimensional spectral subspaces in \([0,E]\) for \(0\le E<\gamma\).
The pairwise sums in \eqref{eq:sums} follow from the spectral theorem.
For free ends we set \(B=0\) and \(w_\ell=w_r=0\) in \eqref{eq:uniformB} to obtain \eqref{eq:capped}.

\emph{Matrix elements at the ends.}
Fix \(E\) as in part~3 of Theorem~\ref{thm:boundary} and again use \((E_++\gamma)/2\) as the upper cutoff in Section~\ref{sec:insert}.
Its distance from \(E\) is at least \((\gamma-E_+)/2\), so \(\dist(E,\spec K_\partial(B))\ge\E^{-cM}\) implies \(2d\ge\E^{-cM}\) for all sufficiently large \(M\), uniformly in \(B,w_\ell,w_r,E\).
For each admissible pair \(w_\ell,w_r\), the composition
\[
 \ran Q(B,E)\xrightarrow{\ U\ }\ran Y
 \xrightarrow{\ Y^*\ }\mathcal D
 \xrightarrow{\ v_L\ }\ran P_L(B,E)
\]
is unitary because \(U\ran Q(B,E)=\ran\1_{[0,E]}(K)=\ran Y\) by \eqref{eq:identify}.
In these coordinates the matrices of \(K_\partial(B)\) and \(\pi_\partial(A)\) between vectors in \(\ran Q(B,E)\) are \(D\) and \(T(A)\).
The corresponding finite-chain matrices are \(D_L\) and \(T_L(A)\).
By \eqref{eq:limits}, both bounds in \eqref{eq:uniformmatrices} hold for \(v_LY^*U\), even for \(A\in\mathcal B_{\lfloor M/3\rfloor}\).

\emph{A single unitary for all end intervals.}
Because the insertion point in \(I_0\) depends on \(w_\ell,w_r\), we fix \(L,B,E\) and take \(V_L\) from the construction with the smallest widths \(b_\ell,b_r\) such that \(B\in\A_\partial(b_\ell,b_r)\).
For any other admissible pair \(w_\ell,w_r\) with \(M=L-w_\ell-w_r\), let \(\widetilde V_L\) be the corresponding unitary.
We show that the two unitaries agree up to a phase and an error of order \(\E^{-cM}\).
Let \(u,v\) be unit eigenvectors of \(\widetilde V_L V_L^*\) on \(\ran P_L(B,E)\) with eigenvalues \(z,z'\).
For \(t=\lfloor M/3\rfloor\) and \(A\in\A_\partial(b_\ell+t,b_r+t)\), both unitaries compare \(A_L\) with \(\pi_\partial(A)\) on \(\ran Q(B,E)\), and the matrix element of \(\widetilde V_L^* A_L\widetilde V_L-V_L^* A_L V_L\) between \(V_L^*u\) and \(V_L^*v\) equals \((\overline z z'-1)\langle u,A_Lv\rangle\).
Applying \eqref{eq:uniformmatrices} to both unitaries, we obtain
\[
 |z-z'|\,|\langle u,A_Lv\rangle|
 \le\|\widetilde V_L^* A_L \widetilde V_L-V_L^* A_L V_L\|
 \le C\E^{-cM}\|A\| .
\]
By \eqref{eq:finiteconnect} applied to the smallest widths, there exists a unitary \(A\) in this algebra with \(|\langle u,A_Lv\rangle|\ge1/2\) (after increasing \(M_0\)).
Fix \(z\) and vary \(z'\) to obtain \(\|\widetilde V_L-zV_L\|\le 2C\E^{-cM}\).
The phase cancels upon conjugation, so replacing \(\widetilde V_L\) by \(V_L\) changes the matrix of \(A_L\) by at most \(4C\E^{-cM}\|A\|\).
As \(L-b_\ell-b_r\ge M\), the energy estimate already holds for \(V_L\), establishing both bounds in \eqref{eq:uniformmatrices} for a single \(V_L\).
For free ends take \(b_\ell=b_r=0\) to obtain \eqref{eq:Venergy}.
For fixed \(E\notin\spec K_\partial\) the distance condition holds for all large \(M\), and increasing \(C\) covers bounded \(M\) in \eqref{eq:Vlocal}.
\end{proof}

\begin{proof}[Proof of Corollary~\ref{cor:k}]
We give the proof for free ends.
For fixed separate boundary operators \(B_\ell,B_r\), the same argument applies with the Hamiltonians in \eqref{eq:Kboundary}.
Every unit vector in \(\mathcal G_i\) defines a ground state, and conversely every pure ground state is represented by such a vector by Theorem~\ref{thm:product}(1).
Since the ground states form a weak-\(*\) compact face whose extreme points are pure, and the image of \eqref{eq:allstates} is compact, convex, and contains these extreme points, the Krein--Milman theorem shows that \eqref{eq:allstates} is onto.
Irreducibility of \(\pi_i\) makes the images of local observables on \(\Gamma_i\) strongly dense in \(\mathcal B(\mathcal H_i)\), so finite dimensionality of \(\mathcal G_i\) gives
\begin{equation}
 \{p_i\pi_i(A)p_i\,|\, A\text{ local in }\A_{\Gamma_i}\}=\mathcal B(\mathcal G_i),
 \label{eq:span}
\end{equation}
which implies injectivity.
Thus \eqref{eq:allstates} is an affine bijection and the ground state set has real affine dimension \(n_i^2-1\).

As \(K_\ell,K_r\ge0\), we have \(\ker K_\partial=\mathcal G_\ell\otimes\mathcal G_r\), and choosing \(E>0\) below all positive eigenvalues of \(K_\partial\) in Theorem~\ref{thm:product} yields \eqref{eq:k} and \eqref{eq:k-gap}.
For part~3, pass to a subsequence along which \(V_L^*\mathcal R_L V_L\) converges to a unitary \(\mathcal R\) on \(\mathcal G_\ell\otimes\mathcal G_r\).
By \eqref{eq:span} and \eqref{eq:Vlocal}, every \(x\otimes\1\) (\(x\in\mathcal B(\mathcal G_\ell)\)) is the limit of \(V_L^*A_LV_L\) for some fixed local observable \(A\) on \(\Gamma_\ell\).
Its reflection \(\mathcal R_L A_L\mathcal R_L^*\) has norm \(\|A\|\) and acts on a fixed number of sites at the right end, so by \eqref{eq:Vlocal} its matrix in the coordinates \(V_L\) approaches \(\1\otimes\mathcal B(\mathcal G_r)\).
Repeating the argument with \(\mathcal R_L^*\) yields
\begin{equation}
 \mathcal R\bigl(\mathcal B(\mathcal G_\ell)\otimes\1\bigr)\mathcal R^*
 =\1\otimes\mathcal B(\mathcal G_r),
 \label{eq:twoalgebras}
\end{equation}
and therefore \(n_\ell=n_r\).
\end{proof}

\subsection{Bulk excitations far from the boundary}
\label{sec:thresholdproof}

For translation-invariant chains, Bachmann, Dybalski, and Naaijkens \cite[Propositions~5.3 and~5.4]{BDN} established additivity of the energy--momentum spectrum and persistence of uniform finite-volume gaps in the GNS representation.
Here we use \eqref{eq:tails} to place a bulk excitation arbitrarily far from the boundary, constructing a singular Weyl sequence for \(\lambda+\nu\), and then approximate spectral subspaces of \(K_\partial(B)\) by finite-chain vectors to prove Proposition~\ref{prop:next}.

\begin{proof}[Proof of Proposition~\ref{prop:next}]
Let \(K\) be \(K_i(B_i)\) or \(K_\partial(B)\), with corresponding irreducible representation \(\pi=\pi_i\) or \(\pi=\pi_\partial\).
Fix \(\lambda\in\spec K\), \(\nu\in\spec K_{\omega_0}\setminus\{0\}\), and \(\varepsilon>0\).
Pick a unit vector for \(K_{\omega_0}\) supported in a small spectral interval around \(\nu\) disjoint from \(0\), approximate it in the graph norm by a local vector, subtract its ground state component, and normalize to obtain a local observable \(A\) with
\[
 \omega_0(A)=0,\qquad
 \omega_0(A^*A)=1,\qquad
 \|\pi_{\omega_0}(\delta_\Z(A)-\nu A)\Omega_{\omega_0}\|<\varepsilon .
\]
Choose also a unit vector \(\xi\in\operatorname{dom}K\) with \(\|(K-\lambda)\xi\|<\varepsilon/\|A\|\).

Let \(A_n\) be translates of \(A\) by multiples of \(m\) moving out along one half-chain.
For any local \(A'\) translated in the same way, every weak limit point of \(\pi(A'_n)\) commutes with the local algebra and is therefore scalar by irreducibility.
To identify the scalar, we take expectations in the ground vector for free ends.
By \eqref{eq:tails} these expectations converge to \(\omega_0(A')\), so \(\pi(A'_n)\to\omega_0(A')\1\) weakly.
In particular, \(\pi(A_n)\xi\to0\) weakly while \(\|\pi(A_n)\xi\|\to1\).
For large \(n\), finite range gives
\[
 (K-\lambda-\nu)\pi(A_n)\xi
 =\pi(A_n)(K-\lambda)\xi
   +\pi\bigl((\delta_\Z(A)-\nu A)_n\bigr)\xi ,
\]
first on the local core and then on \(\operatorname{dom}K\) by closure.
The first term has norm at most \(\varepsilon\), while applying the weak convergence above to \((\delta_\Z(A)-\nu A)^*(\delta_\Z(A)-\nu A)\) yields
\[
 \lim_{n\to\infty}\|\pi\bigl((\delta_\Z(A)-\nu A)_n\bigr)\xi\|^2
 =\|\pi_{\omega_0}(\delta_\Z(A)-\nu A)\Omega_{\omega_0}\|^2<\varepsilon^2 .
\]
Fixing a countable dense sequence of test vectors and taking \(\varepsilon=1/p\), we choose translates so far from the boundary that \(u_p=\pi(A_n)\xi/\|\pi(A_n)\xi\|\) satisfies \(\|(K-\lambda-\nu)u_p\|\le3/p\) and has inner product of modulus at most \(1/p\) with the first \(p\) test vectors.
Then \((u_p)\) is a singular Weyl sequence for \(\lambda+\nu\), so \(\lambda+\nu\in\spec_{\mathrm{ess}} K\).
Setting \(\lambda=0,\nu=\gamma\) gives \(\gamma\in\spec_{\mathrm{ess}} K\).
Since Theorem~\ref{thm:boundary}(1) excludes essential spectrum below \(\gamma\), we have \(\min\spec_{\mathrm{ess}} K=\gamma\).

For part~2, let \(U\) be the unitary from the proof of Theorem~\ref{thm:boundary} taking \(K_\partial(B)\) to the GNS Hamiltonian \(K=UK_\partial(B)U^*\) of the state \(\rho\) in Section~\ref{sec:limiting-subspace}, and recall the vectors \(\psi_L=v_Le\) from \eqref{eq:limiting-state}.
Write \(I=(t-r,t+r)\) with \(r>0\) and choose finitely many orthonormal vectors in \(\ran\1_I(K)\).
On their span we have \(\|(K-t)x\|<r\|x\|\) for \(x\ne0\), and by compactness of the unit sphere this strict inequality persists after approximating each vector sufficiently closely in the graph norm by a local vector \(\pi(A_p)\Omega\).
Replacing \(\pi(A_p)\Omega\) by \((A_p)_L\psi_L\), \eqref{eq:limiting-state} gives convergence of the Gram matrices:
\[
 \langle(A_p)_L\psi_L,(A_q)_L\psi_L\rangle
 \longrightarrow\rho(A_p^*A_q)=\langle\pi(A_p)\Omega,\pi(A_q)\Omega\rangle,
\]
and likewise after applying \(G_L(B)-t\) and \(K-t\), since
\[
 (G_L(B)-t)(A_p)_L\psi_L
 =(\delta_\partial(A_p)-tA_p)_L\psi_L+(A_p)_L G_L(B)\psi_L,
 \qquad \|G_L(B)\psi_L\|\longrightarrow0 .
\]
For large \(L\), the vectors \((A_p)_L\psi_L\) are therefore linearly independent and satisfy \(\|(G_L(B)-t)x\|<r\|x\|\) on their span for \(x\ne0\).
On \((\ran\1_I(G_L(B)))^\perp\) we have the opposite inequality \(\|(G_L(B)-t)x\|\ge r\|x\|\).
Thus \(\1_I(G_L(B))\) is injective on the span, proving \eqref{eq:rank-lower}.

Because \(\gamma\in\spec_{\mathrm{ess}} K_\partial(B)\), every open interval around \(\gamma\) has infinite-dimensional spectral subspace for \(K_\partial(B)\), so \eqref{eq:rank-lower} implies \(\limsup_{L\to\infty}(E_j(L,B)-E_0(L,B))\le\gamma\) for each fixed \(j\).
Suppose \(K_\partial(B)\) has \(N<\infty\) eigenvalues below \(\gamma\).
Choose \(E_+\) strictly between the largest of them and \(\gamma\).
For each fixed \(j\ge N\), the second inequality in \eqref{eq:uniformB} gives \(\liminf_{L\to\infty}(E_j(L,B)-E_0(L,B))\ge E_+\).
Letting \(E_+\nearrow\gamma\) proves \(E_j(L,B)-E_0(L,B)\to\gamma\).

Finally, for free ends, zero is isolated in \(\spec K_i\) by Theorem~\ref{thm:boundary} and \(\gamma\in\spec_{\mathrm{ess}} K_i\) by part~1, so \(0<\Delta_i\le\gamma\).
The first positive energy of \(K_\partial\) is \(\min\{\Delta_\ell,\Delta_r\}\), so \eqref{eq:next} follows from \eqref{eq:capped} if this minimum lies below \(\gamma\) and from part~2 if it equals \(\gamma\).
\end{proof}

\section{The edge spins of the Heisenberg antiferromagnet}
\label{sec:spin}

We now specialize to the open Heisenberg antiferromagnet \eqref{eq:Heisenberg} with spin-\(S\) operators on \(\C^{2S+1}\) at each site (\(S\in\{1,2,\ldots\}\)), assuming the bulk hypotheses of Section~\ref{sec:setup} (proved for \(S=1\) by Tasaki \cite[Theorem~2.1 and Eq.~(2.12)]{Tasaki}).
Because the period is \(m=1\), even and odd chain lengths yield the same half-chains \(\Gamma_\ell=[1,\infty)\) and \(\Gamma_r=(-\infty,0]\).
We choose pure ground states related by reflection and write \(\Delta=\Delta_\ell=\Delta_r\) for the common half-chain gap of Proposition~\ref{prop:next}.
By reflection and \eqref{eq:k}, \(k_0=(\dim\mathcal G_\ell)^2\), and our goal is to show that \(\mathcal G_\ell\) carries a single spin \(S/2\).

For \(j\ge1\), let \(\mathbf X_{i,j}\) be the triple of matrices on \(\mathcal G_i\) representing the spin at the \(j\)th site from end \(i\):
\[
 \mathbf X_{\ell,j}=p_\ell\pi_\ell(\mathbf S_j)p_\ell,\qquad
 \mathbf X_{r,j}=p_r\pi_r(\mathbf S_{1-j})p_r.
\]
On \(\mathcal G_\ell\otimes\mathcal G_r\), operators on either factor are extended by the identity on the other.

\begin{theorem}[One spin \(S/2\) at each end]
\label{thm:S}
Assume that the spin-\(S\) Heisenberg antiferromagnet with \(S\in\{1,2,\ldots\}\) satisfies the bulk hypotheses of Section~\ref{sec:setup}.
\begin{enumerate}
 \item \textup{\textbf{Half-chains.}}
 On each ground space \(\mathcal G_i\), the series \(\mathbf J_i=\sum_{j\ge1}\mathbf X_{i,j}\) converges in norm, and its components generate an irreducible spin-\(S/2\) representation of \(\SU(2)\) implementing physical spin rotations on the matrices \(p_i\pi_i(A)p_i\).
 Moreover, there exist real coefficients \(c_j\), identical at both ends, such that
 \begin{equation}
  \mathbf X_{i,j}=c_j\mathbf J_i,\qquad
  |c_j|\le C\E^{-cj},\qquad \sum_{j\ge1}c_j=1 .
  \label{eq:profile}
 \end{equation}
 \item \textup{\textbf{Finite chains.}}
 We have \(k_0=(S+1)^2\).
 Fix \(0<E<\Delta\).
 For all sufficiently large \(L\), \(\ran P_L(E)\) has dimension \((S+1)^2\), and the unitary \(V_L:\mathcal G_\ell\otimes\mathcal G_r\to\ran P_L(E)\) of Theorem~\ref{thm:product}(3) can be chosen so that
 \begin{equation}
  V_L^*\mathbf S_{\tot} V_L=\mathbf J_\ell+\mathbf J_r,\qquad
  \mathbf S_{\tot}=\sum_{j=1}^L\mathbf S_j .
  \label{eq:total}
 \end{equation}
 Thus \(\ran P_L(E)\) decomposes into precisely one multiplet of each total spin \(0,1,\ldots,S\).
 For even \(L\) their energies increase strictly with the spin, while for odd \(L\) the ground multiplet has spin \(S\).
\end{enumerate}
\end{theorem}

We use the Marshall sign rule to show that each end carries a single spin multiplet.
A transverse correlation between the ends of odd chains then determines its spin.

\subsection{The two angular momenta}
\label{sec:angular}

Since the bulk interaction is rotation invariant and \(\omega_0\) is unique, \(\omega_0(S_j^a)=0\) for \(a=x,y,z\).
Applying \eqref{eq:tails} with \(E=w=0\) and \(n=j-1\) therefore gives
\begin{equation}
 \|X_{i,j}^a\|\le C\E^{-cj},
 \label{eq:Xdecay}
\end{equation}
so the series defining \(J_i^a\) converges in norm.

Fix \(0<E<\Delta\) (so \(Q(E)=p_\ell\otimes p_r\)), put \(P=P_L(E)\), and let \(V_L:\mathcal G_\ell\otimes\mathcal G_r\to\ran P\) be as in Theorem~\ref{thm:product}.
For \(j\le L/2\), applying \eqref{eq:Vlocal} with \(w_\ell=j\) and \(w_r=0\) (so that \(M=L-j\ge L/2\)) yields \(V_L^*S_j^aV_L=X_{\ell,j}^a+O(\E^{-cL})\), while \(\|X_{r,L+1-j}^a\|\le C\E^{-cL}\) by \eqref{eq:Xdecay}.
Interchanging the two ends for \(j>L/2\) combines both halves into
\begin{equation}
 V_L^*S_j^aV_L=X_{\ell,j}^a+X_{r,L+1-j}^a+O(\E^{-cL})\qquad(1\le j\le L).
 \label{eq:site}
\end{equation}
Let \(I_{\ell,w}=[1,w]\) and \(I_{r,w}=[L+1-w,L]\).
Summing \eqref{eq:site} over \(I_{i,w}\) and bounding the tails by \eqref{eq:Xdecay}, we obtain
\begin{equation}
 \Big\|V_L^*\Bigl(\sum_{j\in I_{i,w}}S_j^a\Bigr)V_L-J_i^a\Big\|
 \le C\E^{-cw}\qquad (1\le w\le L/2),
 \label{eq:blockspin}
\end{equation}
while summing \eqref{eq:site} over all sites (and absorbing the factor \(L\) into the decay rate) gives
\begin{equation}
 \|V_L^*S_{\tot}^a V_L-(J_\ell^a+J_r^a)\|\le C\E^{-cL}.
 \label{eq:totalapprox}
\end{equation}

To show that \(\mathbf J_i\) generates the physical spin rotations on \(\mathcal G_i\), take \(A\in\A_X\) for a finite \(X\subset\Gamma_i\).
Because \(S_{\tot}^a\) commutes with \(P\),
\[
 V_L^*[S_{\tot}^a,A_L]V_L=[V_L^*S_{\tot}^a V_L,V_L^*A_LV_L],
\]
where only sites in the support of \(A_L\) contribute on the left.
In the limit \(L\to\infty\), equations~\eqref{eq:Vlocal} and~\eqref{eq:totalapprox} give
\begin{subequations}
\begin{equation}
 [J_i^a,p_i\pi_i(A)p_i]
 =p_i\pi_i\Bigl(\sum_{j\in X}[S_j^a,A]\Bigr)p_i .
 \label{eq:infrot}
\end{equation}
Evaluating \eqref{eq:infrot} on individual spin components and summing over \(\Gamma_i\) gives \([J_i^a,J_i^b]=\I\sum_c\varepsilon_{abc}J_i^c\), so \(\mathbf J_\ell\) and \(\mathbf J_r\) generate commuting representations of \(\SU(2)\).
Iterating \eqref{eq:infrot} on \(\A_X\) and exponentiating gives
\begin{equation}
 \E^{-\I tJ_i^a}p_i\pi_i(A)p_i\E^{\I tJ_i^a}
 =p_i\pi_i\Bigl(\E^{-\I t\sum_{j\in X}S_j^a}A\,\E^{\I t\sum_{j\in X}S_j^a}\Bigr)p_i .
 \label{eq:endrotation}
\end{equation}
\end{subequations}
Since a \(2\pi\) rotation fixes every local observable, \(\E^{-2\pi\I J_i^z}\) commutes with all of \(\mathcal B(\mathcal G_i)\) by \eqref{eq:span} and is therefore scalar, equal to \((-1)^{2s}\) on every spin-\(s\) multiplet in \(\mathcal G_i\).

We now upgrade \eqref{eq:totalapprox} to the exact identity \eqref{eq:total} by modifying \(V_L\) by \(O(\E^{-cL})\).
Let \(\mathcal U_L(g)\) denote the physical rotation and \(W(g)\) the rotation generated by \(\mathbf J_\ell+\mathbf J_r\) for \(g\in\SU(2)\).
Exponentiating \eqref{eq:totalapprox} for rotations through angles at most \(2\pi\) about any axis implies \(\|\mathcal U_L(g)V_L-V_LW(g)\|\le C\E^{-cL}\) uniformly in \(g\).
Averaging with respect to normalized Haar measure on \(\SU(2)\),
\[
 V_L^{\mathrm{av}}=\int_{\SU(2)}\mathcal U_L(g)V_LW(g)^*\,\dd g,
\]
produces an exact intertwiner \(\mathcal U_L(g)V_L^{\mathrm{av}}=V_L^{\mathrm{av}}W(g)\) satisfying \(\|V_L^{\mathrm{av}}-V_L\|\le C\E^{-cL}\).
The operator \((V_L^{\mathrm{av}})^*V_L^{\mathrm{av}}\) commutes with \(W(g)\) and equals \(\1+O(\E^{-cL})\).
For large \(L\) the polar part \(V_L^{\mathrm{av}}\bigl((V_L^{\mathrm{av}})^*V_L^{\mathrm{av}}\bigr)^{-1/2}\) is therefore a unitary onto \(\ran P\) that intertwines rotations exactly and differs from \(V_L\) by \(O(\E^{-cL})\).
We replace \(V_L\) by this unitary, which preserves \eqref{eq:Venergy}--\eqref{eq:Vlocal} since \(\|G_LP\|\le E\).
Differentiating \(\mathcal U_L(g)V_L=V_LW(g)\) at the identity proves \eqref{eq:total}.

\subsection{Why each pair of magnetizations occurs only once}
\label{sec:weights}

Since \(\E^{-2\pi\I J_i^z}\) is scalar on \(\mathcal G_i\), the spins at end \(i\) are either all integers or all half-odd-integers.
Any two multiplets would share a magnetization (\(0\) or \(\tfrac12\), respectively).
Tensoring the two corresponding vectors with a fixed magnetization eigenvector at the opposite end would give a joint eigenspace of \(J_\ell^z,J_r^z\) of dimension at least two.
To prove irreducibility at each end, it suffices to show that every joint eigenspace is one dimensional.

We work in the Marshall basis \cite{Marshall}, obtained from the \(S^z\) product basis by multiplying \(|m_j\rangle\) at every even site \(j\) by \((-1)^{S-m_j}\).
Each nearest-neighbor spin exchange changes the magnetization of exactly one even site by one unit.
The Marshall transformation thus reverses the sign of every off-diagonal entry of \(G_L\).
These entries are now nonpositive, so \(\E^{-tG_L}\) has nonnegative entries for \(t\ge0\).
We write \(\ge_{\ent}\) for entrywise comparison in this basis.

For the application in Section~\ref{sec:fields}, we include transverse boundary fields \(-h(S_1^x+S_L^x)\) with \(h\ge0\).
On chains of odd length both endpoints are odd sites, so these fields also have nonpositive off-diagonal entries.
The Marshall signs on any fixed number of sites at either end are then independent of \(L\).
The following lemma will be used both with \(O=\1\) to exclude repeated joint eigenvalues of \(J_\ell^z,J_r^z\) (Lemma~\ref{lem:weights}) and with site-spin observables to show that no coefficient \(c_j\) vanishes (Corollary~\ref{cor:profile}).

\begin{lemma}
\label{lem:transition}
Fix an integer \(w\ge1\) and \(h\ge0\), and let \(L\to\infty\) along any sequence of odd lengths \(L>2w\).
Consider \(H_L-h(S_1^x+S_L^x)\) and let \(G\) be this Hamiltonian minus its ground energy.
Put \(X=I_{\ell,w}\cup I_{r,w}\) and let \(H_X\) consist of all terms supported in \(X\), including the fields if \(h>0\).
Call two configurations of \(X\) connected if one can pass from one to the other by a (possibly empty) sequence of nonzero off-diagonal entries of \(H_X\).

Suppose \(u_L,v_L\) are unit vectors with nonnegative entries in the Marshall basis satisfying
\[
 \langle u_L,G u_L\rangle+\langle v_L,G v_L\rangle\longrightarrow0 ,
\]
and let \(A,O\) be entrywise nonnegative matrices on \(X\), fixed as \(L\) varies by counting sites from the two ends.
Assume that for every \(A_{ab}>0\) there exists \(O_{a'b'}>0\) with \(a\) connected to \(a'\) and \(b\) connected to \(b'\).
Then
\begin{equation}
 \liminf_{L\to\infty}\langle u_L,A v_L\rangle>0
 \quad\Longrightarrow\quad
 \liminf_{L\to\infty}\langle u_L,O v_L\rangle>0 .
 \label{eq:transfer}
\end{equation}
In particular, if \(u_L\perp v_L\), then
\begin{equation}
 \langle u_L,A' v_L\rangle\longrightarrow0
 \label{eq:vanishing}
\end{equation}
for every fixed linear combination \(A'\) of matrix units \(|a\rangle\langle b|_X\) between connected configurations.
\end{lemma}

\begin{proof}
Let \(H_Y\) be the Hamiltonian of the middle interval \(Y=[w+1,L-w]\) and set \(K=H_Y-\min\spec(H_Y)\1\ge0\).
For fixed \(w\) and \(h\), dropping \(H_X\) and the two bonds joining \(X\) to \(Y\) perturbs the Hamiltonian by a uniformly bounded operator, so \(\|G-K\|+\|H_X\|\le C_w\) independently of \(L\).
The only off-diagonal entries of \(G-H_X-K\) come from those two bonds and are nonpositive.
Its diagonal entries are bounded above by \(C_w\), so \(-G\ge_{\ent}-H_X-K-C_w\1\).
Adding a common scalar makes both sides entrywise nonnegative, so the exponential series yields
\[
 \E^{-tG}\ \ge_{\ent}\ \E^{-C_wt}\E^{-tH_X}\otimes\E^{-tK}
 \qquad(t>0).
\]
Likewise, \(\E^{-tH_X}\) has strictly positive entries between all connected configurations, so \(\E^{-tH_X}O\E^{-tH_X}\) is strictly positive wherever \(A\) is.
Comparing these finitely many entries and using \(O\ge_{\ent}0\) gives
\begin{equation}
 \E^{-tG}O\E^{-tG}\ \ge_{\ent}\ b(t)\, A\otimes\E^{-2tK},
 \qquad b(t)>0\quad\text{independent of }L .
 \label{eq:positive}
\end{equation}

Since \((1-\E^{-x})^2\le x\) for \(x\ge0\), we have \(\|(\E^{-tG}-\1)v_L\|^2\le t\langle v_L,Gv_L\rangle\to0\) at fixed \(t>0\) (and similarly for \(u_L\)), while for \(K\ge0\),
\[
 \|(\E^{-2tK}-\1)v_L\|^2
 \le 2t\langle v_L,Kv_L\rangle
 \le 2t\bigl(C_w+\langle v_L,Gv_L\rangle\bigr).
\]
Taking the matrix element of \eqref{eq:positive} between the nonnegative vectors \(u_L\) and \(v_L\) and passing to the limit inferior therefore yields
\[
 \liminf_{L\to\infty}\langle u_L,O v_L\rangle
 \ge b(t)\Bigl(\liminf_{L\to\infty}\langle u_L,A v_L\rangle
                 -\sqrt{2tC_w}\,\|A\|\Bigr).
\]
If \(\liminf_{L\to\infty}\langle u_L,A v_L\rangle>0\), choosing \(t>0\) small enough makes the right-hand side strictly positive, proving \eqref{eq:transfer}.

Finally, let \(u_L\perp v_L\) and take \(A=|a\rangle\langle b|_X\) with \(a,b\) connected.
If the nonnegative numbers \(\langle u_L,Av_L\rangle\) did not tend to zero, \eqref{eq:transfer} along a subsequence with \(O=\1\) and \(a'=b'=a\) would contradict orthogonality.
Linearity gives \eqref{eq:vanishing}.
\end{proof}

For \(h=0\), two configurations of \(X\) are connected precisely when they have the same magnetization on each end interval.
Indeed, each nearest-neighbor exchange moves one unit of magnetization between adjacent sites.
Viewing \(m_j+S\in\{0,\ldots,2S\}\) as an occupation number, we can move all units as far to the left as possible in each interval.
The resulting configuration depends only on the two magnetizations.
Hence \eqref{eq:vanishing} applies to every fixed observable on \(X\) commuting with the magnetization of each end interval.

\begin{lemma}
\label{lem:weights}
Every joint eigenspace of \(J_\ell^z,J_r^z\) is one dimensional.
\end{lemma}

\begin{proof}
Suppose toward a contradiction that the joint eigenspace of \(J_\ell^z,J_r^z\) for an eigenvalue pair \((m_\ell,m_r)\) has dimension at least two.
We work along odd lengths \(L\) with \(P=P_L(E)\) for the fixed \(0<E<\Delta\) of Section~\ref{sec:angular}.

To apply \eqref{eq:vanishing}, we need two orthogonal unit vectors with nonnegative entries in the Marshall basis and mean excitation energies tending to zero.
Since \(V_L\) need not be real in this basis, we first construct a two-dimensional real subspace of \(\ran P\).
Set \(M_{i,L}=\sum_{j\in I_{i,\lfloor L/2\rfloor}}S_j^z\) for \(i=\ell,r\), and consider on \(\ran P\) the positive operator
\[
 (PM_{\ell,L}P-m_\ell P)^2+(PM_{r,L}P-m_rP)^2 .
\]
In the coordinates \(V_L\), this converges by \eqref{eq:blockspin} to \((J_\ell^z-m_\ell\1)^2+(J_r^z-m_r\1)^2\), whose kernel has dimension at least two.
The two lowest eigenvalues of the finite-chain operator therefore tend to zero.
Since \(P\), \(M_{\ell,L}\), and \(M_{r,L}\) are real symmetric in the Marshall basis, we may pick real orthonormal eigenvectors for these two eigenvalues.
Every sequence of unit vectors \(\varphi_L\) in their real span has limit points of \(V_L^*\varphi_L\) lying entirely in the \((m_\ell,m_r)\) joint eigenspace.

Decompose \(\varphi_L=\varphi_L^+-\varphi_L^-\) into positive and negative parts in the Marshall basis.
As \(\varphi_L\) traverses the unit circle in this real plane, the continuous function \(\|\varphi_L^+\|-\|\varphi_L^-\|\) reverses sign under \(\varphi_L\mapsto-\varphi_L\), so we can choose \(\varphi_L\) with \(\|\varphi_L^+\|=\|\varphi_L^-\|=1/\sqrt2\).
Set \(u_L=\sqrt2\,\varphi_L^+\) and \(v_L=\sqrt2\,\varphi_L^-\).
Since \(u_L\) and \(v_L\) have disjoint supports in the Marshall basis, \(\langle u_L,G_L v_L\rangle\le0\).
Together with \(G_L\ge0\), \(\varphi_L\in\ran P\), and \eqref{eq:k-gap}, this implies
\begin{equation}
 0\le\langle u_L,G_Lu_L\rangle+\langle v_L,G_Lv_L\rangle
   \le 2\langle \varphi_L,G_L\varphi_L\rangle\le C\E^{-cL},
 \label{eq:disjoint}
\end{equation}
and the uniform gap above \(\ran P\) in \eqref{eq:k-gap} implies \(\|(\1-P)u_L\|+\|(\1-P)v_L\|\to0\).

We now construct an observable preserving both end magnetizations whose matrix element between \(u_L\) and \(v_L\) contradicts \eqref{eq:vanishing}.
Pass to a subsequence along which \(V_L^*\varphi_L\to\zeta\), a unit vector with \(J_\ell^z\zeta=m_\ell\zeta\) and \(J_r^z\zeta=m_r\zeta\).
By \eqref{eq:span}, tensor products of local end observables span \(\mathcal B(\mathcal G_\ell\otimes\mathcal G_r)\), so for some fixed \(w\) there is a self-adjoint \(A\in\A_\partial(w,w)\) satisfying
\[
 (p_\ell\otimes p_r)\pi_\partial(A)(p_\ell\otimes p_r)=|\zeta\rangle\langle\zeta| .
\]
Averaging \(A\) over independent \(z\)-rotations on the two end intervals preserves this equality by \eqref{eq:endrotation} (since \(\zeta\) is a joint eigenvector), so we may take \(A\) to commute with the magnetization of each end interval.
By \eqref{eq:Vlocal} and \(V_L^*\varphi_L\to\zeta\), we have \(\|P A_L P-|\varphi_L\rangle\langle \varphi_L|\|\to0\) along the subsequence.
Since \(u_L,v_L\) approach \(\ran P\) and \(\|A_L\|\) is bounded,
\begin{equation}
 \langle u_L,A_Lv_L\rangle
 =\langle u_L,\varphi_L\rangle\langle \varphi_L,v_L\rangle+o(1)
 =-\tfrac12+o(1),
 \label{eq:rankone}
\end{equation}
contradicting \eqref{eq:vanishing}.
\end{proof}

\subsection{The size of the edge spin}

\begin{proof}[Proof of Theorem~\ref{thm:S}]
By Lemma~\ref{lem:weights} and the remark opening Section~\ref{sec:weights}, each \(\mathcal G_i\) is irreducible, and by reflection both ends carry the same spin \(s\), so \(n_\ell=n_r=2s+1\).
Write \(\mathcal H^{(s)}\) for the spin-\(s\) space.

For odd \(L\), the ground multiplet has total spin \(S\) by the Marshall--Lieb--Mattis theorem \cite{Marshall,LiebMattis62}.
Let \(\xi_L\) be its normalized highest weight vector, which is nonnegative in the Marshall basis by Perron--Frobenius.
By \eqref{eq:total}, \(V_L^*\xi_L\) is a highest weight vector of spin \(S\) in \(\mathcal H^{(s)}\otimes\mathcal H^{(s)}\), and because each spin appears at most once in the Clebsch--Gordan decomposition, \(V_L^*\xi_L\) equals a fixed unit vector \(\xi\) up to phase.
Setting \(J_i^\pm=J_i^x\pm\I J_i^y\), we have
\begin{equation}
 (J_\ell^z+J_r^z)\xi=S\xi,\qquad
 (J_\ell^++J_r^+)\xi=0,
 \label{eq:highest}
\end{equation}
and in particular \(2s\ge S\).

To prove the reverse inequality, we express a transverse correlation between physical spins at opposite ends in terms of the two edge spins.
By \eqref{eq:infrot}, the triple \(\mathbf X_{i,j}\) transforms as a vector under \(\mathbf J_i\).
Since spin one appears once in \(\End(\mathcal H^{(s)})\simeq\bigoplus_{u=0}^{2s}\mathcal H^{(u)}\), we have \(\mathbf X_{i,j}=c_j\mathbf J_i\).
Self-adjointness makes \(c_j\) real and reflection symmetry makes it independent of \(i\).
The decay and normalization in \eqref{eq:profile} follow from \eqref{eq:Xdecay} and \(\mathbf J_i=\sum_j\mathbf X_{i,j}\).

Pick \(j\) with \(c_j\ne0\).
For odd \(L\), sites \(j\) and \(L+1-j\) belong to the same sublattice, so \(S_j^-S_{L+1-j}^+\) (with \(S_j^\pm=S_j^x\pm\I S_j^y\)) has nonnegative entries in the Marshall basis.
Applying \eqref{eq:endproduct} to \(S_j^-\) and \(S_{L+1-j}^+\) and invoking \eqref{eq:profile} and \eqref{eq:highest} gives
\begin{equation}
 0\le\lim_{\substack{L\to\infty\\L\ \mathrm{odd}}}\langle\xi_L,S_j^- S_{L+1-j}^+\xi_L\rangle
   =c_j^2\langle J_\ell^+\xi,J_r^+\xi\rangle
   =-c_j^2\|J_\ell^+\xi\|^2 .
 \label{eq:sign}
\end{equation}
Hence \(J_\ell^+\xi=0\), and \eqref{eq:highest} forces \(J_r^+\xi=0\) as well.
Their joint kernel is the line of tensor-product highest weight vectors, so \(2s=S\).

It follows from \eqref{eq:k} that \(k_0=(2s+1)^2=(S+1)^2\), and \eqref{eq:total} together with the Clebsch--Gordan decomposition yields one multiplet of each spin \(0,\ldots,S\) for both parities.
Because each is the lowest multiplet of its total spin, strict ordering for even \(L\) follows from the Lieb--Mattis theorem \cite{LiebMattis62}.
\end{proof}

\begin{proof}[Proof of Theorem~\ref{thm:four}]
For \(S=1\), Theorem~\ref{thm:S} establishes \(k_0=4\) and the ordering of the singlet and triplet, while \eqref{eq:k-gap} gives \eqref{eq:four}.
Since each \(\mathcal G_i\) carries a single spin \(\tfrac12\), \eqref{eq:allstates} identifies its density matrices with all ground states on \(\Gamma_i\), and \eqref{eq:endrotation} shows that this bijection intertwines rotations.
\end{proof}

\subsection{Magnetization and correlations between the ends}

The coefficients \(c_j\) in \eqref{eq:profile} govern the spatial profile of each edge spin, since \eqref{eq:site} reads
\[
 V_L^*\mathbf S_j V_L=c_j\mathbf J_\ell+c_{L+1-j}\mathbf J_r+O(\E^{-cL})\qquad (1\le j\le L).
\]

\begin{samepage}
\begin{corollary}
\label{cor:profile}
Under the assumptions of Theorem~\ref{thm:S}, put \(s=S/2\) and let \(c_j\) be as in \eqref{eq:profile}.
For all sufficiently large \(L\) and any state \(\rho\) supported on the spin-\(u\) multiplet among the lowest \((S+1)^2\) states (\(0\le u\le S\)), we have uniformly in \(\rho\), \(u\), and the sites:
\begin{align}
 \rho(\mathbf S_j)&=\tfrac12(c_j+c_{L+1-j})\,\rho(\mathbf S_{\tot})+O(\E^{-cL})
 \qquad (1\le j\le L),
 \label{eq:mag}\\
 \rho(\mathbf S_i\cdot\mathbf S_j)
    &=\tfrac12 c_i c_{L+1-j}\bigl(u(u+1)-2s(s+1)\bigr)+O(\E^{-c(j-i)})
 \qquad (1\le i<j\le L).
 \label{eq:corr}
\end{align}
Moreover, \((-1)^{j-1}c_j>0\) for every \(j\ge1\).
\end{corollary}
\end{samepage}

\begin{proof}
In the coordinates \(V_L\), swapping the two spin-\(s\) factors commutes with \(\mathbf J_\ell+\mathbf J_r\) and therefore acts by a scalar on each multiplet, as each total spin appears once.
The two edge spins have equal expectations in the state corresponding to \(\rho\) under \(V_L\).
By \eqref{eq:total} each expectation equals \(\tfrac12\rho(\mathbf S_{\tot})\).
Substituting these expectations into \eqref{eq:site} and using \eqref{eq:profile} proves \eqref{eq:mag}.
For \eqref{eq:corr}, apply \eqref{eq:endproduct} to \(S_i^a S_j^a\) with \(w_\ell=i\) and \(w_r=L+1-j\) (leaving \(j-i-1\) intervening sites) and sum over \(a=x,y,z\), using \eqref{eq:profile} and \(2\mathbf J_\ell\cdot\mathbf J_r=(\mathbf J_\ell+\mathbf J_r)^2-2s(s+1)\1\).

To determine the signs of the \(c_j\), let \(\zeta_L\) be the product vector satisfying
\begin{equation}
 S_j^x\zeta_L=(-1)^{j-1}S\zeta_L\qquad (1\le j\le L).
 \label{eq:staggered}
\end{equation}
Because the Marshall transformation reverses \(S_j^x\) at even sites and the usual matrix \(S^x\) has a strictly positive eigenvector for eigenvalue \(S\), we may choose \(\zeta_L\) with strictly positive entries in the Marshall basis.
For odd \(L\), we have \(S_{\tot}^x\zeta_L=S\zeta_L\).
The ground projection \(\lim_{t\to\infty}\E^{-tG_L}\) has nonnegative entries and commutes with \(S_{\tot}^x\), so it maps \(\zeta_L\) to a nonzero ground vector of the same magnetization.
Denote its normalization by \(\xi_L^x\).
For each fixed \(j\), \(M_j=(-1)^{j-1}S_j^x\) is entrywise nonnegative, so \eqref{eq:mag} gives
\begin{equation}
 0\le \langle\xi_L^x,M_j\xi_L^x\rangle
   \longrightarrow (-1)^{j-1}s\,c_j .
 \label{eq:alternating}
\end{equation}
Pick a site \(i\) with \(c_i\ne0\) (possible since \(\sum_i c_i=1\)), so the limit in \eqref{eq:alternating} is strictly positive at \(i\).
For any \(j\), apply Lemma~\ref{lem:transition} with \(h=0\), \(u_L=v_L=\xi_L^x\), \(w=\max\{i,j\}\), \(A=M_i\), and \(O=M_j\).
Swapping sites \(i\) and \(j\) in both configurations maps every positive entry of \(M_i\) to a positive entry of \(M_j\) and preserves the magnetization of each end interval.
Each configuration is connected to its image, so \eqref{eq:transfer} forces \((-1)^{j-1}s\,c_j>0\).
\end{proof}

\begin{figure}[!htbp]
\centering
\begin{tikzpicture}[lattice diagram,x=.19cm,y=1cm]
 \node at (15.5,3.98) {\(\langle S_j^z\rangle\)};
 \node at (55.5,3.98) {\(\displaystyle\sum_{j=1}^w\langle S_j^z\rangle\)};
 \foreach \a in {0,40}{
  \draw[black!65] (\a,3.52)--(\a,0)--(\a+31,0);
  \foreach \j in {1,5,10,15,20,25,30}{
   \draw[black!65] (\a+\j,0)--(\a+\j,-.07) node[below=1.5pt,black]{\(\j\)};}}
 \node[below] at (15.5,-.51) {site \(j\)};
 \node[below] at (55.5,-.51) {number of sites \(w\)};
 \foreach \t in {-.4,-.2,0,.2,.4,.6}{
  \draw[black!20] (0,{1.38+3.45*\t})--(31,{1.38+3.45*\t});
  \draw[black!65] (0,{1.38+3.45*\t})--(-.35,{1.38+3.45*\t})
       node[left=1pt,black]{\(\pgfmathprintnumber{\t}\)};}
 \draw[black!60] (0,1.38)--(31,1.38);
 \foreach \t in {.2,.3,.4,.5,.6}{
  \draw[black!20] (40,{7.2*(\t-.15)})--(71,{7.2*(\t-.15)});
  \draw[black!65] (40,{7.2*(\t-.15)})--(39.65,{7.2*(\t-.15)})
       node[left=1pt,black]{\(\pgfmathprintnumber{\t}\)};}
 \draw[black!70,dashed] (40,2.52)--(71,2.52);
 \foreach \j/\val/\acc [remember=\acc as \prev (initially 0)] in {
   1/0.532038/0.532038, 2/-0.320905/0.211133, 3/0.373251/0.584384,
   4/-0.265161/0.319223, 5/0.262433/0.581656, 6/-0.199942/0.381714,
   7/0.185465/0.567179, 8/-0.146906/0.420273, 9/0.131691/0.551965,
   10/-0.106796/0.445169, 11/0.093834/0.539003, 12/-0.077232/0.461771,
   13/0.067019/0.528790, 14/-0.055692/0.473097, 15/0.047944/0.521041,
   16/-0.040092/0.480949, 17/0.034335/0.515283, 18/-0.028832/0.486451,
   19/0.024606/0.511057, 20/-0.020721/0.490336, 21/0.017642/0.507979,
   22/-0.014885/0.493094, 23/0.012653/0.505747, 24/-0.010689/0.495058,
   25/0.009077/0.504135, 26/-0.007674/0.496461, 27/0.006511/0.502972,
   28/-0.005508/0.497464, 29/0.004671/0.502135, 30/-0.003952/0.498183}{
   \draw[latticegreen,line width=.85pt] (\j,1.38)--(\j,{1.38+3.45*\val});
   \fill[latticegreen] (\j,{1.38+3.45*\val}) circle[radius=1.45pt];
   \ifnum\j>1
     \draw[latticeorange,line width=.8pt] (39+\j,{7.2*(\prev-.15)})--(40+\j,{7.2*(\acc-.15)});
   \fi
   \fill[latticeorange] (40+\j,{7.2*(\acc-.15)}) circle[radius=1.45pt];}
\end{tikzpicture}
\caption{Magnetization near the left end of the open spin-one chain of length \(L=100\) in the state of the lowest triplet with \(S_{\tot}^z=1\).
The left panel shows the magnetization at the first \(30\) sites and the right panel its sum over the first \(w\) sites.
The dashed line marks \(\tfrac12\).
The data come from a two-site density matrix renormalization group calculation with bond dimension \(128\).}
\label{fig:profile}
\end{figure}
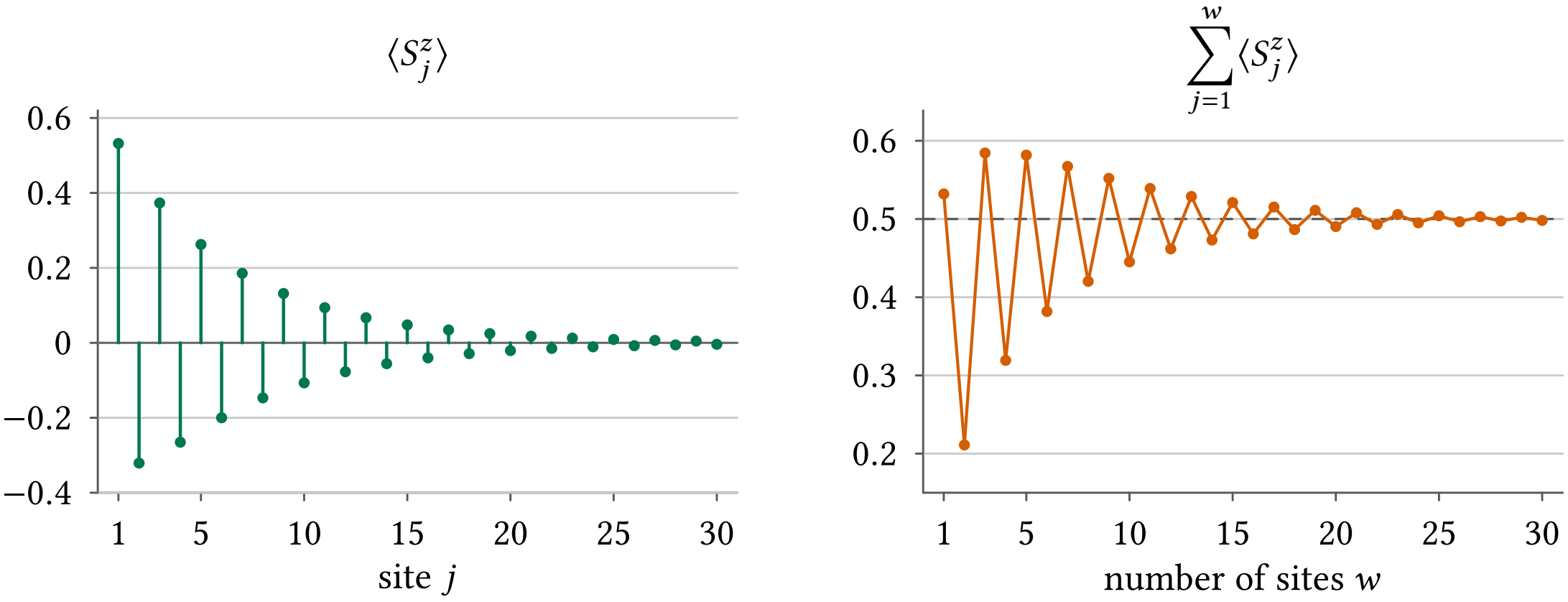

In the highest weight state of the spin-\(S\) multiplet, \eqref{eq:mag} yields \(\langle S_j^z\rangle=s c_j+O(\E^{-cL})\) for \(j\le L/2\), while \eqref{eq:blockspin} bounds the partial sums by
\[
 \left|\sum_{j=1}^w\langle S_j^z\rangle-s\right|\le C\E^{-cw}
 \qquad(1\le w\le L/2).
\]
Figure~\ref{fig:profile} displays the alternating site magnetizations and their cumulative sum for \(S=1\) (\(s=\tfrac12\)).
Del Castillo and Fernández-Rossier \cite{delCastillo24} proposed measuring an individual edge spin's moment by reconstructing this profile from its stray field.
In a ground state, the coefficient of \(c_i c_{L+1-j}\) in \eqref{eq:corr} equals \(-s(s+1)\) for even \(L\) and \(s^2\) for odd \(L\): on even chains the edge spins form a singlet, so the correlation between the first and last spins tends to \(-s(s+1)c_1^2\ne0\).
The joint state of the two edge spins will be used in Section~\ref{sec:recover} to compute the mutual information between the ends.

\FloatBarrier
\subsection{Screening the edge spin}
\label{sec:screen}

In numerical calculations, one often removes the edge degeneracy by attaching an extra spin~\(\tfrac12\) to each end of a spin-one chain \cite{WhiteHuse,KuehnerWhite}, or an extra spin~\(1\) to each end of a spin-two chain \cite{WangQinYu}.
More generally, we determine the residual edge spin when an arbitrary finite cluster of spins is attached to one end, allowing both ferromagnetic and antiferromagnetic exchange couplings as long as Marshall signs can be assigned consistently on the cluster.

\begin{corollary}
\label{cor:screen}
Under the hypotheses of Theorem~\ref{thm:S}, consider \(n\) spins of sizes \(T_j\in\{\tfrac12,1,\tfrac32,\ldots\}\) (\(j=1,\ldots,n\)) coupled to the left endpoint by
\[
 \sum_{\{i,j\}\in\mathcal E} \kappa_{ij}\mathbf T_i\cdot\mathbf T_j,
 \qquad \mathbf T_0=\mathbf S_1 ,
\]
where \(\mathcal E\) is the edge set of a connected graph on \(\{0,\ldots,n\}\) and every \(\kappa_{ij}\) is real and nonzero.
Assume there exist signs \(\sigma_j\in\{1,-1\}\) with \(\sigma_0=1\) and \(\sigma_i\sigma_j=-\operatorname{sgn}(\kappa_{ij})\) on every edge, and put \(m_\partial\coloneqq\sum_{j=1}^n\sigma_j T_j\).
Then the ground space of the resulting half-chain carries a single spin
\begin{equation}
 t=\big|S/2+m_\partial\big| .
 \label{eq:screen}
\end{equation}
For fixed clusters and couplings at both ends with spins \(t_\ell,t_r\) given by \eqref{eq:screen}, the bounds \eqref{eq:k-gap} hold with \(k_0=(2t_\ell+1)(2t_r+1)\).
In particular, coupling a spin \(S/2\) antiferromagnetically to each end produces a unique ground state with a uniform gap for all sufficiently long open chains.
\end{corollary}

\begin{proof}
To bring the attached cluster within Theorem~\ref{thm:boundary}, tensor the Hilbert space at every site with a copy of the cluster's Hilbert space carrying the on-site Hamiltonian \(2\gamma(\1-|\chi\rangle\langle\chi|)\) for a fixed unit vector \(\chi\).
Applying \eqref{eq:ground} to \(|\chi\rangle\langle v|\) (\(v\perp\chi\)) forces each auxiliary copy into \(\chi\), so the bulk ground state is simply tensored with a pure product state and the gap remains \(\gamma\).
Attaching the cluster at the left end now amounts to adding the boundary operator
\[
 B_\ell=\sum_{\{i,j\}\in\mathcal E}\kappa_{ij}\mathbf T_i\cdot\mathbf T_j
        -2\gamma(\1-|\chi\rangle\langle\chi|)
\]
(and analogously \(B_r\) with \(\mathbf T_0=\mathbf S_0\) on \(\Gamma_r\)), which cancels the auxiliary penalty at site one.
Below \(\gamma\), all remaining copies stay frozen in \(\chi\), so we may suppress them and let rotations act on the chain together with the attached spins.

Attach identical clusters to both ends of an odd chain of length \(L\), and pick \(0<E<\gamma\) below the positive spectrum of \(K_i(B_i)\) in \eqref{eq:Kboundary} (Theorem~\ref{thm:boundary}(1)), so that \(\ran Q(B,E)=\ker K_\ell(B_\ell)\otimes\ker K_r(B_r)\) for \(B=B_\ell\otimes\1+\1\otimes B_r\).
We define \(\mathbf J_i\) on \(\ker K_i(B_i)\) by summing the spin matrices of the half-chain and its attached cluster (convergent by \eqref{eq:tails}) and repeat Section~\ref{sec:angular} with \eqref{eq:uniformmatrices} in place of \eqref{eq:Vlocal}, taking for instance \(w_\ell=j\) and \(w_r=1\) to estimate \(S_j^a\) for \(j\le L/2\).
This gives \eqref{eq:blockspin} and, after Haar averaging, \eqref{eq:total} with both clusters included.

Since both endpoints are odd sites, we assign the same Marshall signs \(\sigma_j\) to both clusters, multiplying \(|m_j\rangle\) by \((-1)^{T_j-m_j}\) when \(\sigma_j=-1\).
The assumption on the signs of the bonds keeps all off-diagonal entries nonpositive.
To apply Lemma~\ref{lem:transition} as in the proof of Lemma~\ref{lem:weights}, we need to show that spin exchanges still connect all configurations of a given magnetization on each enlarged end interval.
Represent a spin of size \(T\) and magnetization \(m\) by \(m+T\) occupied places among \(2T\).
Join every place at a vertex to every place at each adjacent vertex.
The graph is connected, so transpositions along edges generate all permutations of the places.
An exchange of an occupied and an empty place along an edge corresponds to an allowed spin exchange.
Thus exchanges connect all configurations of an enlarged end interval (chain sites plus attached cluster) of a given total magnetization.
Because the two bonds to the middle interval are unaffected, Lemma~\ref{lem:transition} and the proof of Lemma~\ref{lem:weights} carry over verbatim, showing that each end carries a single spin \(t\), equal at both ends by reflection.

We now determine \(t\) by computing the ground-multiplet spin in two ways.
Let \(\mathbf S_+,\mathbf S_-\) be the total spins of the two sublattices defined by the Marshall signs, including both clusters.
Since the chain spins are integers and each cluster spin appears twice, every multiplet contains a vector of magnetization zero.
In that sector, both the chain Hamiltonian and the comparison Hamiltonian \(\mathbf S_+\cdot\mathbf S_-\) have connected exchange graphs and nonpositive off-diagonal entries in the Marshall basis, so by Perron--Frobenius each has a unique normalized ground vector with strictly positive entries.
Their strictly positive overlap forces both vectors to share the same total spin.
For sublattice spins \(a\ge b\), the minimum eigenvalue of \(\mathbf S_+\cdot\mathbf S_-\) is \(-b(a+1)\) at total spin \(a-b\).
It is smallest when both sublattice spins are maximal.
The odd chain contributes \(S\) to their signed difference and each cluster contributes \(m_\partial\), giving total spin \(|S+2m_\partial|\).

In the ground multiplet of the odd chain, the two edge spins couple to their maximal total spin \(2t\).
To see this for \(t>0\), recall that rotation covariance makes the matrix of every spin on the half-chain or its cluster a real multiple of \(\mathbf J_i\).
Since the coefficients sum to one, some spin \(\mathbf T\) has a nonzero coefficient, shared by its reflected partner \(\mathbf T'\) on the same sublattice.
In the sector of magnetization \(|S+2m_\partial|\), Perron--Frobenius provides a highest weight ground vector with nonnegative entries, making \(\langle T^-(T')^+\rangle\ge0\).
Using \eqref{eq:uniformmatrices} and passing to the limit as in \eqref{eq:sign}, we find that both edge raising operators annihilate the limiting highest weight vector.
Thus \(2t=|S+2m_\partial|\), proving \eqref{eq:screen}.

For distinct clusters at the two ends we may use separate auxiliary factors.
Each \(K_i(B_i)\) depends only on the cluster at end \(i\), so the final statement of Theorem~\ref{thm:boundary} gives \eqref{eq:k} and \eqref{eq:k-gap} with \(k_0=(2t_\ell+1)(2t_r+1)\).
\end{proof}

For a single attached spin \(T\), the residual edge spin is \(|S/2-T|\) for antiferromagnetic coupling and \(S/2+T\) for ferromagnetic coupling.
If the attached spins form an antiferromagnetic chain with \(T_j=S\), then \(m_\partial\in\{0,-S\}\), so modifying finitely many bond strengths near the boundary preserves the edge spin \(S/2\) as long as all bonds remain antiferromagnetic.

\section{Magnetic fields at the ends of the Heisenberg chain}
\label{sec:fields}

Throughout this section, \(H_L\) denotes the spin-\(S\) open Heisenberg antiferromagnet \eqref{eq:Heisenberg} (\(S\in\{1,2,\ldots\}\)) under the bulk hypotheses of Section~\ref{sec:setup}, established for \(S=1\) in \cite{Tasaki}.
For odd spin-one chains with equal positive boundary fields, Tasaki \cite{Tasaki24} proved ground-state uniqueness and asked whether the spectral gap is uniform in \(L\).
OpenAI \cite{HaldaneField} obtained an explicit uniform lower bound for fields of magnitude \(3/5\) in the normalization of \eqref{eq:Heisenberg} (see \cite[Theorem~2.3]{TasakiIndices}).
We prove a uniform gap for any two fixed nonzero boundary fields, regardless of their relative directions and the parity of \(L\).
We also show that a field at one end of a half-chain always induces total magnetization \(S/2\) along the field, which determines how a field at one end of a finite chain polarizes the opposite end.

\subsection{The gap and the first-order splitting}

For \(\mathbf h_\ell,\mathbf h_r\in\R^3\), take \(B_\ell=-\mathbf h_\ell\cdot\mathbf S_1\) and \(B_r=-\mathbf h_r\cdot\mathbf S_0\) on the two half-chains, so that the open-chain Hamiltonian is
\begin{equation}
 H_L(\mathbf h_\ell,\mathbf h_r)
    =H_L-\mathbf h_\ell\cdot\mathbf S_1-\mathbf h_r\cdot\mathbf S_L,
 \qquad h_i=|\mathbf h_i|,
 \label{eq:fields}
\end{equation}
and denote its spectral gap (the difference of the two lowest eigenvalues, counted with multiplicity) by \(\Delta_L(\mathbf h_\ell,\mathbf h_r)\).

\begin{theorem}[Boundary magnetic fields]
\label{thm:fields}
Assume that the spin-\(S\) Heisenberg antiferromagnet (\(S\in\{1,2,\ldots\}\)) satisfies the bulk hypotheses of Section~\ref{sec:setup}, and consider \(H_L(\mathbf h_\ell,\mathbf h_r)\) in \eqref{eq:fields}.
\begin{enumerate}
 \item \textup{\textbf{Fixed fields.}}
 For every \(\mathbf h\in\R^3\setminus\{0\}\), both half-chain Hamiltonians \(K_\ell(-\mathbf h\cdot\mathbf S_1)\) and \(K_r(-\mathbf h\cdot\mathbf S_0)\) in \eqref{eq:Kboundary} have a simple eigenvalue at zero and a positive spectral gap, so each half-chain has a unique ground state.
 For fixed \(\mathbf h_\ell,\mathbf h_r\), the eigenvalues of \(H_L(\mathbf h_\ell,\mathbf h_r)\) satisfy \eqref{eq:k-gap} with
 \[
  k_0=\begin{cases}
    1,&\text{if both fields are nonzero},\\
    S+1,&\text{if exactly one field vanishes},\\
    (S+1)^2,&\text{if both fields vanish}.
  \end{cases}
 \]
 \item \textup{\textbf{Uniform gap bound.}}
 There exists \(g_0>0\) such that for every \(\mathbf h\ne0\),
 \[
  \inf\bigl(\spec K_\ell(-\mathbf h\cdot\mathbf S_1)\setminus\{0\}\bigr)
  \ge g_0\min\{1,|\mathbf h|\},
 \]
 and likewise for \(K_r(-\mathbf h\cdot\mathbf S_0)\).
 With the same \(g_0\), there are \(c,C>0\) and \(L_0\) such that for every \(L\ge L_0\) and all \(\mathbf h_\ell,\mathbf h_r\in\R^3\),
 \begin{equation}
 \Delta_L(\mathbf h_\ell,\mathbf h_r)
    \ge g_0\min\{1,h_\ell,h_r\}-C\E^{-cL}.
 \label{eq:fieldgap}
 \end{equation}
 \item \textup{\textbf{Small fields.}}
 Let \(c_1>0\) be the first-site coefficient in \eqref{eq:profile} (positive by Corollary~\ref{cor:profile}), and list the \((S+1)^2\) numbers
 \begin{equation}
  c_1(p h_\ell+q h_r),\qquad p,q=0,\ldots,S,
  \label{eq:fieldsplitting}
 \end{equation}
 in nondecreasing order, counting each pair \((p,q)\) once.
 There are \(c,C,h_0>0\) and \(L_0\) such that for all \(L\ge L_0\) and \(0\le h_\ell,h_r\le h_0\), the lowest \((S+1)^2\) excitation energies of \(H_L(\mathbf h_\ell,\mathbf h_r)\), ordered with multiplicity, differ from \eqref{eq:fieldsplitting} entry by entry by at most \(C(h_\ell^2+h_r^2+\E^{-cL})\).
\end{enumerate}
\end{theorem}

\begin{figure}[!htbp]
\centering
\begin{tikzpicture}[lattice diagram,x=1cm,y=1.55cm]
 \draw[->,black!75] (0,-.07)--(0,1.83);
 \node[above] at (0,1.86) {\(\displaystyle\frac{E-E_0}{c_1 h}\)};
 \foreach \y/\q in {0/0,.5/{\frac12},1/1,1.5/{\frac32}}{
  \draw[black!35,densely dotted] (0,\y)--(12.4,\y);
  \draw (0,\y)--(-.08,\y) node[left]{\(\q\)};}
 \foreach \a/\b in {0.72/3.92,4.92/8.12,9.12/12.32}{
  \draw[black!55] (\a,-.25)--(\b,-.25);}
 \foreach \x in {1.12,1.92,2.72,3.52}
  \draw[line width=1.7pt] (\x-.27,0)--(\x+.27,0);
 \foreach \x in {6.12,6.92}{
  \draw[line width=1.7pt] (\x-.27,0)--(\x+.27,0);
  \draw[latticegreen,line width=1.7pt] (\x-.27,1)--(\x+.27,1);}
 \draw[line width=1.7pt] (10.45,0)--(10.99,0);
 \draw[latticeorange,line width=1.7pt] (10.45,.5)--(10.99,.5);
 \draw[latticegreen,line width=1.7pt] (10.45,1)--(10.99,1);
 \draw[latticegreen,line width=1.7pt] (10.45,1.5)--(10.72,1.5);
 \draw[latticeorange,line width=1.7pt] (10.72,1.5)--(10.99,1.5);
 \node[below=2pt] at (2.32,-.25) {free ends};
 \node[below=2pt] at (6.52,-.25) {\(h_\ell=h,\ h_r=0\)};
 \node[below=2pt] at (10.72,-.25) {\(h_\ell=h,\ h_r=h/2\)};
\end{tikzpicture}
\caption{Splitting of the four lowest levels for \(S=1\) according to \eqref{eq:fieldsplitting}.
Each short line represents one state.
We first let \(L\to\infty\), then \(h\searrow0\).
Exciting the left edge spin costs \(c_1 h\) to first order (green).
In the right panel the right edge spin contributes a further \(c_1h/2\) when excited (orange).
The reference energy \(E_0\) is the ground energy for the fields in each panel.}
\label{fig:fields}
\end{figure}
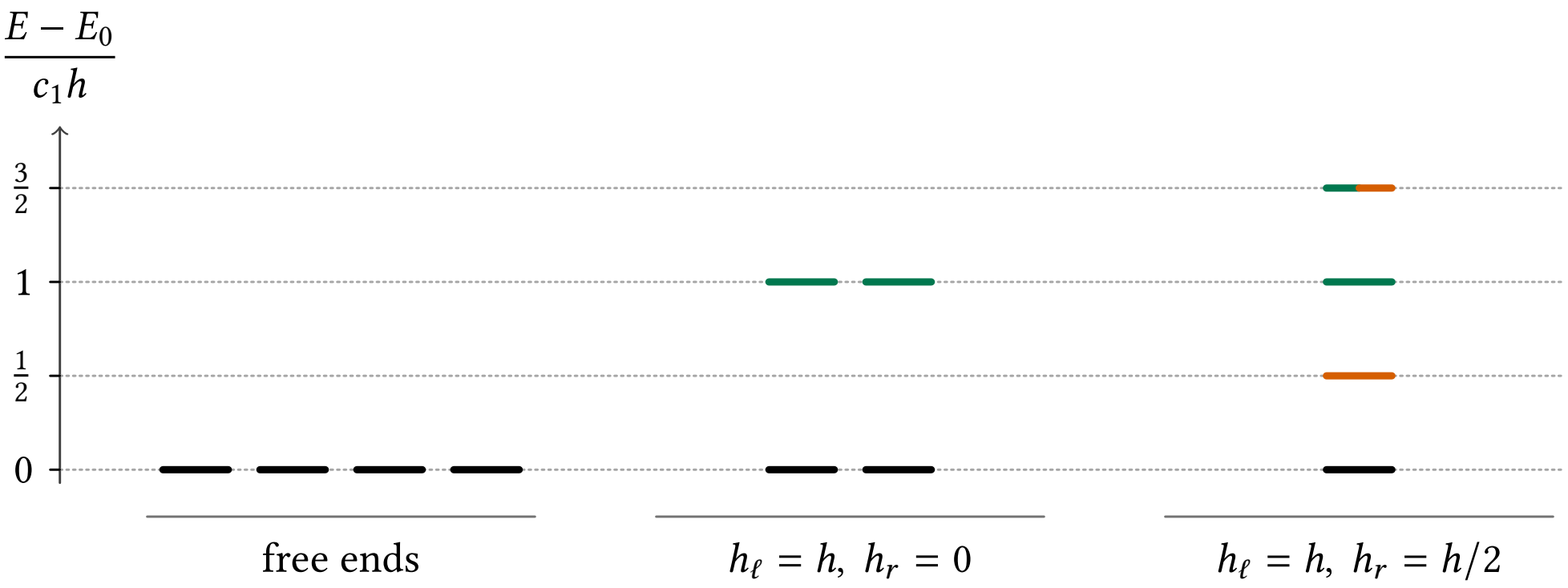

As \(L\to\infty\), the first-order shifts \eqref{eq:fieldsplitting} are simply the excitation energies of two independent spins \(S/2\) in effective fields \(c_1\mathbf h_\ell\) and \(c_1\mathbf h_r\), depending only on the field magnitudes (Figure~\ref{fig:fields}).

Because the spacings among the lowest \((S+1)^2\) zero-field levels can be much smaller than the applied fields, we treat the whole group simultaneously using standard first-order perturbation theory.

\begin{samepage}
\begin{lemma}
\label{lem:firstorder}
For \(a\ge0\) and \(d,M>0\) there exist \(t_0,C>0\) with the following property.
Whenever \(K\) is self-adjoint with \(\spec K\subseteq[0,a]\cup[a+d,\infty)\) and \(A=A^*\) satisfies \(\|A\|\le M\), let \(P(t)=\1_{(-\infty,a+d/2]}(K-tA)\) and \(P=P(0)\).
For \(|t|\le t_0\), the polar part \(U(t)\) of \(P(t)|_{\ran P}\) is a unitary onto \(\ran P(t)\), intertwines the restrictions of every unitary symmetry commuting with \(K\) and \(A\), and satisfies
\begin{equation}
 \|U(t)-P\|\le C|t|,\qquad
 \|U(t)^*(K-tA)U(t)-P(K-tA)P\|\le Ct^2
 \quad\text{on }\ran P.
 \label{eq:firstorder}
\end{equation}
\end{lemma}
\end{samepage}

\begin{proof}
For \(|t|M<d/4\), integrating the resolvent identity around the boundary of the \(d/2\)-neighborhood of \([0,a]\) gives \(\|P(t)-P\|\le C|t|\).
From \(P-PP(t)P=P(P-P(t))^2P\), the polar part satisfies
\[
 U(t)=P(t)P(PP(t)P)^{-1/2}=P+O(|t|),\qquad
 PU(t)=(PP(t)P)^{1/2}=P+O(t^2)
\]
on \(\ran P\) for small \(|t|\), and maps onto \(\ran P(t)\) since \(\|P(t)-P\|<1\).
Because \(K-tA\) leaves \(\ran P(t)\) invariant and \(\|KP\|\le a\),
\[
 PU(t)\,U(t)^*(K-tA)U(t)
 =KPU(t)-tPAU(t)=P(K-tA)P+O(t^2).
\]
Inverting \(PU(t)\) on \(\ran P\) yields \eqref{eq:firstorder}.
Any unitary commuting with \(K\) and \(A\) commutes with both \(P\) and \(P(t)\), and hence intertwines \(U(t)\).
\end{proof}

\begin{proof}[Proof of Theorem~\ref{thm:fields}]
\emph{Uniqueness on a half-chain.}
By Theorem~\ref{thm:boundary} and \eqref{eq:k}, the number of levels approaching the ground energy under equal nonzero boundary fields equals the product of the two half-chain ground space dimensions, independent of the parity of \(L\).
We work along odd lengths so that both endpoints lie on the same sublattice.
Applying the transverse field \((h,0,0)\) with \(h>0\) at both ends gives two field terms with nonpositive off-diagonal entries in the Marshall basis.
We use Tasaki's connectivity argument \cite[Lemma~1]{Tasaki24} on each end interval.
Bond exchanges connect all configurations of fixed magnetization.
The transverse field at the endpoint connects adjacent magnetization sectors, so all configurations on the interval are connected.

Put \(B=-h(S_1^x+S_0^x)\) on the two half-chains (so \(B_L=-h(S_1^x+S_L^x)\)), and choose \(0<E_+<\gamma\) below the positive spectrum of \(K_\partial(B)\).
Then \(\ran Q(B,E_+)=\ker K_\partial(B)\), so by Theorem~\ref{thm:boundary}(3) we have \(\operatorname{rank}P_L(B,E_+)=\dim\ker K_\partial(B)\) and \(\|G_L(B)P_L(B,E_+)\|\le C\E^{-cL}\) for large \(L\).
Suppose \(\dim\ker K_\partial(B)\ge2\).
As in Lemma~\ref{lem:weights}, pick a real linear combination \(\varphi_L\) of two real orthonormal eigenvectors in \(\ran P_L(B,E_+)\) with \(\|\varphi_L^+\|=\|\varphi_L^-\|=1/\sqrt2\), and set \(u_L=\sqrt2\,\varphi_L^+\), \(v_L=\sqrt2\,\varphi_L^-\).
Since \(G_L(B)\) has nonpositive off-diagonal entries, the argument of \eqref{eq:disjoint} implies
\[
 0\le\langle u_L,G_L(B)u_L\rangle+\langle v_L,G_L(B)v_L\rangle
 \le 2\langle\varphi_L,G_L(B)\varphi_L\rangle\le C\E^{-cL},
\]
and hence \(\|(\1-P_L(B,E_+))u_L\|+\|(\1-P_L(B,E_+))v_L\|\to0\) since \(G_L(B)\ge E_+(\1-P_L(B,E_+))\).
Because all configurations on the first and last \(w\) sites are connected, \eqref{eq:vanishing} applies to every matrix unit on those sites, so by finite dimensionality
\[
 \sup_{A\in\A_\partial(w,w),\,\|A\|\le1}
 |\langle u_L,A_Lv_L\rangle|\longrightarrow0
\]
for each fixed \(w\).
On the other hand, applying \eqref{eq:finiteconnect} with \(w_\ell=w_r=1\) and \(t=w-1\) to the normalized projections of \(u_L,v_L\) onto \(\ran P_L(B,E_+)\) bounds this supremum from below by \(1-C\E^{-cw}-o(1)\), a contradiction for large \(w\).

Each half-chain ground space is therefore one dimensional, so by \eqref{eq:allstates} and Theorem~\ref{thm:boundary} each half-chain has a unique ground state and a positive gap.
Since \(h>0\) was arbitrary and rotations act independently on the two half-chains, this holds for every nonzero field vector.
An end with zero field has ground space dimension \(S+1\) by Theorem~\ref{thm:S}, so the final assertion of Theorem~\ref{thm:boundary} establishes part~1.

\emph{Small fields.}
Let \(\delta_{u,L}\) (\(0\le u\le S\)) be the zero-field excitation energy of the lowest spin-\(u\) multiplet and \(\Pi_u\) the projection onto total spin \(u\) in \(\mathcal G_\ell\otimes\mathcal G_r\).
(We keep the exponentially small splittings \(\delta_{u,L}\) explicitly here for use in Section~\ref{sec:remote}.)
For the unitary \(V_L\) of Theorem~\ref{thm:S}, \eqref{eq:total} gives \(V_L^*G_L V_L=\sum_{u=0}^S\delta_{u,L}\Pi_u\) exactly.
In Lemma~\ref{lem:firstorder} take \(K=G_L\), \(t=h_\ell+h_r\) and \(tA=\mathbf h_\ell\cdot\mathbf S_1+\mathbf h_r\cdot\mathbf S_L\), with \(A=0\) if \(t=0\).
Then \(\|A\|\le S\), and \eqref{eq:k-gap} supplies the required uniform gap.
Combining \eqref{eq:firstorder} with \eqref{eq:Vlocal} and \eqref{eq:profile} gives
\begin{equation}
 \begin{aligned}
 &(U(t)V_L)^*\bigl(H_L(\mathbf h_\ell,\mathbf h_r)-E_0(L)\1\bigr)U(t)V_L\\
 &\qquad=\sum_{u=0}^S\delta_{u,L}\Pi_u
 -c_1(\mathbf h_\ell\cdot\mathbf J_\ell+\mathbf h_r\cdot\mathbf J_r)
 +O(t^2+t\E^{-cL}).
 \end{aligned}
 \label{eq:fieldmatrix}
\end{equation}
The first sum in \eqref{eq:fieldmatrix} has norm \(O(\E^{-cL})\) by \eqref{eq:k-gap}.
Independent rotations of the edge spins diagonalize the field term, with eigenvalues \(-c_1(h_\ell m_\ell+h_r m_r)\) for \(m_i=-S/2,\ldots,S/2\).
Subtracting their minimum gives \eqref{eq:fieldsplitting}.
By the min--max principle the error in each excitation energy is at most \(C(t^2+\E^{-cL})\), proving part~3.

\emph{Uniformity in the field strengths.}
Set \(E_+=\gamma/2\), and for \(h\ge0\) define \(\Delta_\partial(h)\) to be the second eigenvalue of \(K_\ell(-hS_1^z)\) below \(E_+\) (counting multiplicity), or \(E_+\) if none exists.
Then \(\Delta_\partial(0)=0\), while \(\Delta_\partial(h)>0\) for \(h>0\) by part~1.
By reflection and rotation invariance, the same function governs both ends and all field directions.
The corresponding value for the tensor sum is therefore \(\min\{\Delta_\partial(h_\ell),\Delta_\partial(h_r)\}\).
Using the first inequality in \eqref{eq:uniformB} when \(N\ge2\) and the second when \(N=1\) yields
\begin{equation}
 \left|\min\{\Delta_L(\mathbf h_\ell,\mathbf h_r),E_+\}
            -\min\{\Delta_\partial(h_\ell),\Delta_\partial(h_r)\}\right|\le C\E^{-cL}.
 \label{eq:fieldcap}
\end{equation}
For \(\mathbf h_\ell=\mathbf h_r=(0,0,h)\), \eqref{eq:fieldcap} expresses \(\Delta_\partial\) as a uniform limit of continuous functions, so \(\Delta_\partial\) is continuous.
By part~3 with \(h_\ell=h_r=h\) we have \(\Delta_\partial(h)=c_1h+O(h^2)\) as \(h\searrow0\).

It remains to rule out a vanishing gap as \(h\to\infty\).
Physically, a strong field freezes both endpoint spins along the field, and their antiferromagnetic bonds to sites \(2\) and \(L-1\) act as effective fields of magnitude \(S\) in the opposite direction.
To make this precise, apply a field \(h\) along the positive \(z\)-axis at both ends at fixed large \(L\).
Adding \(2hS\1\) gives \(hK+H_L\) with \(K=2S\1-S_1^z-S_L^z\).
The kernel of \(K\) consists of states with \(S_1^z=S_L^z=S\), and \(K\ge\1\) on \((\ker K)^\perp\).
We apply \eqref{eq:firstorder} to \(K+h^{-1}H_L\) and multiply the eigenvalues by \(h\).
As \(h\to\infty\), the two lowest eigenvalues of \(hK+H_L\) converge to those of \(H_L\) projected onto \(\ker K\).
On the interior \(L-2\) sites the resulting Hamiltonian is
\[
 \sum_{j=2}^{L-2}\mathbf S_j\cdot\mathbf S_{j+1}
           +S(S_2^z+S_{L-1}^z),
\]
namely \(H_{L-2}\) with boundary fields of magnitude \(S\) pointing in the negative \(z\)-direction.
Comparing \eqref{eq:fieldcap} at lengths \(L\) and \(L-2\), we obtain
\[
 \limsup_{h\to\infty}|\Delta_\partial(h)-\Delta_\partial(S)|\le C\E^{-cL}+C\E^{-c(L-2)},
\]
and in the limit \(L\to\infty\) we conclude that \(\lim_{h\to\infty}\Delta_\partial(h)=\Delta_\partial(S)>0\).
Together with continuity and \(c_1>0\), this implies \(\Delta_\partial(h)\ge g_0\min\{h,1\}\) for some \(g_0>0\).
Since the spectral gap of either half-chain is at least \(\Delta_\partial(h)\), \eqref{eq:fieldcap} establishes \eqref{eq:fieldgap}.
\end{proof}

\subsection{The magnetization of a half-chain}

Before analyzing how a field at one end polarizes the other, we determine the total magnetization of a finite chain and of a half-chain in a boundary field.

\begin{corollary}
\label{cor:moment}
Consider the spin-\(S\) chain of Theorem~\ref{thm:fields} with a field \(h>0\) along the \(z\)-axis at the left endpoint.
\begin{enumerate}
 \item For every \(L\), the ground state \(\rho_{L,h}\) of \(H_L-h S_1^z\) is unique, has total magnetization \(0\) for even \(L\) and \(S\) for odd \(L\), and satisfies \((-1)^{j-1}\rho_{L,h}(S_j^z)>0\) at every site \(j\).
 \item Let \(\eta_h\) be the ground state on \(\Gamma_\ell=[1,\infty)\) with field term \(-h S_1^z\).
 There exist \(C,c>0\) independent of \(h>0\) such that
 \begin{equation}
  \left|\sum_{j=1}^w\eta_h(S_j^z)-\frac S2\right|\le C\E^{-cw}
  \qquad(w\ge1).
  \label{eq:moment}
 \end{equation}
\end{enumerate}
\end{corollary}

\begin{proof}
Tasaki \cite[Lemma~1]{Tasaki24} proved that on odd spin-one chains equal positive fields at both ends give a unique ground state of total magnetization one.
He also noted that the result extends to every integer \(S\ge1\), with total magnetization \(S\).
His proof covers a field at a single end as well.
We give the Perron--Frobenius argument for either parity of \(L\) and use it also to determine the signs of the local magnetizations.
After we rotate the field to the \(x\)-axis, all off-diagonal entries in the Marshall basis are nonpositive.
Bond exchanges together with spin flips at site one connect all configurations.
By Perron--Frobenius, the ground state is unique and has a strictly positive ground vector, in which the nonzero entrywise nonnegative matrix \((-1)^{j-1}S_j^x\) has strictly positive expectation.
Since the Hamiltonian commutes with \(S_{\tot}^x\), this ground vector is an eigenvector of \(S_{\tot}^x\) having positive overlap with the positive vector \(\zeta_L\) of \eqref{eq:staggered}, so its eigenvalue equals \(\sum_{j=1}^L(-1)^{j-1}S\) (\(0\) for even \(L\), \(S\) for odd \(L\)).
Rotating back to the \(z\)-axis proves part~1.

To isolate the contribution of a single half-chain to the total magnetization, we apply equal fields at both ends of an odd chain.
Since \(L\) is odd, the additional term \(-hS_L^x\) in the rotated Hamiltonian also has nonpositive off-diagonal entries in the Marshall basis.
The same argument therefore gives a unique ground state of total magnetization \(S\).
Fix \(h>0\) and \(w\ge1\), and for odd \(L>2w\) let \(\widetilde\rho_{L,h}\) be the ground state of \(H_L-h(S_1^z+S_L^z)\).
By reflection symmetry,
\[
 S=2\sum_{j=1}^w\widetilde\rho_{L,h}(S_j^z)
       +\sum_{j=w+1}^{L-w}\widetilde\rho_{L,h}(S_j^z).
\]
Applying \eqref{eq:middle} with \(w_\ell=w_r=1\) and \(t=\min\{j-1,L-j\}-1\) to each interior site (using \(\omega_0(S_j^z)=0\)) yields
\[
 \left|S-2\sum_{j=1}^w\widetilde\rho_{L,h}(S_j^z)\right|
 \le 2C\sum_{t\ge w-1}\E^{-ct}\le C'\E^{-cw}
\]
uniformly in \(h\).
Both half-chains have a unique gapped ground state by Theorem~\ref{thm:fields}.
With a cutoff below both gaps, \eqref{eq:uniformmatrices} gives \(\widetilde\rho_{L,h}(S_j^z)\to\eta_h(S_j^z)\) for each fixed \(j\).
Letting \(L\to\infty\) through odd lengths proves \eqref{eq:moment}.
\end{proof}

\subsection{Polarizing the opposite end}
\label{sec:remote}

For even spin-one chains, del Castillo, Ferrón, and Fernández-Rossier \cite{delCastillo} used a four-level model to predict how a magnetic field at one end polarizes the other.
We now derive the full reduced state on any right end interval from the Heisenberg Hamiltonian, uniformly in the field strength \(h>0\).

For fixed \(h>0\), the left half-chain carries magnetization \(s=S/2\) by Corollary~\ref{cor:moment}.
The total magnetization of the finite chain is \(S\) for odd \(L\) and \(0\) for even \(L\).
We expect the right end to carry magnetization \(s\) for odd \(L\) and \(-s\) for even \(L\) as \(L\to\infty\).
At fixed even \(L\), however, the magnetization at the right end vanishes as \(h\searrow0\) because the zero-field ground state is a singlet.

When \(h\) is comparable to the zero-field splittings, these splittings can substantially affect the ground vector.
We therefore keep the exact excitation energies \(\delta_{u,L}\) of the lowest spin-\(u\) multiplets at zero field.
For even \(L\), Corollary~\ref{cor:moment}(1) places the ground state of \(H_L-hS_1^z\) in the sector of total magnetization zero.
Restricting the first-order approximation in \eqref{eq:fieldmatrix} to this sector gives the two-spin Hamiltonian
\begin{equation}
 \sum_{u=0}^S\delta_{u,L}\Pi_u-c_1hJ_\ell^z
 \qquad\text{on }\ker(J_\ell^z+J_r^z).
 \label{eq:weightzero}
\end{equation}

\begin{theorem}[Response to a field at the opposite end]
\label{thm:remote}
Assume that the spin-\(S\) Heisenberg antiferromagnet (\(S\in\{1,2,\ldots\}\)) satisfies the bulk hypotheses of Section~\ref{sec:setup}.
There exist \(C,c>0\) and \(L_0\) such that the following holds for every \(L\ge L_0\) and every \(h>0\).
Let \(\rho_{L,h}\) be the ground state of \(H_L-hS_1^z\).
For odd \(L\), set \(D_{L,h}=\1_{\{S/2\}}(J_r^z)\) on the spin-\(S/2\) space \(\mathcal G_r\).
For even \(L\), let \(D_{L,h}\) be the reduced density matrix of the right spin in the unique ground state of \eqref{eq:weightzero} (Lemma~\ref{lem:twospingap}).
Then for every \(1\le w\le L\) and every \(A\in\A_{[1-w,0]}\) on \(\Gamma_r\),
\begin{equation}
 \big|\rho_{L,h}(A_L)-\Tr_{\mathcal G_r}(D_{L,h}\,p_r\pi_r(A)p_r)\big|
          \le C\E^{-c(L-w)}\|A\| .
 \label{eq:remote}
\end{equation}
For \(S=1\) this simplifies to
\begin{equation}
 D_{L,h}=\tfrac12\1+f_L(h) J_r^z,\qquad
 f_L(h)=
 \begin{cases}
  -\dfrac{c_1h}{\sqrt{\delta_L^2+c_1^2 h^2}}, & L\text{ even},\\[5pt]
  1, & L\text{ odd},
 \end{cases}
 \label{eq:crossover}
\end{equation}
where \(\delta_L=E_3(L)-E_0(L)\) is the zero-field singlet--triplet splitting.
In particular, \(\rho_{L,h}(S_L^z)=\tfrac12 c_1 f_L(h)+O(\E^{-cL})\).
\end{theorem}

On even chains, how closely \(D_{L,h}\) approaches the fully polarized state \(\1_{\{-s\}}(J_r^z)\) is controlled by \(\delta_{S,L}/(c_1h)\).
Indeed, since \(0\le\sum_{u=0}^S\delta_{u,L}\Pi_u\le\delta_{S,L}\1\) by Theorem~\ref{thm:S} and \(J_\ell^z=-J_r^z\) on \(\ker(J_\ell^z+J_r^z)\), testing \eqref{eq:weightzero} against \(|s,-s\rangle\) yields \(c_1h\,\Tr_{\mathcal G_r}(D_{L,h}J_r^z)\le-c_1hs+\delta_{S,L}\).
Every vector in \(\ker(J_\ell^z+J_r^z)\) is a combination of \(|m,-m\rangle\), so \(D_{L,h}\) is diagonal in the \(J_r^z\) basis.
Since every nonzero eigenvalue of \(s\1+J_r^z\) is at least one, we obtain the trace norm bound
\begin{equation}
 \bigl\|D_{L,h}-\1_{\{-s\}}(J_r^z)\bigr\|_1
 =2\bigl(1-\langle -s|D_{L,h}|-s\rangle\bigr)
 \le \frac{2\delta_{S,L}}{c_1h}.
 \label{eq:rightpolarization}
\end{equation}
Thus for any integer \(S\ge1\) the two limits along even chains do not commute.
At fixed even \(L\) we have \(\rho_{L,h}(S_L^z)\to0\) as \(h\searrow0\).
At fixed \(h>0\), \(\delta_{S,L}\to0\) and hence \(\rho_{L,h}(S_L^z)\to-sc_1\) as \(L\to\infty\) through even lengths.
Meanwhile, by \eqref{eq:middle}, switching on the field changes the expectation of any observable \(A\) supported in the middle third of the chain by at most \(C\E^{-cL}\|A\|\).

To control the ground vector of \eqref{eq:fieldmatrix} uniformly as \(h\searrow0\), we need a gap lower bound for \eqref{eq:weightzero} linear in \(h\).

\begin{lemma}
\label{lem:twospingap}
There exist \(b_0>0\) and \(L_0\) such that for every even \(L\ge L_0\) and every \(h>0\), the two lowest eigenvalues of \eqref{eq:weightzero}, counted with multiplicity, differ by at least \(b_0 h\).
\end{lemma}

\begin{proof}
In the basis of total spins \(u=0,\ldots,S\) on \(\ker(J_\ell^z+J_r^z)\), \(J_\ell^z\) is tridiagonal because \(\mathbf J_\ell\) transforms as a spin-one vector.
If a subdiagonal entry vanished, \(J_\ell^z\) would preserve the subspace spanned by the states of total spin \(0,\ldots,u\) for some \(u<S\).
This subspace contains the singlet, whose overlap with every \(|m,-m\rangle\) is nonzero because its marginal is maximally mixed.
The spectral projections of \(J_\ell^z\) applied to the singlet therefore span the entire sector, a contradiction.

Divide \eqref{eq:weightzero} by \(h\) and suppose toward a contradiction that the spectral gap tends to zero along some sequence of even lengths and fields.
Pass to a subsequence along which each \(\delta_{u,L}/h\) converges in \([0,\infty]\).
By Theorem~\ref{thm:S}, the finite limits form an initial segment starting at \(u=0\).
The rescaled matrix is bounded below by \(-c_1s\1\), and testing on the singlet bounds its lowest eigenvalue from above by zero.
Along a further subsequence the two lowest eigenvalues have a common finite limit and the corresponding orthonormal eigenvectors both converge.
For each matrix in this subsequence, let \(\xi\) be either of these eigenvectors and \(\lambda\) its eigenvalue.
The eigenvalue equation in the component of total spin \(u\) reads
\[
 \left(\frac{\delta_{u,L}}h-\lambda\right)\xi_u=c_1(J_\ell^z\xi)_u.
\]
The right-hand side is bounded in absolute value by \(c_1s\), so both limiting vectors vanish on the coordinates where \(\delta_{u,L}/h\to\infty\).
On the remaining coordinates we obtain two orthogonal unit eigenvectors for the same eigenvalue of a tridiagonal matrix with nonzero subdiagonal entries.
This is impossible since the first entry determines the entire eigenvector recursively.
\end{proof}

\begin{proof}[Proof of Theorem~\ref{thm:remote}]
For \(S=1\) and even \(L\), writing \eqref{eq:weightzero} in the basis \(|\tfrac12,-\tfrac12\rangle,|-\tfrac12,\tfrac12\rangle\) (where \(\delta_{0,L}=0\), \(\delta_{1,L}=\delta_L\), and \(\Pi_1\) projects onto the symmetric combination) gives
\begin{equation}
 \frac12
 \begin{pmatrix}
  \delta_L-c_1h&\delta_L\\
  \delta_L&\delta_L+c_1h
 \end{pmatrix}.
 \label{eq:twolevel}
\end{equation}
Its gap is \(\sqrt{\delta_L^2+c_1^2h^2}\) and the ground-state weight on \(|-\tfrac12\rangle_r\) is \(\tfrac12(1+c_1h/\sqrt{\delta_L^2+c_1^2h^2})\), establishing \eqref{eq:crossover} (the odd-\(L\) case holds by definition).

To prove \eqref{eq:remote}, we may assume \(L-w\) is sufficiently large since the left-hand side is at most \(2\|A\|\).
For fields exponentially small in \(L-w\), we use perturbation theory on the lowest \((S+1)^2\) states.
For larger fields, the gap of the left half-chain allows us to determine the magnetization at the right end from the total magnetization.
Choose \(\alpha>0\) so that \(3\alpha\) does not exceed either of the decay rates in \eqref{eq:k-gap} and Theorem~\ref{thm:boundary} (for \(E_+=\gamma/2\)).
Let \(\psi_{L,h}\) be a normalized ground vector of \(H_L-hS_1^z\).
By Corollary~\ref{cor:moment}, its total magnetization is \(S\) for odd \(L\) and \(0\) for even \(L\).

\emph{Fields \(0<h<\E^{-\alpha(L-w)}\).}
Here \(\psi_{L,h}\) lies in the range of \(U(h)V_L\) from \eqref{eq:fieldmatrix}, and \(\xi=V_L^*U(h)^*\psi_{L,h}\) carries the same total magnetization by \eqref{eq:total} and Lemma~\ref{lem:firstorder}.
For odd \(L\) this immediately forces \(\xi=|s,s\rangle\) up to phase.
For even \(L\), the restriction of \eqref{eq:fieldmatrix} to \(\ker(J_\ell^z+J_r^z)\) differs from \eqref{eq:weightzero} by at most \(C(h^2+h\E^{-cL})\), and so do their lowest eigenvalues.
Let \(F\) project onto the ground state of \eqref{eq:weightzero}.
Projecting the eigenvalue equation for \(\xi\) onto \(\ran(\1-F)\) and using Lemma~\ref{lem:twospingap}, we obtain
\[
 b_0h\|(\1-F)\xi\|\le 2C(h^2+h\E^{-cL}),\qquad
 \|(\1-F)\xi\|\le C'(h+\E^{-cL})\le C''\E^{-c'(L-w)},
\]
with \(c'=\min\{\alpha,c\}\).
Since tracing out the left spin contracts the trace norm \(\bigl\|\,|\xi\rangle\langle\xi|-F\bigr\|_1=2\|(\1-F)\xi\|\), the right marginal of \(|\xi\rangle\langle\xi|\) lies within \(C\E^{-c'(L-w)}\) of \(D_{L,h}\) in trace norm.
For either parity, \eqref{eq:firstorder} bounds the change in the expectation of \(A_L\) by \(Ch\|A\|\) when we replace \(U(h)V_L\xi\) by \(V_L\xi\).
Equation~\eqref{eq:Vlocal} with \(w_\ell=0,w_r=w\) now gives \eqref{eq:remote}.

\emph{Fields \(h\ge\E^{-\alpha(L-w)}\).}
Include \(B=-hS_1^z\) in the left half-chain Hamiltonian \(K_\ell(B)\), whose gap is at least \(g_0\min\{h,1\}\) by Theorem~\ref{thm:fields}(2), while the free right half-chain has gap \(\Delta\).
Setting \(E(h)=\tfrac12\min\{g_0,\Delta\}\min\{1,h\}\le\gamma/2\) (Proposition~\ref{prop:next}), every positive energy of \(K_\partial(B)\) is at least \(2E(h)\), so
\[
 \ran Q(B,E(h))=\ker K_\ell(B)\otimes\mathcal G_r,\qquad
 \dist(E(h),\spec K_\partial(B))=E(h).
\]
Fixing a unit vector in the one-dimensional space \(\ker K_\ell(B)\) identifies \(\ran Q(B,E(h))\) with \(\mathcal G_r\).

Split the total magnetization as \(S_{\tot}^z=\sum_{j=1}^{\lfloor L/2\rfloor}S_j^z+\sum_{j=\lfloor L/2\rfloor+1}^LS_j^z\), and apply Theorem~\ref{thm:boundary}(3) with the three width pairs \((\lfloor L/2\rfloor,0)\), \((1,\lceil L/2\rceil)\), and \((1,w)\) (for \(A_L\)).
All three cover the support of \(B\) and leave \(M\ge(L-w)/2-1\) intervening sites, so for large \(L-w\) our choice of \(\alpha\) ensures
\[
 E(h)\ge\tfrac12\min\{g_0,\Delta\}\E^{-\alpha(L-w)}\ge\E^{-3\alpha M}.
\]
Theorem~\ref{thm:boundary}(3) therefore provides a single unitary \(V_{L,h}:\mathcal G_r\to\ran P_L(B,E(h))\) for all three pairs.
On each half-sum the error in \eqref{eq:uniformmatrices} is \(O(L\E^{-cL})\).
For the left sum we use \eqref{eq:moment} and for the right sum we use \(\sum_{j=1}^{\lceil L/2\rceil}c_j=1+O(\E^{-cL})\) from \eqref{eq:profile}.
This gives
\begin{equation}
 V_{L,h}^*S_{\tot}^z V_{L,h}=s\1+J_r^z+O(\E^{-cL}).
 \label{eq:totalfield}
\end{equation}
Setting \(\xi_r=V_{L,h}^*\psi_{L,h}\in\mathcal G_r\) and using the total magnetization of \(\psi_{L,h}\), \eqref{eq:totalfield} implies
\[
 \|(J_r^z-m\1)\xi_r\|\le C\E^{-cL},\qquad
 m=\begin{cases}s,& L\text{ odd},\\-s,& L\text{ even}.\end{cases}
\]
Because the eigenvalues of \(J_r^z\) are simple and spaced by one, \(\xi_r\) lies within \(C\E^{-cL}\) of the line \(\C|m\rangle\).
For odd \(L\) the projection onto this line is \(D_{L,h}\) itself.
For even \(L\), \eqref{eq:rightpolarization} and \eqref{eq:k-gap} give
\[
 \bigl\|D_{L,h}-\1_{\{-s\}}(J_r^z)\bigr\|_1
 \le\frac{2\delta_{S,L}}{c_1h}
 \le C\E^{-3\alpha L+\alpha(L-w)}\le C\E^{-2\alpha L}.
\]
Hence \(\bigl\|\,|\xi_r\rangle\langle\xi_r|-D_{L,h}\bigr\|_1\le C\E^{-cL}\) for both parities, and applying \eqref{eq:uniformmatrices} to \(A\) with widths \((1,w)\) establishes \eqref{eq:remote}.
Finally, taking \(w=1\) and \(A=S_0^z\) in \eqref{eq:remote} yields \(\rho_{L,h}(S_L^z)=c_1\Tr_{\mathcal G_r}(D_{L,h}J_r^z)+O(\E^{-cL})=\tfrac12 c_1 f_L(h)+O(\E^{-cL})\) for \(S=1\).
\end{proof}

\section{The bulk index and the states at the ends}
\label{sec:index}

The boundary field in Theorem~\ref{thm:fields} lifts the degeneracy of the Heisenberg half-chain by breaking rotation symmetry.
We now determine how much degeneracy must survive when boundary terms preserve a given symmetry.
For general periodic chains satisfying the bulk hypotheses of Section~\ref{sec:setup}, we relate the Ogata index to the multiplicities of half-chain eigenvalues.
We then minimize the number of levels approaching the ground energy over all separate symmetry-preserving boundary terms.

\subsection{The symmetry on a half-chain}

Bachmann and Nachtergaele \cite[Sections~3--4]{BachmannNachtergaele} constructed excess spin operators generating rotations on one half of a spin chain and linked them to boundary degrees of freedom in finitely correlated chains and certain loop models.
Here a compact group \(G\) acts on each site space \(\mathcal H_j\) through a continuous unitary representation \(U_j\), with induced action
\[
 \zeta_g(A)=\Bigl(\bigotimes_{j\in X}U_j(g)\Bigr)A\Bigl(\bigotimes_{j\in X}U_j(g)\Bigr)^*
 \qquad(g\in G,\ A\in\A_X,\ X\subset\Z\text{ finite}).
\]
We assume that \(\zeta_g(\Phi_0(X))=\Phi_0(X)\) for every \(g\in G\) and nonempty finite \(X\), and that the representations \(U_j\) are periodic in \(j\), passing to a common period \(m\) with \(\Phi_0\) (permissible since \(\omega_0\) is the unique ground state even without periodicity).

To connect the Ogata index across a cut of \(\Z\) to the half-chain Hamiltonian \(K_i\), take first \(b=a-1\) so that \(\Gamma_\ell\) and \(\Gamma_r\) partition \(\Z\).
By uniqueness, \(\omega_0\) is pure, and since \(\omega_0\) and \(\eta_\ell\otimes\eta_r\) are ground states of interactions differing only by finitely many terms crossing the cut, Lemma~\ref{lem:tails} yields
\begin{equation}
 \pi_{\omega_0}\simeq \pi_\ell\otimes\pi_r
 \quad\text{as representations of }\A_\Z .
 \label{eq:split}
\end{equation}
While a tensor-product splitting already follows from the split property for gapped chains \cite{Matsui13}, \eqref{eq:split} explicitly identifies the two factors with the free-end half-chain representations \(\pi_\ell\) and \(\pi_r\).

By uniqueness, \(\omega_0\) is \(G\)-invariant.
Let \(U_{\omega_0}(g)\) be the implementing unitary fixing \(\Omega_{\omega_0}\).
In the representation \eqref{eq:split}, conjugation by \(U_{\omega_0}(g)\) preserves the factor \(\mathcal B(\mathcal H_\ell)\otimes\1\) generated by \(\A_{\Gamma_\ell}\), and since every automorphism of \(\mathcal B(\mathcal H_\ell)\) is inner, there is a unitary \(W_\ell(g)\) on \(\mathcal H_\ell\) implementing it.
Then \((W_\ell(g)^*\otimes\1)U_{\omega_0}(g)\) lies in the commutant \(\1\otimes\mathcal B(\mathcal H_r)\), giving \(U_{\omega_0}(g)=W_\ell(g)\otimes W_r(g)\) for a unitary \(W_r(g)\) on \(\mathcal H_r\).
For \(i=\ell,r\), \(g\in G\), and \(A\in\A_{\Gamma_i}\), we obtain
\begin{equation}
 W_i(g)\pi_i(A)W_i(g)^*=\pi_i(\zeta_g(A)),\qquad
 W_i(g)K_iW_i(g)^*=K_i .
 \label{eq:W}
\end{equation}
The second identity holds because \(\zeta_g\) commutes with the half-chain dynamics, so \(W_i(g)K_iW_i(g)^*\) and \(K_i\) generate the same dynamics in the irreducible representation \(\pi_i\) and share spectral minimum zero.

By irreducibility, \(W_i(g)W_i(h)=\alpha_i(g,h)W_i(gh)\) for a multiplier \(\alpha_i(g,h)\) of modulus one.
Thus \(W_i\) is a projective representation of \(G\).
Rephasing \(W_i(g)\mapsto z(g)W_i(g)\) preserves \eqref{eq:W} and multiplies \(\alpha_i(g,h)\) by the coboundary \(z(g)z(h)/z(gh)\).
The cohomology class of \(\alpha_i\) is therefore independent of these phases.
It is the invariant used to classify symmetric gapped phases of matrix product states with a unique ground state \cite{CGW11,SPC11}.
For finite \(G\), Ogata's index \cite[Proposition~1.6 and Definition~1.7]{Ogata21} is this class on the right half of the line, which in our notation is \(\Gamma_\ell=[a,\infty)\).

For \(b=a-1\), the group law for \(U_{\omega_0}(g)=W_\ell(g)\otimes W_r(g)\) gives \(\alpha_\ell\alpha_r=1\).
Enlarging a half-chain by a site \(j\) tensors \(W_i(g)\) with the linear on-site representation \(U_j(g)\) up to unitary equivalence and phases \cite[Lemma~8]{OTT}.
This leaves the cohomology class unchanged, so the classes at the two ends are inverse for any endpoints modulo \(m\).
By \eqref{eq:W}, every eigenspace of \(K_i\) carries the same multiplier \(\alpha_i\).

For \(G=\Z_2\times\Z_2\) with generators \(g_x,g_z\) of order two, we may take \(W_i(1)=\1\) and rephase \(W_i(g_x),W_i(g_z)\) so that both square to \(\1\) and \(W_i(g_xg_z)=W_i(g_x)W_i(g_z)\).
Their group commutator is then a scalar \(\sigma\1\),
\begin{equation}
 W_i(g_x)W_i(g_z)W_i(g_x)^*W_i(g_z)^*=\sigma\1,
 \qquad \sigma\in\{+1,-1\},
 \label{eq:index}
\end{equation}
since conjugating \(W_i(g_z)\) twice by \(W_i(g_x)\) multiplies it by \(\sigma^2=1\).
The sign \(\sigma\) is phase-invariant and equal at both ends (as \(\sigma^{-1}=\sigma\)).
When \(\sigma=+1\), the two commuting involutions share a common eigenvector in every nonzero invariant subspace, so all irreducible subspaces are one-dimensional.
When \(\sigma=-1\), any eigenvector \(v\) of \(W_i(g_x)\) and its image \(W_i(g_z)v\) (which carries the opposite eigenvalue) span an irreducible invariant plane, so every irreducible subspace has dimension two and every finite-dimensional invariant subspace is even dimensional.

\begin{corollary}
\label{cor:fourfold}
Assume the bulk hypotheses of Section~\ref{sec:setup} and suppose the Ogata index of \(\omega_0\) for \(G=\Z_2\times\Z_2\) is \(-1\).
Fix endpoints \(a,b\) modulo \(m\), let \(B_\ell,B_r\) be \(G\)-invariant self-adjoint boundary operators of finite support, and set \(B=B_\ell\otimes\1+\1\otimes B_r\).
\begin{enumerate}
 \item For \(i=\ell,r\), every eigenvalue of \(K_i(B_i)\) below \(\gamma\) has even multiplicity.
 \item For every \(0\le e<\gamma\), the number of indices \(j\) with \(E_j(L,B)-E_0(L,B)\to e\) is divisible by four.
 \item If reflection maps one half-chain interaction (including its boundary operator) to the other, then the smallest strictly positive limiting excitation energy below \(\gamma\), if one exists, has multiplicity divisible by eight.
\end{enumerate}
\end{corollary}

\begin{proof}
By \eqref{eq:Kboundary} and \eqref{eq:W}, \(W_i(g)\) commutes with \(K_i(B_i)\).
Each eigenspace below \(\gamma\) is invariant under \(W_i\) and finite dimensional by Theorem~\ref{thm:boundary}, so its dimension is even by \eqref{eq:index}.
For part~2, pick \(E_+\in(e,\gamma)\).
By \eqref{eq:uniformB}, the multiplicity of \(e\) counts pairs in \eqref{eq:sums} for \(K_\ell(B_\ell)\) and \(K_r(B_r)\) summing to \(e\), and each pair \((\lambda,e-\lambda)\) contributes the product of two even multiplicities, a multiple of four.
For part~3, choose pure ground states related by reflection, so \(K_\ell(B_\ell)\) and \(K_r(B_r)\) are unitarily equivalent (Theorem~\ref{thm:boundary}).
The smallest positive limiting energy \(e<\gamma\) can arise only from an excitation of one half while the other stays in its ground space.
Either half can carry the excitation, so the total multiplicity is \(2\dim\ker K_\ell(B_\ell)\,\dim\ker(K_\ell(B_\ell)-e\1)\), divisible by eight by part~1.
\end{proof}

For the spin-one Heisenberg chain, Tasaki \cite[Proposition~2.4 and Corollary~2.5]{TasakiIndices} proved that a ground state obtained with equal boundary fields has index \(-1\).
By bulk uniqueness this state is \(\omega_0\).
Together with reflection and Corollaries~\ref{cor:k} and~\ref{cor:fourfold}, the index alone forces \(k_0\) to be the square of an even integer (\(4\) or \(\ge16\)).
Conversely, Theorem~\ref{thm:S} determines \(k_0\) independently and lets us compute the index for every positive integer spin \(S\) under the bulk hypotheses.
Let \(g_x,g_z\) be the \(\pi\) rotations about the \(x\)- and \(z\)-axes.
By \eqref{eq:endrotation}, \eqref{eq:W}, and \eqref{eq:span}, the unitaries \(\E^{-\I\pi J_i^a}\) and \(W_i(g_a)\) agree on \(\mathcal G_i\) up to a phase.
Since rotating by \(\pi\) about the \(x\)-axis sends \(J_i^z\) to \(-J_i^z\), the commutator in \eqref{eq:index} acts on the spin-\(S/2\) space as
\[
 \E^{-\I\pi J_i^x}\E^{-\I\pi J_i^z}\E^{\I\pi J_i^x}\E^{\I\pi J_i^z}
 =\E^{2\pi\I J_i^z}=(-1)^S\1,
\]
so the Ogata index equals \((-1)^S\).

\subsection{Symmetry-preserving boundary terms}

For a general compact group \(G\) and \(G\)-invariant self-adjoint boundary operators \(B_\ell,B_r\) of finite support, let \(k_0(B_\ell,B_r)\) be the number of levels of \(H_L(B_\ell\otimes\1+\1\otimes B_r)\) approaching the ground energy.
By Theorem~\ref{thm:boundary} and \eqref{eq:k}, \(k_0(B_\ell,B_r)=\dim\ker K_\ell(B_\ell)\,\dim\ker K_r(B_r)\), so the degeneracy can be minimized independently at each end.
For sufficiently small \(\|B_i\|\), the projective representation of \(G\) on \(\ker K_i(B_i)\) is equivalent to a subrepresentation of the one on \(\mathcal G_i\).
Stronger boundary terms can also select representations occurring elsewhere in \(\mathcal H_i\).
For \(\mathcal E\in\{\mathcal G_i,\mathcal H_i\}\), let \(d_i(\mathcal E)\) denote the smallest dimension of a nonzero \(W_i\)-invariant subspace of \(\mathcal E\).

\begin{samepage}
\begin{proposition}[Minimum degeneracy for symmetric boundary terms]
\label{prop:minimum}
Assume the bulk hypotheses of Section~\ref{sec:setup} and fix the endpoints \(a,b\) modulo \(m\) and a compact on-site symmetry group \(G\) as above.
Let \(\Delta_\ell,\Delta_r\) denote the half-chain gaps of Proposition~\ref{prop:next}.
In both parts, the minima are taken over pairs of \(G\)-invariant self-adjoint boundary operators \(B_\ell,B_r\) of finite support.
\begin{enumerate}
 \item \textup{\textbf{Weak boundary terms.}}
 For every \(0<\eta<\tfrac12\min\{\Delta_\ell,\Delta_r\}\),
 \begin{equation}
  \min_{\|B_\ell\|,\|B_r\|\le\eta} k_0(B_\ell,B_r)
  =d_\ell(\mathcal G_\ell)d_r(\mathcal G_r).
  \label{eq:weakminimum}
 \end{equation}
 The supports of a minimizing pair can be chosen independently of \(\eta\).
 \item \textup{\textbf{Arbitrary boundary strength.}}
 We have
 \begin{equation}
  \min_{B_\ell,B_r} k_0(B_\ell,B_r)
  =d_\ell(\mathcal H_\ell)d_r(\mathcal H_r).
  \label{eq:minimum}
 \end{equation}
\end{enumerate}
For \(G=\Z_2\times\Z_2\), both minima equal four if the Ogata index is \(-1\) and one if it is \(+1\).
\end{proposition}
\end{samepage}

\begin{proof}
Since \(\ker K_i(B_i)\) is a nonzero \(W_i\)-invariant subspace of \(\mathcal H_i\) (Theorem~\ref{thm:boundary} and \eqref{eq:W}), the lower bound in \eqref{eq:minimum} is immediate.
To prove the lower bound in \eqref{eq:weakminimum}, test \(K_i+\pi_i(B_i)\) on a unit vector in \(\mathcal G_i\).
Its minimum eigenvalue is at most \(\|B_i\|\), so any unit vector \(v\in\ker K_i(B_i)\) satisfies
\[
 \Delta_i\|(\1-p_i)v\|^2
 \le \langle v,K_iv\rangle
 =\min\spec(K_i+\pi_i(B_i))-\langle v,\pi_i(B_i)v\rangle
 \le 2\|B_i\| .
\]
For \(\|B_i\|<\Delta_i/2\), \(p_i\) therefore maps \(\ker K_i(B_i)\) injectively onto a \(W_i\)-invariant subspace of \(\mathcal G_i\), whose dimension is at least \(d_i(\mathcal G_i)\).

\emph{Weak boundary terms.}
Let \(F\) project orthogonally onto a \(W_i\)-invariant subspace of \(\mathcal G_i\) of dimension \(d_i(\mathcal G_i)\).
By \eqref{eq:span} we can choose a local self-adjoint observable \(A\) with \(p_i\pi_i(A)p_i=F\).
Averaging \(\zeta_g(A)\) over \(G\) preserves this identity since \(F\) commutes with \(W_i(g)\).
We may take \(A\) invariant without enlarging its support.
Applying \eqref{eq:firstorder} with \(K=K_i\), \(a=0\), and \(d=\Delta_i\) yields
\[
 U(t)^*(K_i-t\pi_i(A))U(t)=-tF+O(t^2)
 \qquad\text{on }\mathcal G_i .
\]
For small \(t>0\), exactly \(\operatorname{rank}F=d_i(\mathcal G_i)\) eigenvalues of \(K_i-t\pi_i(A)\) lie below \(-t/2\), so \(\dim\ker K_i(-tA)\le d_i(\mathcal G_i)\).
Choosing \(t\) small enough that \(t\|A\|\le\eta\) attains equality in \eqref{eq:weakminimum} with support independent of \(\eta\).

\emph{Arbitrary boundary strength.}
Fix a \(W_i\)-invariant subspace \(\mathcal E\subseteq\mathcal H_i\) of dimension \(d_i(\mathcal H_i)\) with orthogonal projection \(P_{\mathcal E}\).
By decoupling finitely many spins at the boundary, we first arrange that the resulting ground space contains a copy of \(\mathcal E\) up to a one-dimensional character.
We can then apply the argument for weak boundary terms.

By irreducibility of \(\pi_i\), local observables applied to a nonzero ground vector have dense span in \(\mathcal H_i\), so for a sufficiently large initial interval \(X\) consisting of complete periods, the map
\[
 \A_X\otimes\mathcal G_i\longrightarrow\mathcal E,\qquad
 A\otimes v\longmapsto P_{\mathcal E}\pi_i(A)v
\]
is nonzero.
By \eqref{eq:W} it intertwines \(\zeta_g\otimes W_i(g)|_{\mathcal G_i}\) with \(W_i(g)|_{\mathcal E}\), and minimality makes \(\mathcal E\) irreducible, so the map is onto.
Endowing \(\A_X\) with the Hilbert--Schmidt inner product makes the action on \(\A_X\otimes\mathcal G_i\) unitary, so the orthogonal complement of the kernel carries a copy of \(\mathcal E\).

Set \(q=\dim\mathcal H_X\).
To realize \(\A_X\simeq\mathcal H_X\otimes\mathcal H_X^*\) on physical spins up to a one-dimensional character, contract the dual factor with \(\bigwedge^q\mathcal H_X\):
\[
 \A_X\otimes\bigwedge\nolimits^q\mathcal H_X
 \simeq\mathcal H_X\otimes\bigwedge\nolimits^{q-1}\mathcal H_X
 \subseteq\mathcal H_X^{\otimes q},
\]
which intertwines the \(G\)-actions and multiplies the representation only by the determinant phase without altering invariant subspaces.
Let \(Y\) consist of the first \(q\) consecutive copies of \(X\) at end \(i\).
We cancel all interaction terms meeting \(Y\) with the invariant boundary operator
\[
 B_i^{(0)}=-\sum_{\substack{Z\subseteq\Gamma_i\\Z\cap Y\ne\varnothing}}\Phi_0(Z).
\]
Translating the remaining half-chain by whole periods identifies it with \(\Gamma_i\), so in \(\mathrm{id}_{\A_Y}\otimes\pi_i\) the Hamiltonian is \(\1\otimes K_i\) with ground space \(\mathcal H_X^{\otimes q}\otimes\mathcal G_i\) and spectral gap \(\Delta_i\).
Theorem~\ref{thm:boundary} identifies this representation and Hamiltonian with \(\pi_i\) and \(K_i(B_i^{(0)})\), and the symmetry is implemented up to phase by \((\bigotimes_{j\in Y}U_j(g))\otimes W_i(g)\).
Thus \(\ker K_i(B_i^{(0)})\) contains an invariant subspace of dimension \(d_i(\mathcal H_i)\).
Repeating the argument for weak boundary terms on this finite-dimensional ground space, we obtain an invariant local self-adjoint \(A\) such that \(B_i=B_i^{(0)}-tA\) satisfies \(\dim\ker K_i(B_i)\le d_i(\mathcal H_i)\) for small \(t>0\), proving \eqref{eq:minimum}.

Finally, for \(G=\Z_2\times\Z_2\), the remark after \eqref{eq:index} gives \(d_i(\mathcal G_i)=d_i(\mathcal H_i)=2\) for index \(-1\) and \(1\) for index \(+1\), so both minima equal four and one, respectively.
\end{proof}

As an illustration, consider rotation-invariant boundary terms on the spin-\(S\) Heisenberg chain under the hypotheses of Theorem~\ref{thm:S}.
Because each \(\mathcal G_i\) carries an irreducible spin \(S/2\), \eqref{eq:weakminimum} gives \((S+1)^2\) for weak perturbations.
Now decouple the first two spins at each end.
The two free spins of size \(S\) can combine to form spin \(\lfloor S/2\rfloor\).
Coupling this spin to the edge spin \(S/2\) of the remaining chain produces a singlet for even \(S\) and a spin-\(\tfrac12\) doublet for odd \(S\).
By \eqref{eq:Kboundary} this multiplet occurs in \(\mathcal H_i\), so \(d_i(\mathcal H_i)=1\) for even \(S\) and \(d_i(\mathcal H_i)\le2\) for odd \(S\).
For odd \(S\), the anticommuting \(\pi\) rotations in \eqref{eq:index} rule out a one-dimensional invariant subspace, forcing \(d_i(\mathcal H_i)=2\).
For rotation-invariant boundary terms of arbitrary strength we thus obtain
\[
 \min_{B_\ell,B_r} k_0(B_\ell,B_r)
 =\begin{cases}
  1,&S\text{ even},\\
  4,&S\text{ odd}.
 \end{cases}
\]
For spin two, weak rotation-invariant boundary perturbations always leave nine levels approaching the ground energy, whereas suitably strong ones yield a unique ground state with a uniform gap by \eqref{eq:k-gap}.

\section{The two ends under weak perturbations}
\label{sec:stable}

We now allow weak, exponentially decaying perturbations throughout the chain.
Even if the perturbation breaks periodicity, a uniform gap separates the lowest \(k_0\) levels from the rest of the spectrum \cite[Corollary~2.7, Eq.~(14)]{LocalDetermination}.
We show that on the span of these \(k_0\) states, the perturbed Hamiltonian decouples into a sum of two matrices, one for each end, up to an error exponentially small in \(L\).
In particular, a compact on-site symmetry keeps the splitting exponentially small for all weak invariant perturbations if and only if both edge representations are irreducible.

For an interaction \(\mathcal V\) on \(\Lambda_L\) (possibly depending on \(L\)) and \(\mu>0\), set
\[
 H_L(\mathcal V)=H_L+\sum_{Z\subseteq\Lambda_L}\mathcal V(Z),\qquad
 \|\mathcal V\|_{\mu,1}
   =\sup_{x\in\Lambda_L}\sum_{Z\ni x}\E^{\mu\diam Z}\|\mathcal V(Z)\|,
\]
taking the supremum over \(x\in\Z\) for interactions on the infinite line.
Denote the ordered eigenvalues of \(H_L(\mathcal V)\) (counted with multiplicity from \(j=0\)) by \(E_j(L,\mathcal V)\), and set \(G_L(\mathcal V)=H_L(\mathcal V)-E_0(L,\mathcal V)\1\).
Allowing any compact on-site symmetry group \(G\) as in Section~\ref{sec:index} (including the trivial group) with common period \(m\), we write \(\mathcal U_L(g)=\bigotimes_{j\in\Lambda_L}U_j(g)\) and reuse \(W_i(g)\) for the restriction of \eqref{eq:W} to \(\mathcal G_i\).
We call \(\mathcal V\) invariant if every term \(\mathcal V(Z)\) is invariant.
If only the sum is invariant, averaging each term over \(G\) preserves the sum without enlarging supports or increasing \(\|\mathcal V\|_{\mu,1}\).

\begin{samepage}
\begin{theorem}[Effective Hamiltonians at the two ends]
\label{thm:protect}
Let \(\Phi_0\) satisfy the bulk hypotheses of Section~\ref{sec:setup}.
Fix endpoints \(a,b\) modulo \(m\), an on-site symmetry group \(G\) as above, and \(\mu>0\).
As in \eqref{eq:k}, let \(\mathcal G_i=\ker K_i\), \(n_i=\dim\mathcal G_i\), and \(k_0=n_\ell n_r\).
There exist \(\varepsilon,C,c,d>0\) and \(L_0\) such that for every \(L\ge L_0\) and every \(G\)-invariant perturbation \(\mathcal V\) with \(\|\mathcal V\|_{\mu,1}\le\varepsilon\), the following hold:
\begin{enumerate}
 \item \textup{\textbf{Gap.}}
 The lowest \(k_0\) levels are separated from the rest of the spectrum by
 \[
  E_{k_0}(L,\mathcal V)-E_{k_0-1}(L,\mathcal V)\ge d .
 \]
 Denote by \(P_L(\mathcal V)\) the spectral projection onto these \(k_0\) states.
 \item \textup{\textbf{Symmetry and energies.}}
 There exist a unitary \(Z_L:\mathcal G_\ell\otimes\mathcal G_r\to\ran P_L(\mathcal V)\) and phases \(\lambda_L(g)\) such that
 \begin{equation}
 Z_L^*\mathcal U_L(g)Z_L=\lambda_L(g)\,W_\ell(g)\otimes W_r(g)\qquad(g\in G),
 \label{eq:edgeaction}
 \end{equation}
 together with self-adjoint matrices \(H_i^{\mathrm{eff}}\) on \(\mathcal G_i\) having lowest eigenvalue zero and commuting with every \(W_i(g)\) such that
 \begin{equation}
 \|Z_L^*G_L(\mathcal V)Z_L-H_\ell^{\mathrm{eff}}\otimes\1-\1\otimes H_r^{\mathrm{eff}}\|\le C\E^{-cL}.
 \label{eq:effective}
 \end{equation}
 Both \(Z_L\) and \(H_i^{\mathrm{eff}}\) may depend on \(L\) and \(\mathcal V\).
 \item \textup{\textbf{Local observables.}}
 In these coordinates, every observable \(A\) supported at distance at least \(r\ge0\) from the right endpoint satisfies
 \begin{equation}
 \left\|Z_L^*AZ_L-\frac{1}{n_r}\Tr_{\mathcal G_r}(Z_L^*AZ_L)\otimes\1\right\|
 \le C\E^{-cr}\|A\|,
 \label{eq:localpert}
 \end{equation}
 and analogously with left and right interchanged.
\end{enumerate}
\end{theorem}
\end{samepage}

An observable \(A\) at distance at least \(r\) from \emph{both} endpoints has nearly the same expectation in all states supported on \(\ran P_L(\mathcal V)\).
Indeed, averaging \(Z_L^*AZ_L\) over unitary conjugations on each factor in turn gives the normalized trace times the identity.
Each average is contractive, so \eqref{eq:localpert} at the two ends gives, with \(P=P_L(\mathcal V)\),
\begin{equation}
 \left\|PAP-\frac{\Tr(PAP)}{k_0}P\right\|\le C\E^{-cr}\|A\|,
 \label{eq:scalar}
\end{equation}
which holds without symmetry by taking \(G\) trivial.
For a fixed energy window below the bulk gap, \cite[part~2 of Theorem~2.2]{LocalDetermination} compares the states in that window with the perturbed bulk ground state at a stretched-exponential rate.
For the lowest \(k_0\) states, \eqref{eq:scalar} gives exponential decay of the differences between their local expectations.

We now use the decomposition \eqref{eq:effective} of the effective Hamiltonian to determine which splittings of the lowest \(k_0\) levels are compatible with the symmetry.

\begin{corollary}[Symmetry and splitting of the lowest levels]
\label{cor:stable}
Assume the hypotheses of Theorem~\ref{thm:protect} and take \(\varepsilon,L_0\) as in that theorem.
\begin{enumerate}
 \item If \(G=\Z_2\times\Z_2\) and the Ogata index is \(-1\), then \(\mathcal U_L(g_x)\) and \(\mathcal U_L(g_z)\) split \(\ran P_L(\mathcal V)\) into four joint eigenspaces of dimension \(k_0/4\), one for each sign pair \((\pm1,\pm1)\), whose ordered eigenvalues of \(H_L(\mathcal V)\) agree entry by entry up to \(C\E^{-cL}\).
 In particular,
 \begin{equation}
 E_{4j+3}(L,\mathcal V)-E_{4j}(L,\mathcal V)\le C\E^{-cL}
 \qquad (0\le j< k_0/4).
 \label{eq:packets}
 \end{equation}
 \item Both projective representations \(W_\ell,W_r\) on \(\mathcal G_\ell,\mathcal G_r\) are irreducible if and only if there exist \(C,c>0\) such that
 \begin{equation}
 E_{k_0-1}(L,\mathcal V)-E_0(L,\mathcal V)\le C\E^{-cL}
 \label{eq:protected}
 \end{equation}
 for all \(L\ge L_0\) and all \(G\)-invariant \(\mathcal V\) with \(\|\mathcal V\|_{\mu,1}\le\varepsilon\).
 If \(W_i\) is reducible on \(\mathcal G_i\), there exists a \(G\)-invariant interaction \(\mathcal V_i\) on a fixed finite interval at end \(i\) such that, for every sufficiently small \(t>0\),
 \[
  \lim_{L\to\infty}\bigl(E_{k_0-1}(L,t\mathcal V_i)-E_0(L,t\mathcal V_i)\bigr)=t+O(t^2)>0.
 \]
 \item For the spin-one Heisenberg chain, both bounds in \eqref{eq:four} persist for \(H_L(\mathcal V)\) whenever \(\mathcal V\) preserves \(\pi\) rotations about the \(x\)- and \(z\)-axes.
 For the spin-\(S\) Heisenberg chain under the hypotheses of Theorem~\ref{thm:S}, \eqref{eq:protected} holds with \(k_0=(S+1)^2\) for perturbations preserving all spin rotations.
\end{enumerate}
\end{corollary}

For instance, adding \(\sum_{j=1}^L D_j(S_j^z)^2\) with sufficiently small real coefficients \(D_j\) to the spin-one Hamiltonian preserves both \(\pi\) rotations.
The four lowest eigenstates then comprise one state from each \((\pm1,\pm1)\) symmetry sector, with energies agreeing up to \(C\E^{-cL}\).

\subsection{The matrices of local observables on the lowest levels}

Spectral flow identifies \(\ran P_L(\mathcal V)\) unitarily with \(\mathcal G_\ell\otimes\mathcal G_r\).
In these coordinates the matrices of suitable observables at either end differ from operators on the corresponding factor by \(O(\|\mathcal V\|_{\mu,1}+\E^{-cL})\), as we show in \eqref{eq:coarse}.
To obtain exponential accuracy at fixed perturbation strength, we use Gaussian energy filtering.
The resulting estimate \eqref{eq:projectcomm} bounds the commutator of the matrices of two observables on the low-energy subspace in terms of the distance between their supports.
In Section~\ref{sec:separating} we combine this bound with \eqref{eq:coarse} to construct \(Z_L\).

Pick \(0<2d<\min\{\Delta_\ell,\Delta_r\}\le\gamma\).
By \eqref{eq:k-gap} and \eqref{eq:next}, for all large \(L\) the lowest \(k_0\) excitation energies of \(H_L\) lie in \([0,d/8]\) while the next is at least \(2d\).
Extend \(\mathcal V\) by zero outside \(\Lambda_L\) and apply \cite[Corollary~2.6, Eq.~(12)]{LocalDetermination} with cutoff \(2d\) and exponent \(\theta=1/2\).
As we pass from \(H_L\) to \(H_L(s\mathcal V)\) with \(0\le s\le1\), every excitation energy truncated at \(2d\) shifts by at most \(Cs\|\mathcal V\|_{\mu,1}\).
Choosing \(C\varepsilon\le d/8\) keeps a gap of at least \(d\) above the lowest \(k_0\) states along the entire path \(s\in[0,1]\), proving part~1 of Theorem~\ref{thm:protect}.
Writing \(P_s=P_L(s\mathcal V)\) for this spectral projection, we also have
\begin{equation}
 E_{k_0-1}(L,s\mathcal V)-E_0(L,s\mathcal V)\le d/4 .
 \label{eq:narrow}
\end{equation}

\begin{lemma}
\label{lem:filter}
Under the assumptions of Theorem~\ref{thm:protect}, there exist \(C,c>0\) independent of \(L\), \(\mathcal V\), and \(s\in[0,1]\) such that for any \(X,Y\subseteq\Lambda_L\) with \(r=\dist(X,Y)\) and any \(A\in\A_X\), \(B\in\A_Y\),
\begin{align}
 \|P_s A(\1-P_s)B P_s\|&\le C|Y|\E^{-cr}\|A\|\|B\|,\label{eq:outside}\\
 \|[P_s A P_s,P_s B P_s]\|&\le C|Y|\E^{-cr}\|A\|\|B\|.\label{eq:projectcomm}
\end{align}
If \(Y\) is an interval, the factor \(|Y|\) can be omitted.
\end{lemma}

\begin{proof}
Both bounds are trivial if \(X\) or \(Y\) is empty or if \(r=0\), so assume \(1\le r<\infty\) and write \(\tau_t\) for the dynamics generated by \(H=H_L(s\mathcal V)\).
Transitions from \(\ran P_s\) to its orthogonal complement increase energy by at least \(d\), whereas transitions ending in \(\ran P_s\) increase it by at most \(d/4\) by \eqref{eq:narrow}.
We isolate the former by Gaussian energy filtering \cite{Hastings04,HastingsKoma,NachtergaeleSims} on the interval \(J=[d/2,2\|H\|+d]\).
Set
\begin{equation}
 M_J=\int_J M(u)\,\dd u,\qquad
 M(u)=\frac1{2\pi}\int_\R \E^{-t^2/(2r)}\E^{-\I tu}\tau_t(B)\,\dd t .
 \label{eq:gauss}
\end{equation}
On any unit eigenvector \(\psi\in\ran P_s\) with \(H\psi=E\psi\), taking the Fourier transform of the Gaussian yields
\[
 M_J\psi=f_r(H-E)B\psi,\qquad
 M_J^*\psi=f_r(E-H)B^*\psi,\qquad
 f_r(\nu)=\sqrt{\frac r{2\pi}}\int_J\E^{-r(\nu-u)^2/2}\,\dd u .
\]
By \eqref{eq:narrow}, each \(\nu\in\spec(E-H)\) satisfies \(\nu\le d/4\) and hence lies at distance at least \(d/4\) from \(J\).
For these \(\nu\) we have \(f_r(\nu)\le C\E^{-cr}\).
On \(\ran(\1-P_s)\), the spectrum of \(H-E\) lies in \([d,2\|H\|]\).
Every \(\nu\) in this interval is at distance at least \(d/2\) from \(J^c\), so \(1-f_r(\nu)\le C\E^{-cr}\).
Thus \(\|M_J^*\psi\|+\|(\1-P_s)(B-M_J)\psi\|\le C\E^{-cr}\|B\|\).
Expanding an arbitrary unit vector in an orthonormal eigenbasis of \(\ran P_s\) and applying Cauchy--Schwarz (using that \(k_0\) is independent of \(L\)) yields
\begin{equation}
 \|P_sM_J\|+\|(\1-P_s)(B-M_J)P_s\|\le C\E^{-cr}\|B\|.
 \label{eq:filterband}
\end{equation}
In particular, replacing \((\1-P_s)BP_s\) by \(M_JP_s\) and subtracting \(P_sM_JAP_s\) gives
\[
 P_s A(\1-P_s)B P_s=P_s[A,M_J]P_s+O(\E^{-cr}\|A\|\|B\|).
\]

It remains to prove
\begin{equation}
 \|[A,M_J]\|\le C |Y|\E^{-cr}\|A\|\|B\| .
 \label{eq:filterbound}
\end{equation}
For \(0<\nu_0<\mu\), finite range of \(\Phi_0\) and the bound on \(\|\mathcal V\|_{\mu,1}\) imply \(\sum_{Z\ni x,y}\|(\Phi_0+s\mathcal V)(Z)\|\le C\E^{-\nu_0|x-y|}(1+|x-y|)^{-2}\), so the Lieb--Robinson bound \cite[Theorem~3.1]{NSY19} yields, for some \(v>0\) and disjoint \(X,Y\),
\begin{equation}
 \|[A,\tau_t(B)]\|\le C\|A\|\|B\|
 \sum_{x\in X,\,y\in Y}\min\{1,|t|\E^{-\nu_0(|x-y|-v|t|)}\}
 \label{eq:LR}
\end{equation}
(using the trivial commutator bound if any summand reaches one).
For \(|t|\le r/(2v)\), summing first over \(x\) bounds the double sum by \(C|Y|\,|t|\E^{-\nu_0r/2}\), and when \(Y\) is an interval a second geometric sum over \(y\) from either end removes the factor \(|Y|\).
Integrating over \(u\) in \eqref{eq:gauss} and using \(\big|\int_J\E^{-\I tu}\,\dd u\big|\le 2/|t|\), we obtain
\[
 \|[A,M_J]\|\le\frac1\pi\int_\R \E^{-t^2/(2r)}
       \frac{\|[A,\tau_t(B)]\|}{|t|}\,\dd t .
\]
For \(|t|\le r/(2v)\) the factor \(|t|\) cancels the denominator (with the integration length absorbed by reducing the decay rate), while for \(|t|>r/(2v)\) the trivial bound \(\|[A,\tau_t(B)]\|\le2\|A\|\|B\|\) combines with the Gaussian tail.
This proves \eqref{eq:filterbound} uniformly in the length of \(J\), completing the proof of \eqref{eq:outside}.

Since \(A\) and \(B\) have disjoint supports, \(AB=BA\) and
\[
 [P_s A P_s,P_s B P_s]
 =P_s B(\1-P_s)A P_s-P_s A(\1-P_s)B P_s .
\]
We apply \eqref{eq:outside} directly to the second term and to the adjoint of the first with \(A^*,B^*\), proving \eqref{eq:projectcomm}.
\end{proof}

To apply the commutator bound \eqref{eq:projectcomm}, we first represent each matrix on \(\mathcal G_i\) by a physical observable near end \(i\).
More precisely, we choose adjoint-preserving linear maps \(x\mapsto A_i(x)\) from \(\mathcal B(\mathcal G_i)\) into local observables on \(\Gamma_i\) satisfying
\begin{equation}
 p_i\pi_i(A_i(x))p_i=x,\qquad
 A_i(W_i(g)xW_i(g)^*)=\zeta_g(A_i(x)).
 \label{eq:endpreimages}
\end{equation}
By \eqref{eq:span}, choose local self-adjoint preimages for a real basis of the self-adjoint matrices on \(\mathcal G_i\) and extend the map complex-linearly.
All preimages are supported within some fixed number \(w\) of sites of the corresponding end.
To obtain the second identity in \eqref{eq:endpreimages}, average \(x\mapsto\zeta_{g^{-1}}\bigl(A_i(W_i(g)xW_i(g)^*)\bigr)\) over \(G\).
By \eqref{eq:W}, \(W_i(g)xW_i(g)^*=p_i\pi_i(\zeta_g(A_i(x)))p_i\), which is continuous in \(g\) regardless of the choice of phases.
The average preserves the first identity in \eqref{eq:endpreimages}.

Put \(P=P_1\) and \(a_i(x)=P A_i(x)_L P|_{\ran P}\).
The gap of at least \(d\) above \(\ran P_s\) allows us to apply the spectral flow of Bachmann, Michalakis, Nachtergaele, and Sims \cite[Lemma~2.6 and Corollary~2.8]{BMNS12}.
The resulting unitaries \(U(s)\) satisfy \(U(0)=\1\) and \(P_s=U(s)P_0U(s)^*\).
The generator is the integral of \(\tau_t(\sum_Z\mathcal V(Z))\) against an integrable weight \(W_d(t)\) with finite first absolute moment.
For \(A\in\A_X\) we find
\[
 \left\|\frac{\dd}{\dd s}(U(s)^* A U(s))\right\|
 \le\int_\R |W_d(t)|\sum_Z\|[A,\tau_t(\mathcal V(Z))]\|\,\dd t
 \le C |X|\|\mathcal V\|_{\mu,1}\|A\|.
\]
In the sum over \(Z\), terms meeting \(X\) contribute at most \(2|X|\|\mathcal V\|_{\mu,1}\|A\|\).
For the remaining terms, apply \eqref{eq:LR} and use \(\sum_{Z\ni y}\|\mathcal V(Z)\|\le\|\mathcal V\|_{\mu,1}\).
For each \(x\in X\) there are at most \(1+4v|t|\) sites \(y\) within distance \(2v|t|\).
Beyond this distance the geometric sum is bounded by \(C|t|\), so the time integral only requires the first absolute moment of \(W_d\).
Integrating over \(s\in[0,1]\) at fixed \(w\) gives \(\|U(1)^*A_i(x)_L U(1)-A_i(x)_L\|\le C\|\mathcal V\|_{\mu,1}\|x\|\).
For large \(L\), \(Q(d)=p_\ell\otimes p_r\) and \(P_L(d)=P_0\).
With \(V_L\) from Theorem~\ref{thm:product} at \(E=d\), set \(\widetilde V_L=U(1)V_L:\mathcal G_\ell\otimes\mathcal G_r\to\ran P\).
Equations~\eqref{eq:Vlocal} and~\eqref{eq:endpreimages} now give
\begin{equation}
 \begin{aligned}
 &\|\widetilde V_L^*a_\ell(x)\widetilde V_L-x\otimes\1\|
 +\|\widetilde V_L^*a_r(y)\widetilde V_L-\1\otimes y\|\\
 &\hspace{35mm}\le C\bigl(\|\mathcal V\|_{\mu,1}+\E^{-cL}\bigr)(\|x\|+\|y\|).
 \end{aligned}
 \label{eq:coarse}
\end{equation}

\subsection{Separating the two ends}
\label{sec:separating}

The maps \(a_i\) in \eqref{eq:coarse} need not be homomorphisms, and their ranges need not commute.
An arbitrary adjustment of order \(\varepsilon\) could destroy the exponential commutator bound \eqref{eq:projectcomm}.
The following lemma lets us replace each \(a_i\) by a representation while increasing commutators with any given operator \(B\) by at most a constant factor.

\begin{samepage}
\begin{lemma}
\label{lem:align}
For all integers \(p,q\ge1\) there exist \(\eta_0,C>0\) with the following property.
Let \(a:\mathcal B(\C^p)\to\mathcal B(\mathcal P)\) be an adjoint-preserving linear map such that, for some unitary identification \(\mathcal P\simeq\C^p\otimes\C^q\) and some \(0\le\eta\le\eta_0\), \(\|a(x)-x\otimes\1\|\le\eta\|x\|\) for all \(x\).
Then there is a unital \(*\)-homomorphism \(\widehat a:\mathcal B(\C^p)\to\mathcal B(\mathcal P)\) with \(\|\widehat a-a\|\le C\eta\) such that, for every \(B\in\mathcal B(\mathcal P)\),
\begin{equation}
 \sup_{\|x\|\le1}\|[B,\widehat a(x)]\|
 \le C\sup_{\|x\|\le1}\|[B,a(x)]\|.
 \label{eq:matrixcomm}
\end{equation}
Moreover, if \(U\) on \(\C^p\) and \(W\) on \(\mathcal P\) are both unitary or both antiunitary and satisfy \(a(UxU^*)=Wa(x)W^*\) for all \(x\), then \(\widehat a\) satisfies the same covariance relation.
\end{lemma}
\end{samepage}

\begin{proof}
Fix an orthonormal basis \(e_1,\ldots,e_p\) of \(\C^p\) and set \(e_{ij}=|e_i\rangle\langle e_j|\).
On \(\overline{\C^p}\otimes\mathcal P\), the normalized Choi matrix \(C_a=\frac1p\sum_{i,j=1}^p\overline{e_{ij}}\otimes a(e_{ij})\) is self-adjoint (as \(a\) preserves adjoints) and satisfies
\[
 \left\|C_a-\frac1p\sum_{i,j=1}^p\overline{e_{ij}}\otimes e_{ij}\otimes\1\right\|
 \le p\eta .
\]
Since the unperturbed matrix is the orthogonal projection onto \(\C(\sum_i\overline e_i\otimes e_i)\otimes\C^q\), for small \(\eta\) the spectral projection \(F=\1_{[1/2,\infty)}(C_a)\) has rank \(q\) and lies within \(O(\eta)\) of it.
Writing \(F_{ij}\) for the blocks of \(F\), define
\begin{equation}
 R=p\sum_i F_{ii},\qquad \widehat a(e_{ij})=p R^{-1/2}F_{ij}R^{-1/2}.
 \label{eq:units}
\end{equation}
Because the unperturbed diagonal blocks sum to \(\1/p\), we have \(R=\1+O(\eta)\) and thus \(\|\widehat a-a\|\le C\eta\).

To check that \(\widehat a(e_{ij})\) are matrix units, factor \(F=YY^*\) for an isometry \(Y:\C^q\to\overline{\C^p}\otimes\mathcal P\) with rows \(Y_i:\C^q\to\mathcal P\), so \(F_{ij}=Y_iY_j^*\).
Then \(T:\C^p\otimes\C^q\to\mathcal P\) given by \(T(e_i\otimes v)=\sqrt p\,Y_i v\) satisfies \(TT^*=R\), making \(R^{-1/2}T\) a unitary that conjugates \(e_{ij}\otimes\1\) to \(\widehat a(e_{ij})\).

Next, \(\|[\1\otimes B,C_a]\|\le p\sup_{\|x\|\le1}\|[B,a(x)]\|\).
Both \(C_a\) and \(R\) have uniformly bounded resolvents along the circle of radius \(1/2\) centered at \(1\).
Commuting \(\1\otimes B\) through the Riesz contour integral for \(F\) inserts \([\1\otimes B,C_a]\) between two resolvents.
This bounds \(\|[B,F_{ij}]\|\) and hence \(\|[B,R]\|\).
The same contour argument for \(R^{-1/2}\) together with \eqref{eq:units} yields \eqref{eq:matrixcomm}.

Finally, \(C_a=(\mathrm{id}\otimes a)(|\Phi\rangle\langle\Phi|)\) with \(\Phi=p^{-1/2}\sum_i\overline e_i\otimes e_i\) is independent of the orthonormal basis.
If \(a(UxU^*)=Wa(x)W^*\), evaluating \(C_a\) in the basis \((Ue_i)\) shows that \(\overline U\otimes W\) commutes with \(C_a\) and hence with \(F\), so \(W\) commutes with the partial trace \(R/p\).
By \eqref{eq:units}, \(C_{\widehat a}=(\1\otimes R^{-1/2})F(\1\otimes R^{-1/2})\) is also invariant under \(\overline U\otimes W\), and reading off its blocks in the two bases gives \(\widehat a(UxU^*)=W\widehat a(x)W^*\).
This applies equally to antiunitaries, since both conjugations are then conjugate-linear and the spectral-calculus functions are real on the spectra.
\end{proof}

\begin{proof}[Proof of Theorem~\ref{thm:protect}, parts~2 and~3]
By \eqref{eq:coarse}, for sufficiently small \(\varepsilon\) and large \(L_0\) we can apply Lemma~\ref{lem:align} to \(a_\ell\) to obtain a representation \(\widehat a_\ell\).
Project \(a_r\) onto the commutant of \(\widehat a_\ell\) by averaging over the unitary group of \(\mathcal G_\ell\) with normalized Haar measure:
\[
 \overline a_r(y)=\int\widehat a_\ell(u)a_r(y)\widehat a_\ell(u)^*\,\dd u .
\]
Because the supports of \(A_\ell(x)_L\) and \(A_r(y)_L\) are separated by at least \(L-2w+1\), \eqref{eq:matrixcomm} (with \(B=a_r(y)\)) and \eqref{eq:projectcomm} give
\begin{equation}
 \|\overline a_r(y)-a_r(y)\|
 \le\sup_u\|[\widehat a_\ell(u),a_r(y)]\|\le C\E^{-cL}\|y\|.
 \label{eq:almostcomm}
\end{equation}
By \eqref{eq:almostcomm} and \eqref{eq:coarse}, Lemma~\ref{lem:align} applies to \(\overline a_r\) with the tensor factors interchanged.
Taking \(B=\widehat a_\ell(x)\) in \eqref{eq:matrixcomm} shows that every \(\widehat a_r(y)\) commutes with \(\widehat a_\ell(x)\).

By \eqref{eq:endpreimages}, \(a_i(W_i(g)xW_i(g)^*)=\mathcal U_L(g)a_i(x)\mathcal U_L(g)^*\) on \(\ran P\).
Lemma~\ref{lem:align} transfers this covariance to \(\widehat a_\ell\), invariance of Haar measure under conjugation by \(W_\ell(g)\) preserves it for \(\overline a_r\), and the lemma transfers it again to \(\widehat a_r\).
Since \(x\otimes y\mapsto\widehat a_\ell(x)\widehat a_r(y)\) is a unital representation of \(\mathcal B(\mathcal G_\ell\otimes\mathcal G_r)\) on \(\ran P\) and both spaces have dimension \(k_0\), it is implemented by a unitary \(Z_L:\mathcal G_\ell\otimes\mathcal G_r\to\ran P\):
\[
 Z_L^*\widehat a_\ell(x)\widehat a_r(y)Z_L=x\otimes y
 \qquad\bigl(x\in\mathcal B(\mathcal G_\ell),\ y\in\mathcal B(\mathcal G_r)\bigr).
\]
Covariance implies that \(Z_L^*\mathcal U_L(g)Z_L\) and \(W_\ell(g)\otimes W_r(g)\) induce the same conjugation on all of \(\mathcal B(\mathcal G_\ell\otimes\mathcal G_r)\), so their quotient is scalar, proving \eqref{eq:edgeaction}.

Now let \(A\) be supported at distance at least \(r\) from the right endpoint.
Applying \eqref{eq:matrixcomm} to \(\overline a_r\) with \(B=PAP\) and then using \eqref{eq:almostcomm} and \eqref{eq:projectcomm} yields
\[
 \sup_{\|y\|\le1}\|[PAP,\widehat a_r(y)]\|
 \le C\sup_{\|y\|\le1}\|[PAP,a_r(y)]\|+C\E^{-cL}\|A\|
 \le C\E^{-cr}\|A\|,
\]
since \(A_r(y)_L\) sits on the last \(w\) sites, at distance at least \(r-w\) from \(\operatorname{supp}A\) (with \(w\) fixed).
Write \(\mathbb E_i D\) for the average of \(D\in\mathcal B(\mathcal G_\ell\otimes\mathcal G_r)\) over unitary conjugations on factor \(i\).
Since \(Z_L^*\widehat a_r(y)Z_L=\1\otimes y\) and \(\mathbb E_r D=\tfrac1{n_r}\Tr_{\mathcal G_r}(D)\otimes\1\), averaging over unitaries \(y\) proves \eqref{eq:localpert}.
For the opposite end we use \eqref{eq:matrixcomm} directly with \(\widehat a_\ell\).

To construct \(H_i^{\mathrm{eff}}\), set \(D=Z_L^*G_L(\mathcal V)Z_L\) and expand
\[
 D=\mathbb E_r D+\mathbb E_\ell D-\frac{\Tr D}{k_0}\1
       +(\mathrm{id}-\mathbb E_\ell)(\mathrm{id}-\mathbb E_r)D,
\]
noting that \(\mathbb E_\ell\mathbb E_r D=(\Tr D/k_0)\1\).
Because \((\mathrm{id}-\mathbb E_\ell)(\mathrm{id}-\mathbb E_r)\) annihilates scalar matrices, we may evaluate the last term directly on the individual interaction terms of \(H_L(\mathcal V)\).
For any term \(A\) of diameter at most \(L/4\), at least one endpoint lies at distance \(L/3\) or more from its support (for large \(L\)), so \eqref{eq:localpert} bounds the corresponding \((\mathrm{id}-\mathbb E_i)(Z_L^*AZ_L)\) by \(C\E^{-cL}\|A\|\), while the other factor has norm at most \(2\).
The norms of all terms sum to \(O(L)\), and terms of diameter exceeding \(L/4\) contribute at most \(CL\E^{-\mu L/4}\).
It follows that \(\|(\mathrm{id}-\mathbb E_\ell)(\mathrm{id}-\mathbb E_r)D\|\le C\E^{-cL}\).
Writing \(\mathbb E_r D=\widetilde H_\ell\otimes\1\) and \(\mathbb E_\ell D=\1\otimes\widetilde H_r\), \eqref{eq:edgeaction} ensures that each \(\widetilde H_i\) commutes with \(W_i(g)\).
Since \(\min\spec D=0\), the min--max principle gives \(\big|\min\spec\widetilde H_\ell+\min\spec\widetilde H_r-\Tr D/k_0\big|\le C\E^{-cL}\), so setting \(H_i^{\mathrm{eff}}=\widetilde H_i-(\min\spec\widetilde H_i)\1\) yields \eqref{eq:effective}.
\end{proof}

\begin{proof}[Proof of Corollary~\ref{cor:stable}]
For part~1, suppose \(G=\Z_2\times\Z_2\) with index \(-1\), and put \(X_a=W_\ell(a)\otimes\1\) for \(a\in G\).
Each \(X_a\) commutes with \(H_\ell^{\mathrm{eff}}\otimes\1+\1\otimes H_r^{\mathrm{eff}}\).
Defining \(\chi_a(g)\in\{1,-1\}\) by \(W_\ell(g)W_\ell(a)W_\ell(g)^*=\chi_a(g)W_\ell(a)\), \eqref{eq:edgeaction} shows that conjugation by \(Z_L^*\mathcal U_L(g)Z_L\) sends \(X_a\) to \(\chi_a(g)X_a\).
Because \(W_\ell(g_x)\) and \(W_\ell(g_z)\) anticommute by \eqref{eq:index}, the four \(\chi_a\) exhaust the characters of \(G\), so \(X_a\) maps the \(\chi\)-sector unitarily onto the \((\chi_a\chi)\)-sector.
All four sectors thus have dimension \(k_0/4\) and carry unitarily equivalent restrictions of \(H_\ell^{\mathrm{eff}}\otimes\1+\1\otimes H_r^{\mathrm{eff}}\).
Applying the min--max principle in each sector proves the entrywise comparison, and on the full space every eigenvalue of the tensor sum has multiplicity divisible by four, yielding \eqref{eq:packets}.

For part~2, if both \(W_i\) are irreducible then Schur's lemma forces each \(H_i^{\mathrm{eff}}\) to be scalar and hence zero, giving \eqref{eq:protected}.
Conversely, suppose \(W_\ell\) is reducible on \(\mathcal G_\ell\).
Let \(F\) project orthogonally onto a nonzero proper invariant subspace and take \(A=A_\ell(F)\) from \eqref{eq:endpreimages}.
Define \(\mathcal V_\ell\) by the single term \(-A\) at the left end.
By Lemma~\ref{lem:firstorder} with \(a=0,d=\Delta_\ell\), the matrix of \(K_\ell-t\pi_\ell(A)\) on its lowest \(n_\ell\) states is \(-tF+O(t^2)\).
The difference between the largest and smallest of these energies is \(t+O(t^2)\), and the rest of the spectrum lies above \(\Delta_\ell/2\) for small \(t>0\).
After subtracting the new ground energy we have exactly \(n_\ell\) left excitation energies below \(\tfrac12\min\{\Delta_\ell,\Delta_r\}\).
Each occurs \(n_r\) times in the list for the two independent halves, accounting for the lowest \(k_0\) entries.
By \eqref{eq:uniformB} the limiting open-chain splitting is \(t+O(t^2)>0\), although \(\|t\mathcal V_\ell\|_{\mu,1}\to0\) as \(t\searrow0\).
The same argument applies at the right end.

Finally, for part~3, the spin-one Heisenberg chain has \(k_0=4\) (Theorem~\ref{thm:S}) and Ogata index \(-1\) (Section~\ref{sec:index}), so \eqref{eq:packets} and Theorem~\ref{thm:protect}(1) yield both bounds in \eqref{eq:four}.
Under full rotation symmetry, Theorem~\ref{thm:S} gives an irreducible spin \(S/2\) at each end, so part~2 applies for every positive integer \(S\).
\end{proof}

The next proposition quantifies how little the splittings among the lowest \(k_0\) levels depend on the perturbation deep in the interior.

\begin{proposition}
\label{prop:interior-splitting}
Assume the bulk hypotheses of Section~\ref{sec:setup}, fix endpoints modulo \(m\), and let \(\mu>0\).
There exist \(\varepsilon,C,c>0\) and \(L_0\) such that for every \(L\ge L_0\), every integer \(0\le w\le L/2\), and all perturbations \(\mathcal V,\mathcal W\) (without symmetry assumptions) satisfying \(\|\mathcal V\|_{\mu,1},\|\mathcal W\|_{\mu,1}\le\varepsilon\) and \(\mathcal V(Z)=\mathcal W(Z)\) whenever \(Z\) meets the first or last \(w\) sites, we have
\begin{equation}
 \big|\big(E_j(L,\mathcal V)-E_i(L,\mathcal V)\big)
     -\big(E_j(L,\mathcal W)-E_i(L,\mathcal W)\big)\big|
 \le C\|\mathcal V-\mathcal W\|_{\mu,1}\E^{-cw}
 \label{eq:endprotection}
\end{equation}
for all \(0\le i<j<k_0\).
\end{proposition}

\begin{proof}
Interpolate linearly from \(\mathcal W\) to \(\mathcal V\) as in \cite[proof of Corollary~2.6]{LocalDetermination}, taking \(\varepsilon,L_0\) from Theorem~\ref{thm:protect} for the trivial group.
Because the interaction norm stays at most \(\varepsilon\) along the segment, the gap above the lowest \(k_0\) levels is uniform and the ordered eigenvalues are piecewise analytic by Rellich's theorem.
On each smooth piece, the Hellmann--Feynman formula expresses their derivatives as expectations of \(\sum_Z(\mathcal V(Z)-\mathcal W(Z))\) in the corresponding eigenvectors.
Since each \(Z\) lies at distance \(\dist(Z,\Lambda_L^c)-1\) from the nearer endpoint, \eqref{eq:scalar} bounds the difference between the derivatives of any two of these levels by
\[
 C\sum_{Z\subseteq\Lambda_L}\E^{-c\dist(Z,\Lambda_L^c)}\|\mathcal V(Z)-\mathcal W(Z)\|
 \le C'\|\mathcal V-\mathcal W\|_{\mu,1}\E^{-cw},
\]
obtained by assigning each nonzero difference to a site in \(Z\) nearest to \(\Lambda_L^c\): only distances strictly greater than \(w\) contribute, at most two sites lie at each distance, and the norms assigned to any site sum to at most \(\|\mathcal V-\mathcal W\|_{\mu,1}\).
Integrating along the segment proves \eqref{eq:endprotection}.
\end{proof}

At \(w=0\), \eqref{eq:endprotection} controls the splittings uniformly in \(L\) even when \(\mathcal V\) and \(\mathcal W\) differ everywhere.
For \(w>0\), suppose every term of a weak perturbation \(\mathcal V\) meeting the first or last \(w\) sites is \(G\)-invariant.
Its \(G\)-average \(\mathcal W\) agrees with \(\mathcal V\) on those terms and satisfies \(\|\mathcal W\|_{\mu,1}\le\|\mathcal V\|_{\mu,1}\).
By \eqref{eq:endprotection}, the bound \eqref{eq:packets} or \eqref{eq:protected} for \(\mathcal W\) carries over to \(\mathcal V\) with an additional error \(C\|\mathcal V\|_{\mu,1}\E^{-cw}\).

\subsection{Protection by time reversal}

We now prove that time reversal alone protects the four low-lying states of the spin-one chain, as predicted in \cite{PBTO12}.
Even when the on-site time reversal squares to \(\1\), the antiunitary implementing it on a half-chain squares to either \(+\1\) or \(-\1\), a sign defining Ogata's time reversal index \cite[Theorem~2.2 and Definition~2.3]{OgataTR}.
For index \(-1\) the lowest \(k_0\) levels again occur in groups of four up to exponentially small splittings.

Let \(\Theta_j\) be on-site antiunitaries of period \(m\) with \(\Theta_j^2=\1\), let \(\vartheta\) denote conjugation by \(\bigotimes_{j\in X}\Theta_j\) on \(\A_X\), and assume \(\vartheta(\Phi_0(Z))=\Phi_0(Z)\) for every term.
Taking \(b=a-1\) in \eqref{eq:split}, uniqueness gives \(\omega_0(\vartheta(A))=\overline{\omega_0(A)}\), so \(\Theta\pi_{\omega_0}(A)\Omega_{\omega_0}=\pi_{\omega_0}(\vartheta(A))\Omega_{\omega_0}\) defines an antiunitary \(\Theta\) with \(\Theta^2=\1\).
Let \(C_i\) denote complex conjugation in an orthonormal basis of \(\mathcal H_i\).
Conjugation by the unitary \(\Theta(C_\ell\otimes C_r)\) preserves both \(\mathcal B(\mathcal H_\ell)\otimes\1\) and \(\1\otimes\mathcal B(\mathcal H_r)\).
As in the derivation of \eqref{eq:W}, we obtain \(\Theta(C_\ell\otimes C_r)=Y_\ell\otimes Y_r\) for unitaries \(Y_i\).
Thus \(\Theta=\Theta_\ell^\partial\otimes\Theta_r^\partial\) with antiunitaries \(\Theta_i^\partial=Y_iC_i\) satisfying
\[
 \Theta_i^\partial\pi_i(A)(\Theta_i^\partial)^{-1}=\pi_i(\vartheta(A))
 \qquad(A\in\A_{\Gamma_i}).
\]
By irreducibility, \((\Theta_i^\partial)^2\) is scalar and real (as \(\Theta_i^\partial\) commutes with its square), and the two signs agree because \(\Theta^2=\1\).
Shifting the cut past site \(j\) tensors one factor with \(\Theta_j\), leaving the sign unchanged.
Since time reversal reverses time in the Heisenberg dynamics, \(\Theta_i^\partial\) commutes with \(K_i\) up to an additive constant, which vanishes by \(\min\spec K_i=0\).

\begin{samepage}
\begin{corollary}
\label{cor:TR}
Let \(\Phi_0\) satisfy the bulk hypotheses of Section~\ref{sec:setup} and be time-reversal invariant as above, fix endpoints modulo the common period \(m\), and let \(\mu>0\).
\begin{enumerate}
 \item Theorem~\ref{thm:protect} holds with time reversal in place of \(G\), requiring \(\vartheta(\mathcal V(Z))=\mathcal V(Z)\) for every \(Z\).
 In part~2, \eqref{eq:edgeaction} is replaced by
 \[
  Z_L^*\Bigl(\bigotimes_{j\in\Lambda_L}\Theta_j\Bigr)Z_L
  =\lambda_L\bigl(\Theta_\ell^\partial|_{\mathcal G_\ell}\otimes
                   \Theta_r^\partial|_{\mathcal G_r}\bigr),\qquad |\lambda_L|=1,
 \]
 and each \(H_i^{\mathrm{eff}}\) in \eqref{eq:effective} commutes with \(\Theta_i^\partial|_{\mathcal G_i}\).
 \item If the time reversal index is \(-1\), then \(4\mid k_0\) and the lowest \(k_0\) energies satisfy \eqref{eq:packets}.
 \item For the spin-\(S\) Heisenberg chains of Theorem~\ref{thm:S}, the index of standard spin time reversal is \((-1)^S\).
 For \(S=1\), both bounds in \eqref{eq:four} persist under every sufficiently weak time-reversal-invariant perturbation.
\end{enumerate}
\end{corollary}
\end{samepage}

\begin{proof}
Starting from maps \(A_i\) obeying the first identity in \eqref{eq:endpreimages}, replace \(A_i(x)\) by
\[
 \tfrac12\Bigl(A_i(x)+\vartheta^{-1}\bigl(A_i(\Theta_i^\partial x(\Theta_i^\partial)^{-1})\bigr)\Bigr).
\]
The second term is complex-linear in \(x\) because it contains two conjugate-linear maps.
Since \(\Theta_i^\partial\) implements \(\vartheta\) and leaves \(\mathcal G_i\) invariant, the average still satisfies \(p_i\pi_i(A_i(x))p_i=x\) and now intertwines the two involutions.
The spectral flow enters only through \eqref{eq:coarse}, so it need not commute with time reversal.
Lemma~\ref{lem:align} applies to antiunitaries, and antiunitary conjugation preserves Haar measure on the unitary group.
We thus obtain a unitary \(Z_L\) satisfying \eqref{eq:localpert} and intertwining the two antiunitaries up to a phase.
Taking normalized partial traces as in the proof of Theorem~\ref{thm:protect} gives the effective Hamiltonians in \eqref{eq:effective}, each commuting with \(\Theta_i^\partial|_{\mathcal G_i}\).
When the index is \(-1\), Kramers degeneracy makes every eigenspace of \(H_i^{\mathrm{eff}}\) even dimensional, so the eigenvalues of the tensor sum in \eqref{eq:effective} have multiplicities divisible by four and the min--max principle gives \eqref{eq:packets}.

For the spin-\(S\) Heisenberg chain, \(\Theta_j=\E^{-\I\pi S_j^y}\mathcal C_j\) (with \(\mathcal C_j\) complex conjugation in the \(S_j^z\) basis) reverses all three spin components, so \(\Theta_i^\partial\) sends \(\mathbf J_i\) to \(-\mathbf J_i\).
By Theorem~\ref{thm:S} and irreducibility, its restriction to \(\mathcal G_i\) agrees up to phase with spin-\(S/2\) time reversal, yielding index \((-1)^S\).
For \(S=1\) we have \(k_0=4\), so \eqref{eq:packets} and Theorem~\ref{thm:protect}(1) establish \eqref{eq:four}.
\end{proof}

When a weak perturbation \(\mathcal V\) preserves time reversal only on terms meeting the first or last \(w\) sites, applying \eqref{eq:endprotection} with \(\mathcal W=(\mathcal V+\vartheta(\mathcal V))/2\) again yields \eqref{eq:packets} for index \(-1\) up to an additional error \(C\|\mathcal V\|_{\mu,1}\E^{-cw}\).

\subsection{A topological phase transition in the spin-one chain}
\label{sec:transition}

We now allow arbitrarily large on-site anisotropy and alternating exchange couplings, considering the spin-one chain
\begin{equation}
 H(D,\delta)=\sum_{j\in\Z}\bigl(1+(-1)^j\delta\bigr)\,\mathbf S_j\cdot\mathbf S_{j+1}
             +D\sum_{j\in\Z}(S_j^z)^2,
 \qquad D\ge0,\quad 0\le\delta\le1,
 \label{eq:dimerchain}
\end{equation}
which preserves the group \(G=\Z_2\times\Z_2\) of \(\pi\) rotations about the \(x\)- and \(z\)-axes.
Chen, Hida, and Sanctuary mapped its phase diagram numerically \cite{CHS}.
For the linear interpolation between the Heisenberg chain and \(\sum_j(S_j^z)^2\), Tasaki \cite[Corollary~5]{Tasaki24} established a phase transition under a boundary-field gap hypothesis (now proved in Theorem~\ref{thm:fields}), with alternatives including spontaneous inversion-symmetry breaking and discontinuity of local expectations.
Following an argument communicated by Hal Tasaki, we compare the Ogata index near the Heisenberg point with its value at large \(D\) or \(\delta\) close to one.
Along any continuous path of \(G\)-invariant periodic finite-range interactions connecting these two regions (not restricted to \eqref{eq:dimerchain}, and with no assumption of a uniform gap or ground-state continuity), either the bulk gap closes or the ground state ceases to be unique.

\begin{figure}[!htbp]
\centering
\begin{tikzpicture}[lattice diagram,x=8cm,y=3.65cm]
 \fill[latticegreen!19] (0,0)--(1,0)--(.82,.18)--(0,.18)--cycle;
 \fill[latticeorange!28] (0,1)--(0,.59)--(.205,.795)--cycle;
 \draw[black!65] (0,0)--(1,0)--(0,1)--cycle;
 \draw[densely dashed,latticegreen] (0,.18)--(.82,.18);
 \draw[densely dashed,latticeorange] (0,.59)--(.205,.795);
 \node at (.082,.795) {(a) \(-1\)};
 \node at (.40,.088) {(b) \(+1\)};
 \node[above right=1pt] at (.51,.49) {\(\delta=0\)};
 \node[left=3pt] at (0,.4) {\(D=0\)};
 \node[below=2pt] at (.43,0) {\(u=0\)\quad independent dimers};
 \foreach \x/\y in {0/1,0/0}{\fill (\x,\y) circle[radius=1.6pt];}
 \draw[fill=white] (1,0) circle[radius=1.7pt];
 \node[right=5pt,align=left] at (0,1.05) {Heisenberg chain \((t,u)=(0,1)\)};
 \node[below left=2pt] at (0,0) {\((0,0)\)};
 \node[right=4pt,align=left] at (1,0) {\((1,0)\)\\\(D\to\infty\)};
\end{tikzpicture}
\caption{The two regions of Corollary~\ref{cor:transition} in the \((t,u)\) plane, with their Ogata indices.
Region \textup{(a)} is given by \(u-t>(1-\varepsilon)/(1+\varepsilon)\) and region \textup{(b)} by \(u<\eta\).
The widths of the two regions are schematic.}
\label{fig:phases}
\end{figure}
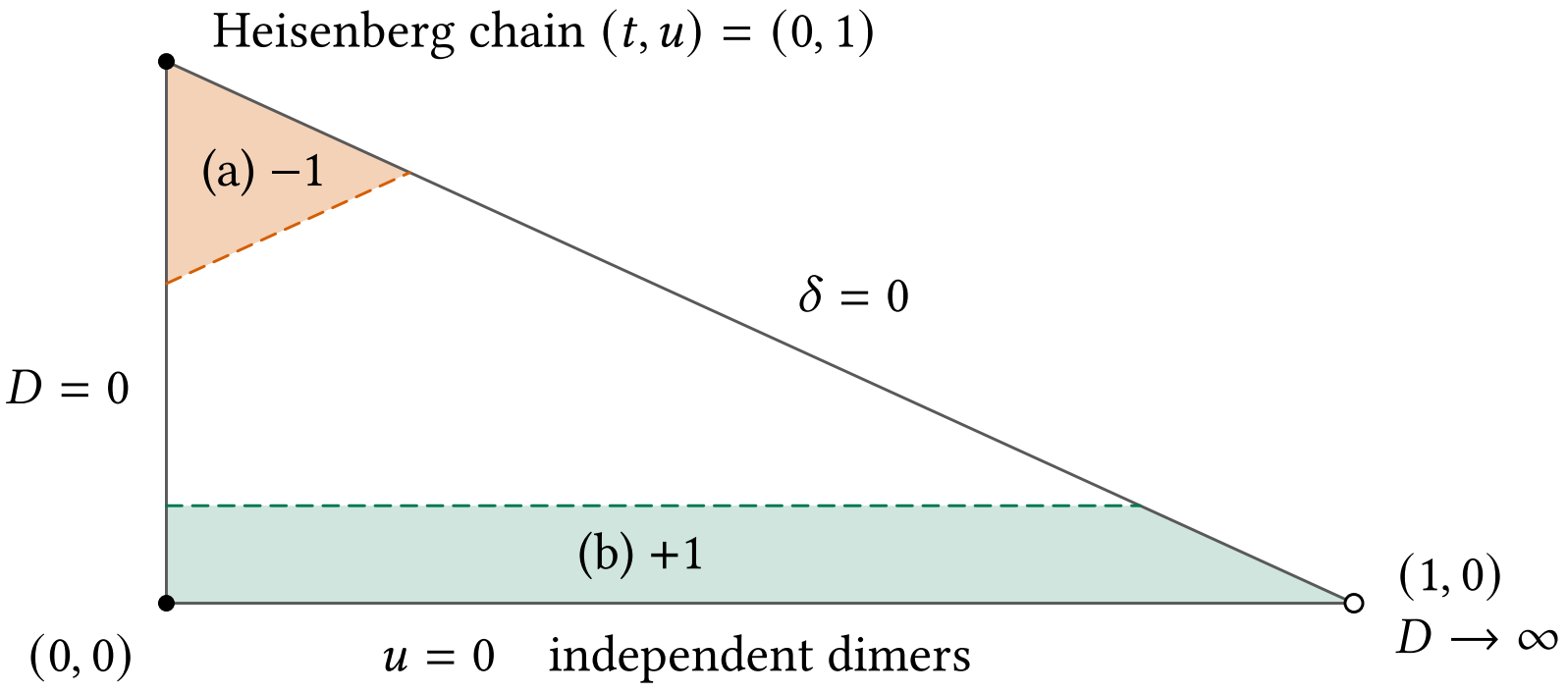

To see both large \(D\) and strong dimerization in a single compact picture, divide \(H(D,\delta)\) by \(1+\delta+D\) and set
\[
 t=\frac{D}{1+\delta+D},\qquad u=\frac{1-\delta}{1+\delta+D}.
\]
The on-site term then has coefficient \(t\), while the exchange couplings are \(J=1-t\) inside each dimer \(\{2j,2j+1\}\) and \(u\) between neighboring dimers.
In the triangle \(t,u\ge0\), \(t+u\le1\) (Figure~\ref{fig:phases}), the vertex \((0,1)\) is the Heisenberg chain, and the entire bottom edge \(u=0\) (including the \(D\to\infty\) limit \((1,0)\)) consists of decoupled dimers.

At \(D=0,\delta=1\) (independent dimers), the open-chain ground state degeneracy depends on the cut: for even \(L\), \([0,L-1]\) has a unique product-of-singlets ground state, whereas \([1,L]\) leaves sites \(1\) and \(L\) free, yielding a nine-dimensional ground space.
Adding \(h((S_1^z)^2+(S_L^z)^2)\) with any \(h>0\) preserves both \(\pi\) rotations and selects a unique ground state.
Minimizing over separate symmetric boundary terms as in \eqref{eq:weakminimum} eliminates this cut dependence.

The Ogata index is locally constant by symmetric spectral flow \cite[proof of part~6 of Corollary~2.4]{LocalDetermination}.
Here we give a direct proof using the lowest levels of open chains.
For index \(-1\), \eqref{eq:packets} keeps the lowest four levels exponentially close under weak invariant perturbations, whereas for index \(+1\), Proposition~\ref{prop:minimum} and \eqref{eq:k-gap} allow arbitrarily weak symmetric boundary terms to open a uniform gap above a simple ground state.

\begin{samepage}
\begin{lemma}
\label{lem:index-stability}
Fix a periodic on-site action of \(G=\Z_2\times\Z_2\) as in Section~\ref{sec:index}, and let \(\Phi\) be a periodic \(G\)-invariant finite-range interaction on \(\Z\) with a unique gapped ground state.
For every \(\mu>0\), there is a neighborhood of \(\Phi\) in \(\|\cdot\|_{\mu,1}\) in which every periodic \(G\)-invariant finite-range interaction has a unique gapped ground state with the same Ogata index.
\end{lemma}
\end{samepage}

\begin{proof}
The unique ground state \(\omega\) of \(\Phi\) is pure (so \(\pi_\omega\) is irreducible) and every unit vector in \(\ker K_\omega\) represents \(\omega\), giving \(\ker K_\omega=\C\Omega_\omega\).
By \cite[part~1 of Theorem~2.2]{LocalDetermination}, every sufficiently close periodic \(G\)-invariant finite-range interaction \(\Phi'\) also has a unique gapped ground state.
We compare them on \([1,L]\) with \(L\) a multiple of the periods of \(\Phi\), \(\Phi'\), and the symmetry, noting that the constants in Theorem~\ref{thm:protect} for perturbations of \(\Phi\) do not depend on the period of \(\Phi'\).

For an interaction of index \(+1\), we can choose separate invariant boundary operators \(B_\ell,B_r\) with \(k_0(B_\ell,B_r)=1\) by \eqref{eq:weakminimum} in Proposition~\ref{prop:minimum}.
Since their norms can be made arbitrarily small at fixed support, the same holds for the norm \(\|\mathcal W\|_{\mu,1}\) of the corresponding interaction.
For any fixed such choice, Theorem~\ref{thm:boundary} and \eqref{eq:k-gap} give a uniform gap above a simple ground state for large \(L\).

If \(\Phi\) has index \(-1\), then \eqref{eq:packets} keeps the lowest four levels exponentially close for every sufficiently weak invariant perturbation of \(\Phi\).
This includes \((\Phi'-\Phi)|_{[1,L]}+\mathcal W\) for sufficiently small \(\mathcal W\), so \(\Phi'\) cannot have index \(+1\).

Suppose conversely that \(\Phi\) has index \(+1\).
If \(k_0=1\) for \(\Phi\) with free ends, Theorem~\ref{thm:protect}(1) directly gives a uniform gap above a simple ground state for \(\Phi'\) with free ends.
If \(k_0>1\), fix \(\mathcal W\) for \(\Phi\) as above with \(\|\mathcal W\|_{\mu,1}\le\varepsilon/2\) (where \(\varepsilon\) is the threshold of Proposition~\ref{prop:interior-splitting}) and let \(d_{\mathcal W}>0\) be the resulting uniform gap.
Whenever \(\|\Phi'-\Phi\|_{\mu,1}\le\varepsilon/2\), applying \eqref{eq:endprotection} with \(i=0,j=1,w=0\) and \(\mathcal V=\mathcal W+(\Phi'-\Phi)|_{[1,L]}\) shows that \(\Phi'\) with the same boundary operators has gap at least \(d_{\mathcal W}-C\|\Phi'-\Phi\|_{\mu,1}\), which stays positive on a neighborhood of \(\Phi\).
In either case, index \(-1\) for \(\Phi'\) is ruled out by Corollary~\ref{cor:fourfold}(2) at \(e=0\).
\end{proof}

\begin{corollary}[Two phases of the spin-one chain]
\label{cor:transition}
Consider \eqref{eq:dimerchain} with \(D\ge0\), \(0\le\delta\le1\), and the group \(G=\Z_2\times\Z_2\) generated by the two \(\pi\) rotations.
There exist \(\varepsilon,\eta>0\) such that the following hold on the two regions
\begin{equation}
 \textup{(a)}\quad D+\delta<\varepsilon,\qquad\qquad
 \textup{(b)}\quad u=\frac{1-\delta}{1+\delta+D}<\eta
 \label{eq:regions}
\end{equation}
(in particular, \textup{(b)} contains all sufficiently large \(D\) uniformly in \(\delta\), and all \(\delta\) sufficiently close to \(1\) uniformly in \(D\)):
\begin{enumerate}
 \item In both regions the infinite chain has a unique gapped ground state, with Ogata index \(-1\) in \textup{(a)} and \(+1\) in \textup{(b)}.
 \item Let \(s\mapsto\Phi_s\) (\(0\le s\le1\)) be a path of \(G\)-invariant periodic finite-range interactions on \(\Z\) joining a point in \textup{(a)} to a point in \textup{(b)}.
 Assume continuity in \(\|\cdot\|_{\mu,1}\) for some \(\mu>0\).
 Then for some \(s\in(0,1)\) the infinite chain has either more than one ground state or a unique ground state with zero GNS gap.
 \item Let \(E_0(L)\le E_1(L)\le\cdots\) be the eigenvalues of \eqref{eq:dimerchain} restricted to \([0,L-1]\) with free ends.
 There exist \(c,C,d>0\) and \(L_0\) such that for every \((D,\delta)\) in either region and every even \(L\ge L_0\),
 \[
 \begin{aligned}
  \textup{in (a)}\qquad & E_3(L)-E_0(L)\le C\E^{-cL},\qquad E_4(L)-E_3(L)\ge d,\\
  \textup{in (b)}\qquad & E_1(L)-E_0(L)\ge d .
 \end{aligned}
 \]
 \item For any choice of endpoints modulo \(2\), the minimum of \(k_0(B_\ell,B_r)\) over separate \(G\)-invariant self-adjoint boundary operators of finite support is four in \textup{(a)} and one in \textup{(b)}, and arbitrarily weak boundary terms suffice to attain either minimum.
\end{enumerate}
\end{corollary}

\begin{proof}
At the Heisenberg point \((D,\delta)=(0,0)\), each end carries spin \(\tfrac12\) and the Ogata index is \(-1\) (Section~\ref{sec:index}).
For fixed \(\mu>0\), the perturbation from the Heisenberg chain in \eqref{eq:dimerchain} has \(\|\cdot\|_{\mu,1}\)-norm at most \(C(D+\delta)\).
By Lemma~\ref{lem:index-stability}, for small enough \(\varepsilon\) the bulk ground state is unique, gapped and of index \(-1\) throughout \textup{(a)}.
Corollary~\ref{cor:stable}(3) gives the open-chain bounds there.

Next consider the decoupled-dimer edge \(u=0\) of Figure~\ref{fig:phases}, where \(J=1-t\).
For the dimer Hamiltonian \(J\mathbf S_0\cdot\mathbf S_1+t((S_0^z)^2+(S_1^z)^2)\), the block in the basis \(\lvert 0,0\rangle\), \((\lvert 1,-1\rangle+\lvert-1,1\rangle)/\sqrt2\) is
\[
 \begin{pmatrix}0&\sqrt2 J\\ \sqrt2 J&2t-J\end{pmatrix}.
\]
The antisymmetric state has energy \(2t-J\) and the fully polarized states have energy \(2t+J\).
The two sectors of magnetization \(+1\) and \(-1\) each have eigenvalues \(t\pm J\).
The lower eigenvalue of the \(2\times2\) block lies strictly below the next energy \(t-J\), with gap
\[
 \frac{\sqrt{(2t-J)^2+8J^2}-J}{2}>0\qquad(0\le t\le1).
\]
At \(u=0\) the unique bulk ground state is a product of dimer ground states with Ogata index \(+1\) across cuts between dimers.
Both the infinite chain and every even interval \([0,L-1]\) of complete dimers have the single-dimer gap.
By Lemma~\ref{lem:index-stability}, the normalized interaction has a unique gapped bulk ground state of index \(+1\) near each \((t,0)\).
Since \(k_0=1\) for complete dimers, we can shrink this neighborhood and apply Theorem~\ref{thm:protect}(1) to obtain a uniform gap on \([0,L-1]\) for all large even \(L\).
Finitely many such neighborhoods cover \([0,1]\times\{0\}\) and hence a strip \(0\le u<\eta\) in the triangle.
Taking the smallest gap bound and the largest length threshold gives \(d>0\) and \(L_0\) valid throughout this strip.
Multiplication by \(1+\delta+D\ge1\) preserves the lower bound \(d\) in \textup{(b)}.

Part~2 now follows immediately from Lemma~\ref{lem:index-stability}: if every \(\Phi_s\) had a unique gapped ground state, continuity in \(\|\cdot\|_{\mu,1}\) would force the Ogata index to be locally constant, contradicting the opposite signs at \(s=0\) and \(s=1\).
Finally, part~4 follows directly from \eqref{eq:minimum} and \eqref{eq:weakminimum}.
\end{proof}

\section{Local recovery and entanglement between the ends}
\label{sec:entanglement}

Fix \(0<E<\gamma\) outside \(\spec K_\partial\) and take \(V_L\) from Theorem~\ref{thm:product}(3), which associates to each low-energy density matrix \(\rho_L\) on \(\ran P_L(E)\) the half-chain density matrix \(D=V_L^*\rho_L V_L\) on \(\ran Q(E)\).
Computing \(V_L^*\rho_L V_L\) requires access to the full chain.
We show that separate quantum channels acting on the first and last \(w\) sites (\(3w\le L\)) recover \(D\) up to an error exponentially small in \(w\).
To the same accuracy, \(D\) accounts for the entire mutual information between the two intervals.
Section~\ref{sec:weakMI} extends both statements to the lowest \(k_0\) states of a weakly perturbed chain.
In Section~\ref{sec:operations} we use local recovery to implement a unitary on one edge spin by acting near that end.

\subsection{Recovery and mutual information for the unperturbed chain}
\label{sec:recover}

We use a principle of approximate quantum error correction \cite{BO10}.
If a subsystem carries almost no information about the encoded state, one can recover that state from the complementary subsystem.

Let \(\mathcal E_i=\ran\1_{[0,E]}(K_i)\) (\(i=\ell,r\)), which is finite dimensional by Theorem~\ref{thm:product}, and let \(X_\ell,X_r\) denote the first and last \(w\) sites of \(\Lambda_L\), identified with the corresponding intervals on \(\Gamma_\ell,\Gamma_r\).
By \eqref{eq:tails}, the restrictions of any two states on \(\mathcal E_i\) to the sites outside \(X_i\) differ in norm by at most \(C\E^{-cw}\).
Applying this estimate on each half-chain separately will let us recover the state on \(\mathcal E_i\) from \(X_i\) while preserving its correlations with the other half-chain.

Since \(\ran Q(E)\subseteq\mathcal E_\ell\otimes\mathcal E_r\), we extend \(D\) by zero to \(\mathcal E_\ell\otimes\mathcal E_r\).
The inclusion is strict if some pairs of excitation energies sum to more than \(E\).
Reduced density matrices are indicated by subscripts, von Neumann entropies \(S_{\mathrm{vN}}\) use natural logarithms, and the mutual information is \(I_\rho(X:Y)=S_{\mathrm{vN}}(\rho_X)+S_{\mathrm{vN}}(\rho_Y)-S_{\mathrm{vN}}(\rho_{XY})\).

\begin{proposition}[Local recovery and mutual information]
\label{prop:recover}
Assume the hypotheses of Theorem~\ref{thm:product}, fix \(0<E<\gamma\) outside \(\spec K_\partial\), and choose \(V_L\) as in Theorem~\ref{thm:product}(3).
There exist \(C,c>0\) and \(L_0\) such that for every integer \(w\ge1\) one can find isometries
\[
 T_i:\mathcal H_{X_i}\longrightarrow\mathcal E_i\otimes\mathcal M_i,
 \qquad \dim\mathcal M_i=\dim\mathcal H_{X_i}\quad (i=\ell,r),
\]
and density matrices \(\tau_i\) on \(\mathcal M_i\) with the following property: setting \(T=T_\ell\otimes T_r\) (with output factors ordered as \(\mathcal E_\ell,\mathcal E_r,\mathcal M_\ell,\mathcal M_r\)), for every \(L\ge\max\{L_0,3w\}\) and every density matrix \(D\) on \(\ran Q(E)\), the state \(\rho_L=V_L D V_L^*\) satisfies
\begin{align}
 \|T\,(\rho_L)_{X_\ell X_r}T^*-D\otimes\tau_\ell\otimes\tau_r\|_1
    &\le C\E^{-cw},\label{eq:recover}\\
 |I_{\rho_L}(X_\ell:X_r)-I_D(\mathcal E_\ell:\mathcal E_r)|
    &\le C\E^{-cw}.\label{eq:mutual}
\end{align}
\end{proposition}

After applying \(T_\ell\otimes T_r\), we can trace out \(\mathcal M_\ell\otimes\mathcal M_r\) to recover \(D\) within \(C\E^{-cw}\) in trace norm.

\begin{proof}
Work first on a single half-chain, factoring \(\mathcal H_i=\mathcal H_{X_i}\otimes\mathcal T_i\) so that \(\pi_i(\A_{X_i})=\mathcal B(\mathcal H_{X_i})\otimes\1\).
By irreducibility, the algebra of \(\Gamma_i\setminus X_i\) is weakly dense in \(\1\otimes\mathcal B(\mathcal T_i)\).
Choose an orthonormal basis \(u_1,\ldots,u_d\) of \(\mathcal E_i\) and put \(\nu_i=\Tr_{X_i}|u_1\rangle\langle u_1|\).
For every contraction \(A\) supported outside \(X_i\), \eqref{eq:tails} bounds both \(|\langle u_q,\pi_i(A)u_p\rangle-\delta_{pq}\omega_0(A)|\) and \(|\langle u_1,\pi_i(A)u_1\rangle-\omega_0(A)|\) by \(C\E^{-cw}\), so
\[
 \big|\langle u_q,\pi_i(A)u_p\rangle-\delta_{pq}\langle u_1,\pi_i(A)u_1\rangle\big|
 \le 2C\E^{-cw}.
\]
By Kaplansky's density theorem this extends to \(\1\otimes B\) for every contraction \(B\in\mathcal B(\mathcal T_i)\), and trace norm duality yields
\begin{equation}
 \big\|\Tr_{X_i}|u_p\rangle\langle u_q|-\delta_{pq}\nu_i\big\|_1
       \le C\E^{-cw}.
 \label{eq:tailoff}
\end{equation}

To obtain a single isometry working simultaneously on all superpositions in \(\mathcal E_i\), introduce a \(d\)-dimensional reference system with orthonormal basis \(|1\rangle,\ldots,|d\rangle\) and consider \(d^{-1/2}\sum_p u_p\otimes|p\rangle\).
Tracing out \(X_i\) and applying \eqref{eq:tailoff} to each of the \(d^2\) terms shows that its marginal on \(\mathcal T_i\otimes\C^d\) lies within \(C\E^{-cw}\) in trace norm of \(\nu_i\otimes\1/d\).
Since \(\operatorname{rank}\nu_i\le\dim\mathcal H_{X_i}\), we can pick a purification \(\psi_i\in\mathcal M_i\otimes\mathcal T_i\) of \(\nu_i\) with \(\dim\mathcal M_i=\dim\mathcal H_{X_i}\), so that \(d^{-1/2}\sum_p u_p\otimes\psi_i\otimes|p\rangle\) (with the first factor an abstract copy of \(\mathcal E_i\)) purifies \(\nu_i\otimes\1/d\).
Both marginals have finite rank and \(\dim(\mathcal E_i\otimes\mathcal M_i)\ge\dim\mathcal H_{X_i}\), so Uhlmann's theorem (as in Lemma~\ref{lem:connect}) produces an isometry \(T_i:\mathcal H_{X_i}\to\mathcal E_i\otimes\mathcal M_i\) bringing the two purifications within \(C\E^{-cw}\) in norm (after decreasing \(c\)).
Comparing the coefficients of each \(|p\rangle\) and using that \(d\) is fixed, we obtain
\begin{equation}
 \|(T_i\otimes\1)u-u\otimes\psi_i\|\le C\E^{-cw}\|u\|
 \qquad(u\in\mathcal E_i).
 \label{eq:onefactor}
\end{equation}

The operator-norm bound \eqref{eq:onefactor} still holds after tensoring with the identity on the opposite half-chain.
The two isometries together map any unit vector \(v\in\mathcal E_\ell\otimes\mathcal E_r\) to within \(C\E^{-cw}\) of \(v\otimes\psi_\ell\otimes\psi_r\).
For \(\tau_i=\Tr_{\mathcal T_i}|\psi_i\rangle\langle\psi_i|\), the corresponding trace norm estimate after tracing out \(\mathcal T_\ell\otimes\mathcal T_r\) is
\[
 \left\|T\bigl(\Tr_{\mathcal T_\ell\otimes\mathcal T_r}D\bigr)T^*
       -D\otimes\tau_\ell\otimes\tau_r\right\|_1\le C\E^{-cw}.
\]
Equation~\eqref{eq:Vlocal} and trace norm duality give \(\big\|(\rho_L)_{X_\ell X_r}-\Tr_{\mathcal T_\ell\otimes\mathcal T_r}D\big\|_1\le C\E^{-c(L-2w)}\).
Since \(L-2w\ge w\), the triangle inequality proves \eqref{eq:recover}.

Finally, local isometries preserve mutual information and the product state \(\tau_\ell\otimes\tau_r\) contributes zero.
Because the logarithms of the output dimensions grow at most linearly in \(w\) and partial traces contract trace norm, applying the Fannes--Audenaert continuity bound \cite{Audenaert07} to \eqref{eq:recover} bounds each of the three entropy differences by \(Cw\E^{-cw}\), establishing \eqref{eq:mutual} after decreasing \(c\).
\end{proof}

\begin{corollary}
\label{cor:MI}
Consider the spin-\(S\) Heisenberg chain under the hypotheses of Theorem~\ref{thm:S}.
There exist \(C,c>0\) and \(L_0\) such that for every \(L\ge L_0\) and \(1\le w\le L/3\), letting \(X_\ell,X_r\) be the first and last \(w\) sites and \(\rho_{L,u}\) the normalized projection onto the spin-\(u\) multiplet among the lowest \((S+1)^2\) states (\(0\le u\le S\)), we have
\[
 \big|I_{\rho_{L,u}}(X_\ell:X_r)-\big(2\ln(S+1)-\ln(2u+1)\big)\big|\le C\E^{-cw},
\]
while in the highest weight state of the spin-\(S\) multiplet the mutual information is at most \(C\E^{-cw}\).
\end{corollary}

\begin{proof}
Take \(0<E<\Delta\) and \(V_L\) from Theorem~\ref{thm:S}.
By \eqref{eq:total}, \(V_L^*\rho_{L,u}V_L=\Pi_u/(2u+1)\), which has entropy \(\ln(2u+1)\) and maximally mixed marginals by rotation invariance and irreducibility, while the highest weight vector of spin \(S\) maps up to phase to the tensor product of the two spin-\(S/2\) highest weight vectors.
Equation~\eqref{eq:mutual} transfers both values to \(X_\ell,X_r\).
\end{proof}

On even chains \(\rho_{L,0}\) is the ground singlet, whereas on odd chains both \(\rho_{L,S}\) and its highest weight state are ground states.
For spin one, the mutual information equals \(2\ln2\) in the singlet, \(\ln(4/3)\) in the normalized triplet projection, and \(0\) in the \(S_{\tot}^z=1\) triplet state, up to \(C\E^{-cw}\).

\subsection{Recovery and mutual information under weak perturbations}
\label{sec:weakMI}

For weakly perturbed chains, \eqref{eq:localpert} and \eqref{eq:outside} control products \(A_\ell A_r\) on \(X_\ell\cup X_r\), but passing to trace norm requires handling arbitrary non-product observables on \(X_\ell\cup X_r\).
Expanding a general observable in matrix units on \(X_\ell\) would cost a factor \((\dim\mathcal H_{X_\ell})^2\), exponential in \(w\).
We avoid this by first restricting to a subspace of \(\mathcal H_{X_\ell}\) on which every state in \(\ran P_L(\mathcal V)\) has almost all its weight.

\begin{samepage}
\begin{lemma}
\label{lem:approxrank}
Under the hypotheses of Theorem~\ref{thm:protect} with \(P=P_L(\mathcal V)\), there exist \(a,C,c>0\) independent of \(L\) and \(\mathcal V\) such that for every interval \(X\subseteq\Lambda_L\) and every integer \(n\ge1\), there is a projection \(F_n\) on \(\mathcal H_X\) satisfying
\begin{equation}
 \operatorname{rank}F_n\le C\E^{an},\qquad \|(\1-F_n)P\|\le C\E^{-cn}.
 \label{eq:approxrank}
\end{equation}
\end{lemma}
\end{samepage}

\begin{proof}
If \(|X|\le2n\), take \(F_n=\1\).
Otherwise let \(Y\) be obtained by removing \(n\) sites from each end of \(X\), and pick a normalized ground vector \(\psi\) of \(H_L(\mathcal V)\).
Extend \(\mathcal V\) by zero outside \(\Lambda_L\) and apply \cite[part~1 of Corollary~2.5]{LocalDetermination} with \(U=\Lambda_L\) and cutoff \(2d\) as in the proof of Theorem~\ref{thm:protect}(1).
This bounds the entanglement entropy of \(\psi\) on \(X\) by a constant \(C_0\) independent of \(L,X,\mathcal V\).
The largest eigenvalue \(p\) of the reduced density matrix satisfies \(-\ln p\le C_0\), so \(p\ge\E^{-C_0}\).
Let \(\xi\otimes\zeta\) be a corresponding pair of Schmidt vectors on \(X\) and \(\Lambda_L\setminus X\).

Define \(F_n\) as the support projection of \(\Tr_{X\setminus Y}|\xi\rangle\langle\xi|\) tensored with \(\1_{X\setminus Y}\).
Since \(|X\setminus Y|=2n\), this reduced density matrix has rank at most \(d_{\max}^{2n}\) (where \(d_{\max}=\max_x\dim\mathcal H_x\)), so \(\operatorname{rank}F_n\le d_{\max}^{4n}\).
Putting \(A=\1-F_n\) on \(X\) and \(B=|\zeta\rangle\langle\zeta|\) on \(\Lambda_L\setminus X\), we have \(B\psi=\sqrt p\,\xi\otimes\zeta\) and hence \(AB\psi=0\).
Because \(A\) is supported on the interval \(Y\), at distance at least \(n\) from both endpoints of \(\Lambda_L\) and from \(\operatorname{supp}B\), \eqref{eq:scalar} and \eqref{eq:outside} (applied to \(B,A\) in that order so the second support is an interval) give
\[
 \|PAP-zP\|\le C\E^{-cn},\qquad
 \|PB(\1-P)AP\|\le C\E^{-cn},\qquad
 z=\Tr(PAP)/k_0 .
\]
Since \(\langle\psi,B\psi\rangle=p\),
\[
 0=\langle\psi,BA\psi\rangle
 =\langle\psi,BPAP\psi\rangle+O(\E^{-cn})
 =p z+O(\E^{-cn}).
\]
With \(p\ge\E^{-C_0}\), this forces \(z\le C\E^{-cn}\) and hence \(\|AP\|^2=\|PAP\|\le C\E^{-cn}\), yielding \eqref{eq:approxrank} after decreasing \(c\).
\end{proof}

\begin{corollary}[Recovery and mutual information under weak perturbations]
\label{cor:weakMI}
Fix \(\Phi_0\), endpoints modulo \(m\), a symmetry, and \(\mu>0\) as in Theorem~\ref{thm:protect} or Corollary~\ref{cor:TR} (allowing \(G\) trivial).
Let \(\varepsilon\) be the corresponding bound on the perturbation norm.
There exist \(C,c>0\) and \(L_0\) such that the following hold for every \(L\ge L_0\) and every symmetry-preserving perturbation \(\mathcal V\) with \(\|\mathcal V\|_{\mu,1}\le\varepsilon\).
Let \(Z_L\) be the corresponding unitary.
For every integer \(1\le w\le L/3\), write \(X_\ell,X_r\) for the first and last \(w\) sites.
\begin{enumerate}
 \item There are isometries \(T_i\) and density matrices \(\tau_i\) as in Proposition~\ref{prop:recover} with \(\mathcal E_i=\mathcal G_i\).
 The \(T_i\) and \(\tau_i\) may now depend on \(L\) and \(\mathcal V\).
 For every density matrix \(D\) on \(\mathcal G_\ell\otimes\mathcal G_r\), the state \(\rho_L=Z_L D Z_L^*\) satisfies \eqref{eq:recover} and
 \begin{equation}
  \big|I_{\rho_L}(X_\ell:X_r)-I_D(\mathcal G_\ell:\mathcal G_r)\big|\le C\E^{-cw}.
  \label{eq:weakMI}
 \end{equation}
 \item If \(\rho_L=Z_L D Z_L^*\) is a pure state invariant under \(G\) (or under time reversal in the setting of Corollary~\ref{cor:TR}), then
 \begin{equation}
  I_{\rho_L}(X_\ell:X_r)\ge 2\ln\!\big(\max_{i=\ell,r} d_i(\mathcal G_i)\big)-C\E^{-cw},
  \label{eq:entangled}
 \end{equation}
 where \(d_i(\mathcal G_i)\) is the smallest dimension of a nonzero invariant subspace of \(\mathcal G_i\) (using invariant complex subspaces of \(\Theta_i^\partial\) for time reversal).
 With index \(-1\) for the two \(\pi\) rotations or for time reversal, this lower bound is \(2\ln2-C\E^{-cw}\).
 For the spin-one Heisenberg chain with either of these symmetries, every pure invariant state in this subspace has mutual information \(2\ln2+O(\E^{-cw})\).
 For the spin-\(S\) chain of Theorem~\ref{thm:S} under weak rotation-invariant perturbations, every pure rotation-invariant state in this subspace has mutual information \(2\ln(S+1)+O(\E^{-cw})\).
\end{enumerate}
\end{corollary}

\begin{proof}
\emph{Recovery at one end.}
Fix unit vectors \(v_i\in\mathcal G_i\) and define isometries \(Y_i:\mathcal G_i\to\mathcal H_{\Lambda_L}\) by \(Y_\ell u=Z_L(u\otimes v_r)\) and \(Y_r u=Z_L(v_\ell\otimes u)\).
For any \(A\) supported outside \(X_i\), \eqref{eq:localpert} at distance \(w\) yields
\begin{equation}
 \inf_{z\in\C}\|Y_i^* A Y_i-z\1\|\le C\E^{-cw}\|A\|.
 \label{eq:fixedother}
\end{equation}
For example, when \(i=\ell\) we approximate \(Z_L^*AZ_L\) by \(\1\otimes B\) and take the expectation in \(v_r\) to obtain \(\langle v_r,Bv_r\rangle\1\) on \(\mathcal G_\ell\).
By trace norm duality, \eqref{eq:fixedother} gives \eqref{eq:tailoff} with \(Y_i u_p\) in place of \(u_p\) and \(\nu_i=\Tr_{X_i}|Y_i u_1\rangle\langle Y_i u_1|\) for an orthonormal basis \((u_p)\) of \(\mathcal G_i\).
Repeating the Uhlmann argument in the proof of Proposition~\ref{prop:recover}, we obtain isometries \(T_i\) and unit vectors \(\psi_i\in\mathcal M_i\otimes\mathcal H_{X_i^c}\) such that
\[
 \|(T_i\otimes\1)Y_i u-u\otimes\psi_i\|\le C\E^{-cw}\|u\|
 \qquad(u\in\mathcal G_i).
\]

\emph{Comparison with two copies of the chain.}
In constructing each recovery map, we fixed the state at the opposite end.
To apply both constructions to an arbitrary joint state \(D\), we first embed \(D\) into two copies of \(\Lambda_L\) using \(Y_\ell\otimes Y_r\).
The reduced state on \(X_\ell\) in the first copy and \(X_r\) in the second is
\[
 \widetilde\rho_{X_\ell X_r}
 =\bigl(\Tr_{X_\ell^c}\otimes\Tr_{X_r^c}\bigr)
   \bigl[(Y_\ell\otimes Y_r)D(Y_\ell\otimes Y_r)^*\bigr],
\]
which satisfies \eqref{eq:recover} with \(\tau_i=\Tr_{X_i^c}|\psi_i\rangle\langle\psi_i|\).

It remains to bound \(\big\|(\rho_L)_{X_\ell X_r}-\widetilde\rho_{X_\ell X_r}\big\|_1\le C\E^{-cL}\).
For a product \(A_\ell A_r\) with \(A_i\in\A_{X_i}\) and \(P=Z_LZ_L^*\), write
\[
 Z_L^* A_\ell A_r Z_L
 =(Z_L^* A_\ell Z_L)(Z_L^* A_r Z_L)+Z_L^*A_\ell(\1-P)A_r Z_L .
\]
The second term has norm at most \(C\E^{-c(L-2w)}\|A_\ell\|\|A_r\|\) by \eqref{eq:outside}.
For the first factor, we use \eqref{eq:localpert} at distance \(L-w\) to obtain \(\|Z_L^*A_\ell Z_L-B_\ell\otimes\1\|\le C\E^{-c(L-w)}\|A_\ell\|\) with \(B_\ell=\tfrac1{n_r}\Tr_{\mathcal G_r}(Z_L^*A_\ell Z_L)\).
Taking the expectation in \(v_r\) bounds \(\|Y_\ell^*A_\ell Y_\ell-B_\ell\|\) by the same error.
Replacing \(B_\ell\) by \(Y_\ell^*A_\ell Y_\ell\) at most doubles the bound.
The same argument applies at the right end, so \(L-2w\ge L/3\) implies
\[
 \big\|Z_L^* A_\ell A_r Z_L-
      (Y_\ell^*A_\ell Y_\ell)\otimes(Y_r^*A_rY_r)\big\|
 \le C\E^{-cL}\|A_\ell\|\|A_r\|,
\]
controlling the expectations of \(A_\ell A_r\) in \((\rho_L)_{X_\ell X_r}\) and \(\widetilde\rho_{X_\ell X_r}\).

For a general observable \(A\in\A_{X_\ell\cup X_r}\) with \(\|A\|=1\), take \(F_n\) from Lemma~\ref{lem:approxrank} on \(X=X_\ell\).
Since both \(Z_L\) and \(Y_\ell\) map into \(\ran P\), \eqref{eq:approxrank} applied to \(A-F_nAF_n=(\1-F_n)A+F_nA(\1-F_n)\) shows that replacing \(A\) by \(F_nAF_n\) shifts each expectation by at most \(2C\E^{-cn}\).
Expand \(F_nAF_n\) in matrix units on \(\ran F_n\).
Each coefficient is a contraction on \(X_r\), and there are at most \(C\E^{2an}\) terms.
Summing the estimate for products, we obtain
\[
 \left|\Tr\bigl[((\rho_L)_{X_\ell X_r}-\widetilde\rho_{X_\ell X_r}) A\bigr]\right|
 \le C\bigl(\E^{-cn}+\E^{2an-cL}\bigr).
\]
Choosing \(n=\lfloor\alpha L\rfloor\) with \(0<2a\alpha<c\) makes both terms exponentially small in \(L\).
Trace norm duality and the triangle inequality now give \eqref{eq:recover}.
The mutual information estimate \eqref{eq:weakMI} follows as in Proposition~\ref{prop:recover}.

\emph{Entanglement in pure invariant states.}
Let \(D_i\) be the marginal of \(D\) on \(\mathcal G_i\).
Invariance of the pure state \(\rho_L\) allows its vector to pick up a phase, so \eqref{eq:edgeaction} (or Corollary~\ref{cor:TR}) implies that \(D_i\) commutes with \(W_i(g)\) (or \(\Theta_i^\partial\)).
Every eigenspace of \(D_i\) is therefore invariant and has dimension at least \(d_i(\mathcal G_i)\), forcing \(\|D_i\|\le 1/d_i(\mathcal G_i)\) and \(S_{\mathrm{vN}}(D_i)\ge-\ln\|D_i\|\ge\ln d_i(\mathcal G_i)\).
Since \(D\) is pure, \(I_D(\mathcal G_\ell:\mathcal G_r)=2S_{\mathrm{vN}}(D_\ell)=2S_{\mathrm{vN}}(D_r)\), so \eqref{eq:weakMI} implies \eqref{eq:entangled}.
When the index is \(-1\), no invariant line exists (by \eqref{eq:index} for the two \(\pi\) rotations, and by Kramers degeneracy for time reversal), so \(d_i(\mathcal G_i)\ge2\).
For spin one, \(\dim\mathcal G_i=2\) then forces \(D_i=\1/2\).
For spin \(S\) with full rotation symmetry, irreducibility forces \(D_i=\1/(S+1)\).
In both cases the edge spins are maximally entangled, and by \eqref{eq:weakMI} the mutual information between the end intervals equals \(2\ln2+O(\E^{-cw})\) and \(2\ln(S+1)+O(\E^{-cw})\), respectively.
\end{proof}

For the spin-one Heisenberg chain under a weak perturbation preserving the two \(\pi\) rotations, Corollary~\ref{cor:stable} decomposes \(\ran P_L(\mathcal V)\) into four one-dimensional joint eigenspaces of the rotations.
Each is invariant under \(H_L(\mathcal V)\).
The four corresponding energy eigenstates are therefore invariant pure states with maximally entangled edge spins.

\subsection{Implementing a unitary near one end}
\label{sec:operations}

Acting on the same \(w\) sites suffices to implement any unitary on one edge spin while leaving the opposite edge spin undisturbed up to an exponentially small error.

\begin{corollary}
\label{cor:operation}
Under the hypotheses of Theorem~\ref{thm:product}, choose \(0<E<\min\{\Delta_\ell,\Delta_r\}\) and \(V_L\) from Theorem~\ref{thm:product}(3) (so \(\ran Q(E)=\mathcal G_\ell\otimes\mathcal G_r\)).
There exist \(C,c>0\) and \(L_0\) such that for every unitary \(W\) on \(\mathcal G_\ell\) and every integer \(w\ge1\), there is a unitary \(U_w\) on the first \(w\) sites satisfying
\begin{equation}
 \|(U_w)_L V_L-V_L(W\otimes\1)\|\le C\E^{-cw}\qquad(L\ge\max\{L_0,3w\}).
 \label{eq:physical}
\end{equation}
Under Theorem~\ref{thm:protect} or Corollary~\ref{cor:TR}, the same bound holds with \(Z_L\) in place of \(V_L\), where \(U_w\) may also depend on \(L\) and \(\mathcal V\) while \(C,c,L_0\) remain uniform in \(\mathcal V\).
Both statements hold with the ends interchanged.
\end{corollary}

\begin{proof}
Write \(V\) for \(V_L\) or \(Z_L\), put \(B=W\otimes\1\) on \(\mathcal G_\ell\otimes\mathcal G_r\), and define the contraction \(A_w=T_\ell^*(W\otimes\1_{\mathcal M_\ell})T_\ell\) on \(\mathcal H_{X_\ell}\) using \(T_\ell\) from Proposition~\ref{prop:recover} or Corollary~\ref{cor:weakMI}.
For \(D=|v\rangle\langle v|\) with \(\|v\|=1\), test \eqref{eq:recover} against \(W\) on the recovered left factor.
This gives \(|\langle v,(V^*(A_w)_LV-B)v\rangle|\le C\E^{-cw}\), so \(\|V^*(A_w)_LV-B\|\le C\E^{-cw}\) by polarization.

Extend the polar part of \(A_w\) to a unitary \(U\) on the finite-dimensional space \(\mathcal H_{X_\ell}\).
Then \(A_w=U|A_w|=(U_++U_-)/2\), where \(U_\pm=U\bigl(|A_w|\pm\I\sqrt{\1-|A_w|^2}\bigr)\) are both unitary.
For every unit vector \(v\), unitarity of \(B\) and \(U_++U_-=2A_w\) give
\[
 \sum_{\pm}\|(U_\pm)_LVv-VBv\|^2
 =4-4\operatorname{Re}\langle Bv,V^*(A_w)_LVv\rangle
 \le C\E^{-cw},
\]
so both \(U_+\) and \(U_-\) satisfy \eqref{eq:physical} after decreasing \(c\).
In the unperturbed case \(T_\ell\) is independent of \(L\), so we can choose both unitaries independently of \(L\).
Both choices give the same bound for the adjoints, since \((U_w)_L^*V-VB^*=-(U_w)_L^*\bigl((U_w)_LV-VB\bigr)B^*\).
\end{proof}

Finally, let \(g_x,g_z\) generate an on-site \(\Z_2\times\Z_2\) action as in Section~\ref{sec:index} with bulk Ogata index \(\sigma\in\{+1,-1\}\).
Although the physical rotations \(\bigotimes_{j\in X_\ell}U_j(g_x)\) and \(\bigotimes_{j\in X_\ell}U_j(g_z)\) commute, Corollary~\ref{cor:operation} produces unitaries \(U_{x,w},U_{z,w}\) on the same \(w\) sites implementing \(W_\ell(g_x),W_\ell(g_z)\) on \(\mathcal G_\ell\).
Combining \eqref{eq:physical} for these unitaries and their adjoints with \eqref{eq:index} on the lowest \(k_0\) states (with projection \(P\)) gives
\[
 \begin{aligned}
 \big\|\big(U_{x,w}U_{z,w}-\sigma U_{z,w}U_{x,w}\big)P\big\|
 &\le C\E^{-cw},\\
 \big\|\big(U_{x,w}U_{z,w}U_{x,w}^*U_{z,w}^*-\sigma\1\big)P\big\|
 &\le C\E^{-cw}.
 \end{aligned}
\]
Thus, when \(\sigma=-1\), the two local operations on the left edge spin anticommute on the low-energy subspace up to \(O(\E^{-cw})\), even under weak symmetric perturbations.

\paragraph{Acknowledgements.}
I thank Hal Tasaki for his interest in \cite{LocalDetermination} and for suggesting two applications of local determination to the spin-one Heisenberg chain, namely the proof of \(k_0=4\) and the phase transition discussed in Section~\ref{sec:transition}.
He also sent me AI-generated notes with proofs on both problems.
This work was supported by the Deutsche Forschungsgemeinschaft (DFG, German Research Foundation) -- Project numbers 470903074 and 465199066.

\paragraph{Use of AI.}
In addition to the two notes communicated by Hal Tasaki, I used OpenAI models to develop mathematical arguments, search the literature, and prepare the manuscript.
I used Anthropic's Claude to review the manuscript.
I reviewed and revised all AI-assisted material and take full responsibility for the content of the manuscript.

\end{document}